\documentclass[11pt,a4paper]{article}
\usepackage{authblk}
\usepackage{lmodern}
\usepackage{jheppub}
\usepackage{amsmath}
\usepackage{mathtools}
\usepackage{tikz}
\usepackage{empheq}
\usepackage{enumitem}
\usepackage{graphics}
\usepackage{wrapfig}
\usepackage{caption}
\usepackage{natbib}
\usepackage{xcolor}
\usepackage{framed}
\usepackage{array}
\usepackage{dsfont}
\usepackage{comment}
\definecolor{shadecolor}{gray}{0.925}

\usepackage{booktabs}

\usepackage[cbgreek]{textgreek}

\def\sideremark#1{\ifvmode\leavevmode\fi\vadjust{\vbox to0pt{\vss
 \hbox to 0pt{\hskip\hsize\hskip1em
 \vbox{\hsize3cm\tiny\raggedright\pretolerance10000
 \noindent #1\hfill}\hss}\vbox to8pt{\vfil}\vss}}}%

\newcommand{\bi}{\begin{itemize}}
\newcommand{\ei}{\end{itemize}}
\newcommand{\bea}{\begin{align}}
\newcommand{\eea}{\end{align}}
\newcommand{\be}{\begin{equation}}
\newcommand{\ee}{\end{equation}}

\makeatletter
\renewcommand*\env@matrix[1][\arraystretch]{%
  \edef\arraystretch{#1}%
  \hskip -\arraycolsep
  \let\@ifnextchar\new@ifnextchar
  \array{*\c@MaxMatrixCols c}}
\makeatother

\title{\centering 
{\fontsize{20}{24}\selectfont 
The analytic structure of celestial amplitudes:}\\[3pt]
{\Large Conformal partial waves and light-ray blocks}}

\author[a,b]{Ugo MOSCHELLA,}
\author[c,d]{Charlotte SLEIGHT}
\author[c,d]{and Massimo TARONNA}

\affiliation[a]{Dipartimento di Scienza e Alta Tecnologia, Universit\`a degli Studi dell'Insubria, \\Via Valleggio 11, 22100 Como, Italy}
\affiliation[b]{INFN, Sezione di Milano, Via Celoria 16, 20133 Milano, Italy}
\affiliation[c]{Dipartimento di Fisica ``Ettore Pancini'', Universit\`a degli Studi di Napoli Federico II, \\Monte S. Angelo, Via Cintia, 80126 Napoli, Italy}
\affiliation[d]{INFN, Sezione di Napoli, Monte S. Angelo, Via Cintia, 80126 Napoli, Italy}

\emailAdd{ugo.moschella@uninsubria.it}
\emailAdd{charlotte.sleight@unina.it}
\emailAdd{massimo.taronna@unina.it}

\abstract{We study celestial amplitudes of massive and massless scalar
fields in $(d+2)$-dimensional Minkowski space using the
hyperbolic slicing. In this slicing the conformal change
of basis admits a simple interpretation as a radial Mellin
transform of the free Wightman function, whose two orderings
fix the $i\epsilon$ prescriptions for incoming and outgoing
particles. We derive the conformal partial wave expansion
of four-point contact and exchange amplitudes and show how
these prescriptions determine the sheets on which the
partial waves are evaluated. Although the celestial sphere
is Euclidean, we encounter the same monodromy of conformal
blocks that governs the Regge limit of Lorentzian conformal
correlators. This accounts for the appearance of light-ray
contributions of complex spin and their dependence on the
choice of OPE channel. We also study the discrete conformal block expansions
obtained by deforming the spectral contour and analyse
their domains of convergence. The poles contributing
to the scalar block expansion are interpreted as
analogues of quasi-normal frequencies for dilatations
on the celestial sphere.}

\begin{document}

\maketitle
\section{Introduction}

Scattering amplitudes in $(d+2)$-dimensional Minkowski space
admit a representation in which the action of the Lorentz
group $SO(1,d+1)$ as the Euclidean conformal group in $d$
dimensions is manifest
\cite{Pasterski:2016qvg,Pasterski:2017kqt}.
The resulting \emph{celestial amplitudes} transform as
correlation functions of conformal primary operators on
the celestial sphere. This opens up the possibility of
studying scattering amplitudes using the tools of
conformal field theory and raises the question of how
the kinematics and dynamics of particle scattering are
encoded in the conformal data.

\vskip 4pt
A natural way to organise celestial amplitudes is
through the decomposition of tensor products of
representations of the Lorentz group into irreducible
representations. In the language of conformal field
theory this gives rise to an expansion in conformal
partial waves, with different ways of grouping the
external particles corresponding to different OPE
channels. For instance, the Euclidean conformal partial wave
expansion of a four-point function of scalar primaries $\mathcal O_{\Delta_i}$
in the $12|34$ channel reads \cite{Mack:1974jjo,Dobrev:1976vr,Dobrev:1975ru,
Dobrev:1977qv}
\begin{equation}
    \left\langle
        \prod_{i=1}^4 \mathcal O_{\Delta_i}(Q_i)
    \right\rangle
    =
    \sum_{J=0}^\infty
    \int_{-\infty}^{+\infty}
    \frac{{\rm d}\nu}{2\pi}\,
    \rho_J(\nu)\,
    \mathcal F_{\nu,J}^{(0,0)}(Q_i),
    \label{eq:intro-cpwe}
\end{equation}
where $\rho_J(\nu)$ is the spectral density and
$\mathcal F_{\nu,J}^{(0,0)}$ is the single-valued
combination of a conformal block of dimension
$\Delta=\tfrac d2+i\nu$ and spin $J$ and its shadow
of dimension $d-\Delta$.

\vskip 4pt
Unitarity imposes positivity
constraints on the spectral density \cite{Iacobacci:2022yjo,Pacifico:2025emk,Liu:2024vmx}. Of particular interest is the analytic structure of
the spectral density in the complex $\nu$-plane. Upon deforming the contour, the residues of poles away from the principal series give rise to a discrete expansion in conformal blocks. The dimensions and spins appearing in this expansion need not, however, label unitary representations of the Lorentz group, raising the question of their physical interpretation.

\vskip 4pt
The conformal partial wave and conformal block expansions
of celestial amplitudes have been investigated in various works, particularly for the scattering of massless particles in four-dimensional Minkowski
space
\cite{Lam:2017ofc,Nandan:2019jas,Pate:2019lpp,Fan:2021gluon,
Atanasov:2021cje,Fan:2021singlevalued,Chang:2022jut,Chang:2023ttm,Fan:2023lky,
Liu:2024lbs,Himwich:2025bza,Liu:2026rui}.\footnote{For corresponding analyses of
time-ordered celestial correlators in general
spacetime dimension, using Mellin amplitudes and
conformal partial waves, see
\cite{Pacifico:2024dyo,Pacifico:2025emk,Malherbe:2025qex}.} An interesting feature to emerge is the appearance of contributions of complex spin,
which can depend on the choice of OPE channel relative
to the assignment of incoming and outgoing particles
\cite{Fan:2021gluon}. In particular, in split signature,
the conformal block expansion of four-point scalar
amplitudes was found to contain a continuum of
light-ray operators of dimension one and imaginary
spin \cite{Atanasov:2021cje}. Such contributions
were found both for the exchange of a massive scalar
and for a contact interaction.

\vskip 4pt
In a Euclidean conformal field theory,
the OPE of two local scalar operators involves primary
operators of integer spin. On the other hand, it is
well known from the study of Lorentzian conformal
correlators that contributions of complex spin can
arise upon analytic continuation of a conformal block
away from the Euclidean sheet
\cite{Caron-Huot:2017vep,Kravchuk:2018htv}.
While the conformal cross-ratios of celestial amplitudes
take values in the Euclidean domain, on which sheet
are these amplitudes evaluated? To what extent can
the appearance of complex spin be understood as a
consequence of the analytic continuation dictated
by the scattering kinematics?

\vskip 4pt
In this work we address these questions for celestial
amplitudes of massive and massless scalar particles in
general $d$. Our starting point is the observation that
the conformal change of basis admits a simple interpretation
as a radial Mellin transform of the free Wightman function \cite{Sleight:2023ojm}.
Employing the radial Mellin basis also at the interaction
vertices, we express contact and exchange amplitudes
in terms of Witten diagrams in Euclidean AdS and their
analytic continuations. At four points this leads to
an expansion in scalar conformal partial waves evaluated
on a finite number of sheets determined by the assignment
of incoming and outgoing particles.

\vskip 4pt
More precisely, denoting this assignment by
$\boldsymbol\sigma=(\sigma_1,\ldots,\sigma_4)$, with
$\sigma_i=-1$ for incoming and $\sigma_i=+1$ for
outgoing particles, the conformal partial wave expansion
in the $12|34$ channel takes the form
\begin{equation}
    \mathcal A_{12|34}^{\boldsymbol\sigma}(Q_i)
    =
    \sum_{n_U,n_V}
    \int_{-\infty}^{+\infty}
    \frac{{\rm d}\nu}{2\pi}\,
    \rho_{0;n_U,n_V}^{\boldsymbol\sigma}(\nu)\,
    \mathcal F_{\nu,0}^{(n_U,n_V)}(Q_i).
    \label{eq:intro-exchange-cpw}
\end{equation}
Here $\mathcal F_{\nu,0}^{(n_U,n_V)}$ is obtained
from the Euclidean conformal partial wave
$\mathcal F_{\nu,0}^{(0,0)}$ in \eqref{eq:intro-cpwe}
by continuing the conformal cross-ratios according to
\begin{equation}
    U\to e^{-2\pi i n_U}U,
    \qquad
    V\to e^{-2\pi i n_V}V,
    \label{eq:intro-windings}
\end{equation}
with the external prefactor held fixed. On each sheet
the conformal partial wave decomposes into a conformal
block and its shadow,
\begin{equation}
    \mathcal F_{\nu,0}^{(n_U,n_V)}
    =
    \kappa_{d-\Delta}^{34}\,
    \mathcal G_{\Delta,0}^{12,34;(n_U,n_V)}
    +
    \kappa_{\Delta}^{12}\,
    \mathcal G_{d-\Delta,0}^{12,34;(n_U,n_V)},
    \qquad
    \Delta=\tfrac d2+i\nu,
    \label{eq:intro-block-shadow}
\end{equation}
where the coefficients $\kappa_\Delta^{ij}$ are given
in \eqref{eq:app-scalar-shadow-coefficient}.
\vskip 4pt
For $\boldsymbol\sigma=(-,+,-,+)$, corresponding to
the scattering process $1+3\to2+4$, we encounter
windings of $V$ around the origin. Under such a winding, the scalar conformal block mixes with a second solution of the
conformal Casimir equations, with the quantum numbers
of the light transform of the exchanged scalar primary
\cite{Caron-Huot:2017vep,Kravchuk:2018htv},
\begin{equation}
    (\Delta,0)
    \quad\longrightarrow\quad
    (1,1-\Delta).
    \label{eq:intro-light-transform}
\end{equation}
The same analytic continuation arises in the study
of the Regge limit of Lorentzian conformal correlators
\cite{Caron-Huot:2017vep}.
In particular, for $d=2$ and $\Delta=1+i\nu$, the
light-transform block has dimension one and imaginary
spin $J=-i\nu$, as in \cite{Atanasov:2021cje}.\footnote{See also \cite{Guevara:2021tvr,Hu:2022syq,De:2022gjn}
for related light-ray contributions to celestial OPEs.}

\vskip 4pt
For both contact and exchange diagrams, the
light-transform contribution survives the sum over
sheets for generic external dimensions when each
of the pairs $12$ and $34$ consists of one incoming
and one outgoing particle. For all other assignments,
the amplitude either vanishes or admits a
$12|34$-channel expansion in scalar conformal
blocks alone.

\vskip 4pt
For the exchange diagram there are two sources of
poles in the exchanged dimension $\Delta$. The
angular integrals give the familiar double-trace
families
\begin{equation}
    \Delta=\Delta_i+\Delta_j+2n,
    \qquad
    ij=12,34,
    \qquad n=0,1,\ldots\,,
    \label{eq:intro-double-trace}
\end{equation}
which are already present for the contact diagram.
Additional poles can arise from the radial part of
the internal Feynman propagator, which we refer to
as \emph{radial poles}.

\vskip 4pt
It is instructive to compare with the time-ordered
celestial correlators introduced in
\cite{Sleight:2023ojm}. For these observables the
entire dependence on the assignment of external points
to the two celestial spheres is encoded in the analytic
continuation of a single function of the pairwise
invariants. For celestial amplitudes, on the other
hand, the assignment of incoming and outgoing particles
also enters the spectral densities themselves,
as in \eqref{eq:intro-exchange-cpw}. In this respect, time-ordered celestial correlators
provide a simpler analytic starting point. Passing
to celestial amplitudes via mass-shell discontinuities
in the external legs introduces additional zeros
in the scalar block coefficient, cancelling the
radial poles present in the time-ordered correlator.

\vskip 4pt
This distinction has interesting consequences for the
pole structure of the two observables. For instance, in the time-ordered celestial correlator for the exchange of a massive scalar between four
massless external scalars, the radial poles give rise
to two towers of scalar conformal blocks of dimensions
\cite{Pacifico:2024dyo,Pacifico:2025emk}:
\begin{equation}
    \Delta_n=\Delta_i+\Delta_j+2-d+2n,
    \qquad
    ij=12,34,
    \qquad n=0,1,\ldots\,.
    \label{eq:intro-radial-poles}
\end{equation}
Since the internal Feynman propagator is common to
the two observables, the same radial poles
\eqref{eq:intro-radial-poles} are encountered in the
computation of the celestial amplitude. The two observables differ in the external legs, which
are obtained by taking the radial Mellin transform of
the Wightman function and the Feynman propagator,
respectively. This changes the relative phases of the
contributions from the different regions of Minkowski
space. Remarkably, for celestial amplitudes these phases
give rise, upon summing over regions, to zeros which
cancel the radial poles in the coefficient of the scalar
block for all assignments of incoming and outgoing
particles. In this sense, the time-ordered celestial correlator is the more primitive object: its spectral density
contains both double-trace and radial poles, before
the mass-shell discontinuities remove the latter
from the scalar block coefficient of the amplitude.

\vskip 4pt
The light-transform contribution arises entirely from
the region where both vertices lie outside the light
cone (the dS region of the hyperbolic foliation) and the two prescriptions coincide. Its coefficient
is therefore the same in both observables for general
$d$ and arbitrary external masses. In the example above,
the radial poles \eqref{eq:intro-radial-poles} thus
survive as poles in spin at fixed dimension one,
\begin{equation}
    J_{L,n}=1-\Delta_n.
    \label{eq:intro-radial-spin}
\end{equation}
Table~\ref{tab:intro-summary} summarises the results
for the different assignments of incoming and outgoing
particles.

\begin{table}[t]
    \centering
    \small
    \setlength{\tabcolsep}{8pt}
    \begin{tabular}{@{}cccc@{}}
        \hline
        \noalign{\vskip 3pt}
        $\boldsymbol{\sigma}$
        & Partial waves
        & Scalar block
        & Light-transform block
        \\[3pt]
        \hline
        \noalign{\vskip 3pt}
        $-+++$
        & Euclidean
        & double-trace
        & ---
        \\[3pt]
        $--++$
        & Euclidean
        & double-trace
        & ---
        \\[3pt]
        $-+-+$
        & Euclidean and $(1,1)$
        & double-trace
        & double-trace and radial
        \\[3pt]
        \hline
    \end{tabular}
    \caption{%
    Conformal partial wave and conformal block expansions
    of the four-point contact and exchange amplitudes in
    the $12|34$ channel. The second column lists the sheets
    $(n_U,n_V)$ of the conformal partial waves that remain
    after the sum over sheets. The last two columns give
    the families of poles in the coefficients of the
    scalar and light-transform blocks, respectively.
    The double-trace poles are common to both diagrams,
    while the radial poles arise only for exchange.}
    \label{tab:intro-summary}
\end{table}

\vskip 4pt
The dimensions and spins appearing in the discrete
conformal block expansion need not label unitary
representations of the Lorentz group. To understand
their physical interpretation, consider the OPE limit
on the celestial sphere. Writing $z=e^{-\tau+i\varphi}$
and $\bar z=e^{-\tau-i\varphi}$, this corresponds to
a large relative boost $\tau\to+\infty$ of the two
pairs of external particles. Denoting by $g_{\Delta,J}$
the conformal block with the external prefactor \eqref{eq:D-function-prefactor} stripped
off, we have in this limit
\begin{equation}
    g_{\Delta,0}\sim e^{-\Delta\tau},
    \qquad
    g_{1,1-\Delta}\sim e^{-\tau}f_{1-\Delta}(\varphi).
    \label{eq:intro-ope-behaviour}
\end{equation}
The poles in the dimension of the scalar block thus
play a role analogous to that of quasi-normal frequencies
for dilatations on the celestial sphere. The poles in
the spin of the light-transform block, on the other
hand, all give rise to the same leading decay and
together determine its angular dependence.

\vskip 4pt
The two expansions also have different domains of
convergence. For the four-point contact diagram and
for the exchange of a massive scalar between four
massless external scalars, we show that both converge
for $0<z<\bar z<1$. On the celestial sphere, where
$\bar z=z^*$, the scalar block expansion converges
geometrically in the Euclidean OPE domain, while for
the light-transform blocks the individual terms
generically fail to tend to zero for external dimensions
on the principal series and $d\geq2$. The latter
expansion is therefore understood as the boundary
value of the sum obtained in its domain of convergence.

\vskip 4pt
To establish these results we employ the hyperbolic
foliation of Minkowski space \cite{Bertola:1999ga,deHaro:2000wj,deBoer:2003vf}. In this foliation the conformal change of basis
admits a simple description in terms of a Mellin transform
in the radial coordinate \cite{Sleight:2023ojm}. In particular, conformal primary wave functions are obtained by taking
the Mellin transform with respect to the radial coordinate of one argument of the free
Wightman function and extrapolating it to a null ray.
The two Wightman orderings give the incoming and outgoing
wave functions, whose $i\epsilon$ prescriptions are fixed
by the domains of analyticity of the Wightman function
in complexified Minkowski space.

\vskip 4pt
The radial Mellin transform decomposes functions on
Minkowski space into eigenfunctions of dilatations. The radial integrations then give one
delta function in the Mellin variables per interaction
vertex, while the angular integrals are independent
of the particle masses and can be evaluated once and
for all in terms of Witten diagrams in Euclidean AdS
and their analytic continuations.\footnote{Reformulations of celestial correlators in terms
of EAdS Witten diagrams were developed in
\cite{Iacobacci:2022yjo,Sleight:2023ojm,Iacobacci:2024nhw}.
For related constructions for celestial amplitudes
in Klein signature $(2,2)$, see
\cite{Casali:2022fro,Melton:2023bjw,Melton:2024akx,Mandal:2024zao}. Celestial amplitudes have also been obtained from the flat-space limit of Witten
diagrams in Lorentzian $\mathrm{AdS}_{d+2}$
\cite{deGioia:2022fcn,deGioia:2024yne,Navarro:2026rna}.} This leads to a set of
diagrammatic rules for the perturbative computation
of celestial amplitudes, which we give in
section~\ref{subsec:radial-mellin-rules} for scalar
interactions without derivatives.

\vskip 4pt
In this representation massive and massless external
particles are placed on the same footing. Indeed,
the radial Mellin representation of a massive conformal
primary wave function is also an inverse Mellin
transform in the mass squared. The massless limit
of any external leg can therefore be taken by
evaluating a single residue in the corresponding
radial Mellin variable \cite{Pacifico:2024dyo},
without having to recompute the angular integrals.
As explained in section~\ref{subsec::masslesscpw},
this naturally gives the massless conformal primary
wave functions in the shadow basis.

\vskip 4pt
While in this work we restrict our attention to
contact and exchange diagrams, the radial reduction
applies equally to diagrams of arbitrary topology,
including loops. For the diagrams considered
here, the angular integrals can be evaluated in terms of Witten diagrams in
Euclidean AdS and their analytic continuations.
We expect that a similar treatment of the angular
integrals will lead to an analogous representation
for more general diagrams.

\vskip 4pt
\paragraph{Outline.} Section~\ref{subsec:g&s} introduces the hyperbolic
foliation of Minkowski space. In section~\ref{sec:radial-mellin-basis} we construct
conformal primary wave functions from the Wightman
function, derive radial Mellin representations for
the external wave functions and internal Feynman
propagator, and formulate the corresponding
diagrammatic rules.
Section~\ref{sec:general-contact} applies this framework
to contact diagrams of arbitrary multiplicity, with
explicit results for three-point amplitudes and the
conformal partial wave and block expansions of the
four-point amplitude.
Section~\ref{sec:4pt-exchange} treats four-point scalar
exchange, expressing the angular integrals in terms
of EAdS exchange diagrams and analysing the conformal
block expansions for different incoming and outgoing
configurations, including their convergence.
Section~\ref{sec:discussion} discusses the relation
to time-ordered celestial correlators, the role of
light-ray operators in different OPE channels, unitarity and the interpretation
of the discrete expansions in terms of quasi-normal
modes.
Appendix~\ref{app:conformal-partial-waves} collects
our conventions for conformal partial waves and
blocks and derives the analytic continuation
formulae used in the main text.
Appendix~\ref{app:exchange-continuation} details the
analytic continuation of the four-point exchange
diagram.

\newpage

\subsection{Geometry, notation and conventions}
\label{subsec:g&s}

We consider $(d+2)$-dimensional Minkowski space $\mathbb{M}^{1,d+1}$ with coordinates
$X^\mu$, $\mu=0,1,\ldots,d+1$, and mostly-plus metric
\begin{equation}
    ds^2
    =
    -\left(dX^0\right)^2
    +\left(dX^1\right)^2
    +\cdots
    +\left(dX^{d+1}\right)^2 .
\end{equation}
We work in the hyperbolic foliation
\begin{equation}\label{hypfol}
    X^\mu = R\widehat X^\mu,
    \qquad
    R=\sqrt{|X^2|},
    \qquad
    \widehat X^2=\pm1,
\end{equation}
where $R>0$ is a radial coordinate. 

\vskip 4pt
The hyperbolic foliation naturally divides Minkowski space into timelike and spacelike regions.
The timelike regions
\begin{equation}
    \mathcal{A}_+:\quad X^2<0,\quad X^0>0,
    \qquad
    \mathcal{A}_-:\quad X^2<0,\quad X^0<0,
\end{equation}
are the future and past interiors of the light cone. They are foliated by
Euclidean hyperbolic spaces,
\begin{equation}
    X^2=-R^2,
    \qquad
    R>0 .
\end{equation}
We denote by
\begin{equation}
    H_{d+1}
    :=
    \left\{\widehat X\in\mathbb R^{1,d+1}
    \mid \widehat X^2=-1,\ \widehat X^0>0\right\}
    \label{eq:unit-hyperboloid}
\end{equation}
the future unit hyperboloid, which we identify with Euclidean
$\mathrm{AdS}_{d+1}$. The hypersurfaces of constant $R$ in
$\mathcal A_\pm$ are thus given by $\pm R H_{d+1}$.

\vskip 4pt
The spacelike region,
\begin{equation}
    \mathcal D:\qquad X^2>0,
\end{equation}
is foliated by $(d+1)$-dimensional de Sitter hypersurfaces,
\begin{equation}
    X^2=R^2,
    \qquad
    R>0 .
    \label{dSr}
\end{equation}

\vskip 4pt
The boundary in the hyperbolic directions is the space of oriented null rays,
\begin{equation}\label{nullcone}
    Q^2=0,
    \qquad
    Q\sim \lambda Q,
    \qquad
    \lambda \in \mathbb{R}^+ ,
\end{equation}
which describe $d$-dimensional spheres $S^d_-$ ($Q^0<0$) and $S^d_+$ ($Q^0>0$) in the infinite past and infinite future respectively.  Each null line through the origin determines one ray on each
sphere. The map $Q_+\mapsto -Q_+$ pairs these rays antipodally
and commutes with Lorentz transformations. We therefore label
points on either sphere by a future-directed null representative
$Q$, writing $Q_+=Q$ and $Q_-=-Q$.

\vskip 4pt
With this identification, we choose future-directed null
representatives $Q_i=(1,\mathbf n_i)$, with
$\mathbf n_i\in S^d$, and define
\begin{equation}
    Q_{ij}:=-2Q_i\cdot Q_j
    =|\mathbf n_i-\mathbf n_j|^2.
    \label{eq:Qij}
\end{equation}
Since a point on $S^d_{\sigma_i}$ is represented by
$\sigma_i Q_i$, with $\sigma_i=\pm1$, the corresponding
pairwise invariants are
\begin{equation}
    -2(\sigma_i Q_i)\cdot(\sigma_j Q_j)
    =\sigma_i\sigma_j Q_{ij}.
\end{equation}
They are therefore positive for distinct points on the same
celestial sphere and negative for non-antipodal points on
opposite celestial spheres.

\vskip 4pt
Four-point celestial amplitudes are functions of the conformal cross-ratios
\begin{equation}
    U=\frac{Q_{12}Q_{34}}{Q_{13}Q_{24}},
    \qquad
    V=\frac{Q_{14}Q_{23}}{Q_{13}Q_{24}}.
    \label{eq:4pt-contact-cross-ratios}
\end{equation}
For four points on a single Euclidean sphere, these admit
the usual parametrisation
\begin{equation}
    U=z\bar z,
    \qquad
    V=(1-z)(1-\bar z),
    \qquad \bar z=z^* .
    \label{eq:complex-cross-ratios}
\end{equation}
Since $\sqrt U=|z|$ and $\sqrt V=|1-z|$, the triangle
inequality gives
\begin{equation}
    (1-\sqrt V)^2\leq U\leq(1+\sqrt V)^2 .
    \label{eq:euclidean-cross-ratio-domain}
\end{equation}
The cross-ratios are invariant under the antipodal map
$Q_i\mapsto -Q_i$ applied to any subset of the four points.
They therefore remain in the Euclidean domain
\eqref{eq:euclidean-cross-ratio-domain} irrespective of how
the points are distributed between the two spheres.

\vskip 4pt
Although the cross-ratios are invariant under the antipodal
map $Q_i\mapsto -Q_i$, the analytic continuation relating
configurations on the two celestial spheres can involve
non-trivial windings of $U$ and $V$ around their branch
points. Along such continuations, $z$ and $\bar z$ are
independent complex variables, with the Euclidean reality
condition $\bar z=z^*$ recovered at the endpoints.

\paragraph{Notation.}
For the external conformal dimensions we use
\begin{equation*}
    \Sigma_\Delta=\sum_i\Delta_i,
    \qquad
    \Delta_{ij}=\Delta_i-\Delta_j,
    \qquad
    \alpha_i=\frac12\left(\Delta_i-\frac d2\right).
\end{equation*}
The incoming/outgoing assignment is denoted by
\begin{equation*}
    \boldsymbol{\sigma}=(\sigma_1,\ldots,\sigma_n),
    \qquad
    \sigma_i=
    \begin{cases}
        -1, & \text{incoming},\\
        +1, & \text{outgoing}.
    \end{cases}
\end{equation*}
For the exchanged conformal dimension and its shadow
we write
\begin{equation*}
    \Delta_\pm=\frac d2\pm i\nu,
    \qquad
    \Delta=\Delta_+,
    \qquad
    d-\Delta=\Delta_-,
\end{equation*}
with real $\nu$ on the principal series.
The radial Mellin variables are denoted by $s_i$
for external legs and by $s,\bar s$ for the two
endpoints of an internal propagator. Products over the two signs are abbreviated as
\begin{align*}
    \Gamma(a\pm b)
    &=\Gamma(a+b)\Gamma(a-b),\\
    \sin[\pi(a\pm b)]
    &=\sin[\pi(a+b)]\sin[\pi(a-b)].
\end{align*}

\section{Celestial change of basis as a radial Mellin transform}
\label{sec:radial-mellin-basis}

In this section we show how the conformal change of
basis can be implemented directly in position space
starting from the free scalar Wightman function.
In particular, we explain how its analyticity properties
determine the $i\epsilon$ prescriptions of the incoming
and outgoing conformal primary wave functions. Applying the same radial Mellin transform to bulk interactions, we derive
diagrammatic rules for the perturbative computation
of celestial amplitudes.

\subsection{Conformal primary wave functions}

In the hyperbolic foliation $X=R\hat X$ of Minkowski space (see section~\ref{subsec:g&s}), the change from plane waves to conformal primaries is implemented by a Mellin transform in the radial coordinate $R$ \cite{Sleight:2023ojm}. For a plane wave of momentum $P$, we take this transform at fixed $\hat X$ and extrapolate the result to a point on the celestial sphere represented by the null vector $Q$. This gives
\begin{equation}\label{eq::cpwP}
    \Psi_\Delta(P,Q)
    =
    \lim_{\epsilon\to0^+}
    \int_0^\infty\frac{{\rm d}R}{R}\,
    R^\Delta e^{iRP\cdot Q-\epsilon R}
    =
    \frac{\Gamma(\Delta)}
         {i^{\Delta}(-P\cdot Q-i0^+)^\Delta}.
\end{equation}
This is homogeneous under rescalings of $Q$,
\begin{equation}
\label{homogeneityconformalkernel}
    \Psi_\Delta(P,\lambda Q)
    =
    \lambda^{-\Delta}\Psi_\Delta(P,Q),
    \qquad
    \lambda>0,
\end{equation}
which defines a scalar conformal primary on the celestial sphere of dimension $\Delta$. Equation~\eqref{eq::cpwP} gives the momentum space kernel for the
change to a conformal primary basis. To construct wave functions for
external scattering states, we restrict this kernel to the mass shell
of the corresponding particle. The position-space wave functions are
then obtained by superposing on-shell plane waves with this kernel
\cite{Pasterski:2016qvg,Pasterski:2017kqt,Sleight:2023ojm}.

\vskip 4pt
This superposition can be implemented directly by taking the radial
Mellin transform of one argument of the free-field Wightman function \cite{Sleight:2023ojm}
\begin{equation}\label{eq:cpw-from-wightman}
    \Psi_\Delta(X;Q)
    =
    \int_0^\infty \frac{{\rm d}R}{R}\,R^\Delta\,W(X,RQ).
\end{equation}
The Fourier representation of the Wightman function supplies the
on-shell measure, while the radial transform supplies the conformal
kernel. The
$i\epsilon$ prescription of the resulting wave function depends on
the Wightman ordering, as we now make explicit.

\vskip 4pt
We therefore consider the two-point Wightman function
of a free scalar field,
\begin{equation}
W_{12}(X_1,X_2)\equiv \langle 0|\phi(X_1)\phi(X_2)|0\rangle .
\end{equation}
In free theory one may write 
\begin{equation}
W_{12}(X_1,X_2)
= \int \frac{{\rm d}^{d+2}P}{(2\pi)^{d+2}}\,
\delta_+(P^2+m^2)\,
e^{\,iP\cdot (X_1-X_2)},
\label{eq:W12momentum}
\end{equation}
where
\begin{equation}
    \delta_+(P^2+m^2)=2\pi\,\theta(P^0)\delta(P^2+m^2),
\end{equation}
denotes the positive-energy mass-shell distribution. To construct the incoming and outgoing conformal primary wave functions,
we take the radial Mellin transform of one insertion in the two
orderings of the free scalar Wightman function. We first recall how
positive-energy support determines the domain of analyticity associated
with each ordering.

\vskip 4pt
The positive-energy condition implies that $W_{12}$ admits a holomorphic continuation to a tube domain in complexified Minkowski space. Writing
\begin{equation}
Z_j=X_j+iY_j,
\end{equation}
the Fourier representation \eqref{eq:W12momentum} becomes
\begin{equation}
W_{12}(Z_1,Z_2)
= \int \frac{{\rm d}^{d+2}P}{(2\pi)^{d+2}}\,
\delta_+(P^2+m^2)\,
e^{\,iP\cdot (X_1-X_2)}\,e^{-P\cdot (Y_1-Y_2)} .
\label{eq:complexWightman}
\end{equation}
Since the momentum support is restricted to the future mass shell, the exponential factor is damped whenever $Y_1-Y_2$ is past-directed timelike. In terms of the open future and past light cones
\begin{equation}
V^\pm
:=
\left\{
Y\in \mathbb{R}^{d+2}
\;\middle|\;
Y^2<0,\ \pm Y^0>0
\right\},
\end{equation}
the domain of holomorphy is
\begin{equation}
\mathcal{T}_{12}
:=
\left\{
(Z_1,Z_2)\in \mathbb{C}^{d+2}\times \mathbb{C}^{d+2}
\;\middle|\;
\Im(Z_1-Z_2)\in V^-
\right\}.
\label{eq:T12domain}
\end{equation}
A convenient realisation of this domain is obtained by choosing
\begin{equation}
Z_1=X_1-iY_1,
\qquad
Z_2=X_2+iY_2,
\qquad
Y_1,Y_2\in V^+,
\label{eq:firsttube}
\end{equation}
in which case
\begin{equation}
Z_1\in T_-:=\mathbb{R}^{d+2}+iV^-,
\qquad
Z_2\in T_+:=\mathbb{R}^{d+2}+iV^+.
\end{equation}
This realises the ordering associated with $W_{12}$ in terms of the backward and forward tubes.

\vskip 4pt
The opposite ordering defines the second Wightman function
\begin{equation}
W_{21}(X_1,X_2)\equiv \langle 0|\phi(X_2)\phi(X_1)|0\rangle
= W_{12}(X_2,X_1).
\end{equation}
Its holomorphic continuation is therefore associated with the opposite tube domain,
\begin{equation}
\mathcal{T}_{21}
:=
\left\{
(Z_1,Z_2)\in \mathbb{C}^{d+2}\times \mathbb{C}^{d+2}
\;\middle|\;
\Im(Z_1-Z_2)\in V^+
\right\},
\label{eq:T21domain}
\end{equation}
which may be realised by taking
\begin{equation}
Z_1=X_1+iY_1,
\qquad
Z_2=X_2-iY_2,
\qquad
Y_1,Y_2\in V^+.
\label{eq:secondtube}
\end{equation}
Equivalently,
\begin{equation}
Z_1\in T_+,
\qquad
Z_2\in T_-.
\end{equation}
Thus the two operator orderings are associated with the two opposite tube assignments,
\begin{align}
\phi(X_1)\phi(X_2)
\quad&\longleftrightarrow\quad
T_-\times T_+,\\
\phi(X_2)\phi(X_1)
\quad&\longleftrightarrow\quad
T_+\times T_-.
\end{align}

\vskip 4pt
Introducing the radially transformed field on the projective cone
\eqref{nullcone},
\begin{equation}
    \mathcal O_\Delta(Q)
    :=
    \int_0^\infty \frac{{\rm d}R}{R}\,R^\Delta\,\phi(RQ),
\end{equation}
we can write the incoming and outgoing wave functions as the two
matrix elements
\begin{equation}\label{eq:cpw-matrix-elements}
\Psi_{\Delta}^{(-)}(X;Q_-)=\langle 0|\phi(X)\mathcal{O}_{\Delta}(Q_-)|0\rangle,
\qquad
\Psi_{\Delta}^{(+)}(X;Q_+)=\langle 0|\mathcal{O}_{\Delta}(Q_+)\phi(X)|0\rangle.
\end{equation}
Here $Q_-$ and $Q_+$ are past- and future-directed null representatives on the spheres $S^\pm_d$. The labels ``$-$'' and ``$+$'' refer to whether $\mathcal{O}_{\Delta}$ acts on the vacuum ket or on the vacuum bra. In the first case it defines a ket wavefunction, naturally interpreted as incoming, while in the second it defines a bra wavefunction, naturally interpreted as outgoing.

\vskip 4pt
To evaluate the wave functions \eqref{eq:cpw-matrix-elements},
we use the position-space expression for the free Wightman
function of a scalar of mass $m>0$,
\begin{equation}
    W_m(Z_1,Z_2)
    =
    \frac{1}{2\pi}\left(\frac{m}{2 \pi}\right)^{\frac{d}{2}}
    \frac{
        K_{\frac{d}{2}}\!\left(m\sqrt{(Z_1-Z_2)^2}\right)
    }{
        \bigl[(Z_1-Z_2)^2\bigr]^{\frac{d}{4}}
    } .
    \label{eq:wightman-position-bessel}
\end{equation}
The tube domains \eqref{eq:T12domain} and \eqref{eq:T21domain}
fix the branch for each Wightman ordering. The incoming and
outgoing wave functions are obtained by taking the radial
Mellin transforms
\begin{equation}
\begin{aligned}
    \Psi_\Delta^{(-)}(Z;Q_-)
    &=
    \int_0^\infty \frac{{\rm d}R}{R}\,R^\Delta\,
    W_{21}(RQ_-,Z),
    \qquad Z\in T_-,
    \\[4pt]
    \Psi_\Delta^{(+)}(Z;Q_+)
    &=
    \int_0^\infty \frac{{\rm d}R}{R}\,R^\Delta\,
    W_{12}(RQ_+,Z),
    \qquad Z\in T_+.
\end{aligned}
\label{eq:cpw-radial-wightman}
\end{equation}
In both cases $Q_\sigma^2=0$, so the invariant separation
\begin{equation}
    (Z-RQ_\sigma)^2=Z^2-2R\,Q_\sigma\cdot Z
\end{equation}
is linear in $R$. To perform the radial Mellin transform \eqref{eq:cpw-radial-wightman}, we use the Schwinger
representation of the modified Bessel function,
\begin{equation}
    \int_0^\infty\frac{{\rm d}t}{t}\,
    t^\beta e^{-t-\frac{x}{t}}
    =
    2x^{\frac{\beta}{2}}K_\beta(2\sqrt{x}),
    \qquad \operatorname{Re}x>0 .
    \label{eq:app-bessel-schwinger}
\end{equation}
We first use \eqref{eq:app-bessel-schwinger} with $\beta=-\frac{d}{2}$ to write the Wightman function as a Schwinger integral.\footnote{We first take $\operatorname{Re}\Delta>0$ and choose
$Z\in T_\sigma$ with $\operatorname{Re}Z^2>0$ and
$\operatorname{Re}(Q_\sigma\cdot Z)<0$, so that the Schwinger
and radial integrals converge. The result extends by analytic
continuation to all $Z\in T_\sigma$.}
The radial Mellin transform then supplies a factor $t^\Delta$,
so the remaining $t$ integral takes the same form with
$\beta=\Delta-d/2$. This gives
\begin{equation}
    \Psi_\Delta^{(\sigma)}(Z;Q_\sigma)
    =
    \frac{\Gamma(\Delta)}{2\pi^{\frac{d+2}{2}}}
    \left(\frac m2\right)^{\frac d2-\Delta}
    \frac{
        (Z^2)^{\frac12(\Delta-\frac d2)}
    }{
        (-2Q_\sigma\cdot Z)^\Delta
    }
    K_{\Delta-\frac d2}\!\left(m\sqrt{Z^2}\right),
    \qquad Z\in T_\sigma .
    \label{eq:cpw-complex-bessel}
\end{equation}

\vskip 4pt
The physical wave functions are the boundary values of
\eqref{eq:cpw-complex-bessel} on real Minkowski space.
To make the prescriptions explicit, take
$Z=X+i\sigma\epsilon e_0$, where $e_0=(1,\mathbf 0)$ and
$\epsilon>0$. Then
\begin{equation}
\begin{aligned}
    Z^2
    &=X^2-2i\sigma\epsilon X^0+\epsilon^2,\\
    -2Q_\sigma\cdot Z
    &=-2Q_\sigma\cdot X+2i\epsilon |Q_\sigma^0|.
\end{aligned}
\end{equation}
Thus the prescription for $X^2$ depends on the ordering, while
$-2Q_\sigma\cdot X$ is approached from the upper half-plane in
both cases. Using $Q_\sigma=\sigma Q$ as in Section~\ref{subsec:g&s} gives
\begin{shaded}
\noindent\emph{Massive conformal primary wave functions.}
\begin{multline}
    \Psi_\Delta^{(\sigma)}(X;Q)
    =
    \frac{\Gamma(\Delta)}{2\pi^{\frac{d+2}{2}}}
    \left(\frac m2\right)^{\frac d2-\Delta}
    \frac{
        \bigl(X^2-i\sigma 0^+\,\mathrm{sgn}(X^0)\bigr)^{
            \frac12(\Delta-\frac d2)}
    }{
        (-2\sigma Q\cdot X+i0^+)^\Delta
    }
    \\
    {}\times
    K_{\Delta-\frac d2}\!\left(
        m\sqrt{X^2-i\sigma 0^+\,\mathrm{sgn}(X^0)}
    \right),
    \qquad \sigma=\pm1 .
    \label{CPWboxed}
\end{multline}
\end{shaded}
\noindent The Bessel-function form of the massive wave functions was given
in \cite[Eq.~(2.19)]{Pasterski:2017kqt}, where the prescription
for $Q\cdot X$ is explicit and the boundary value in $X^2$ unspecified.\footnote{The continuation from imaginary mass in
\cite[Eq.~(2.15)]{Pasterski:2016qvg} selects the outgoing
branch in the future timelike cone. For the same outgoing
plane wave, convergence in the past timelike cone requires
the opposite sign of the imaginary part of the mass.} In \eqref{CPWboxed}, both are fixed by the
Wightman ordering.

\subsection{Radial Mellin representation of massive wave functions}
\label{subsec::massmellin}

The radial Mellin transform employed in the previous section
admits a natural interpretation in the hyperbolic foliation
of Minkowski space. Indeed, the radial Mellin transform
of a function of a bulk point decomposes it into modes of
definite homogeneity. For Mellin weight $s$, we have
\begin{equation}
    \int_0^\infty\frac{{\rm d}R}{R}\,R^s f(R\lambda X)
    =
    \lambda^{-s}
    \int_0^\infty\frac{{\rm d}R}{R}\,R^s f(RX),
    \qquad \lambda>0.
    \label{eq:radial-mellin-homogeneity}
\end{equation}
Upon extrapolating the bulk point to a null ray $X\to Q$,
the Mellin weight $s$ thus acquires the interpretation of
a conformal dimension, as in \eqref{eq:cpw-radial-wightman}.

\vskip 4pt
In computing celestial amplitudes we shall employ the radial
Mellin representation for all bulk points. This allows us to separate
the radial and angular integrations at each interaction
vertex. We begin by applying the radial Mellin transform to
the remaining bulk argument $X=R\widehat X$ of the massive
conformal primary wave function \eqref{CPWboxed}. In
Section~\ref{subsec:radial-reduction} we shall similarly
apply it to both arguments of the Feynman propagator.

\vskip 4pt
On the spacelike slice $\widehat X^2=1$,
the Bessel function has argument $mR$. Setting
${\alpha=\tfrac12(\Delta-\tfrac d2)}$, its radial Mellin transform is
\begin{equation}
    \int_0^\infty \frac{{\rm d}R}{R}\,R^s K_{2\alpha}(mR)
    =
    \frac14\left(\frac m2\right)^{-s}
    \Gamma\!\left(\frac s2+\alpha\right)
    \Gamma\!\left(\frac s2-\alpha\right),
    \qquad
    \operatorname{Re}s>2|\operatorname{Re}\alpha|.
    \label{eq:bessel-radial-mellin}
\end{equation}
In the inverse transform we write the Mellin weight of the Bessel
function as $2s$. The prefactor in \eqref{CPWboxed} contributes
$R^{2\alpha-\Delta}=R^{-\frac{d}{2}}$, so each term in the wave function
has radial dependence $R^{-\frac{d}{2}-2s}$. Restoring the Wightman
prescription gives
\begin{multline}
    \Psi_{\Delta,m}^{(\sigma)}(X;Q)
    =
    \frac{\Gamma(\Delta)}{4\pi^{\frac{d+2}{2}}}
    \int_{c-i\infty}^{c+i\infty}\frac{{\rm d}s}{2\pi i}\,
    \left(\frac m2\right)^{-2(s+\alpha)}
    \Gamma(s+\alpha)\Gamma(s-\alpha)
    \\
    {}\times
    \frac{
        \bigl(X^2-i\sigma 0^+\,\mathrm{sgn}(X^0)\bigr)^{-s+\alpha}
    }{
        (-2\sigma Q\cdot X+i0^+)^\Delta
    },
    \qquad c>|\operatorname{Re}\alpha|.
    \label{cpw:in/out}
\end{multline}
Using this representation, the radial integrations can therefore be carried
out in the same way as for the massless wave functions of
Section~\ref{subsec::masslesscpw}. 

\vskip 4pt
At fixed $\widehat X$, the Bessel function in \eqref{CPWboxed}
depends on $m$ and $R$ through their product. A rescaling of $R$
can therefore be absorbed into a rescaling of $m$, with the
overall power fixed by the prefactor in \eqref{CPWboxed},
\begin{equation}
    \Psi_{\Delta,m}^{(\sigma)}(\lambda X;Q)
    =
    \lambda^{\Delta-d}\,
    \Psi_{\Delta,\lambda m}^{(\sigma)}(X;Q),
    \qquad \lambda>0 .
    \label{eq:cpw-radial-mass-scaling}
\end{equation}
A term of radial degree $-\frac{d}{2}-2s$ thus has mass degree
$\frac{d}{2}-\Delta-2s=-2(s+\alpha)$. Hence \eqref{cpw:in/out} is
also an inverse Mellin transform in $m^2$ with weight $s+\alpha$.
In the next subsection we use its poles in the Mellin variable $s$ to take the
massless limit.

\subsection{Massless wave functions} 
\label{subsec::masslesscpw}

Conformal primary wave functions for massless scalars can
be constructed directly by taking the radial Mellin transform
of the massless Wightman function. 

\vskip 4pt Equivalently, the massless limit can be taken directly in the radial Mellin
representation \eqref{cpw:in/out}, as shown in \cite{Pacifico:2024dyo}. Since the mass enters through
$\left(\frac{m}{2}\right)^{-2(s+\alpha)}$, the small-$m$ expansion is obtained by
moving the $s$ contour to the left. For generic $\Delta$, the two
families of poles give the mass powers
\begin{equation}
\begin{aligned}
    s=-\alpha-n
    &\qquad\longrightarrow\qquad
    \left(\frac{m}{2}\right)^{2n},
    \\
    s=\phantom{-}\alpha-n
    &\qquad\longrightarrow\qquad
    \left(\frac{m}{2}\right)^{d-2\Delta+2n},
    \qquad n=0,1,\ldots .
\end{aligned}
\end{equation}
In the strip $0<\operatorname{Re}\Delta<\frac{d}{2}$, the rightmost pole
is $s=-\alpha$. Moving the contour just past this pole leaves an
integral that vanishes as $m\to0$. We thus obtain
\begin{shaded}
\noindent\emph{Massless conformal primary wave functions.}
\begin{equation}
    \Psi_{\Delta,0}^{(\sigma)}(X;Q)
    =
    \frac{\Gamma(\Delta)\Gamma(\frac d2-\Delta)}
         {4\pi^{\frac{d+2}{2}}}
    \frac{
        \bigl(X^2-i\sigma 0^+\,\mathrm{sgn}(X^0)\bigr)^{\Delta-\frac{d}{2}}
    }{
        (-2\sigma Q\cdot X+i0^+)^\Delta
    } .
    \label{eq:cpw-massless}
\end{equation}
\end{shaded}
\noindent 
Outside the
convergence strip, the massless family is defined by meromorphic
continuation in $\Delta$.\footnote{
This should be distinguished from taking $m\to0$ at fixed
principal-series dimension. For generic $\Delta$, the massive
wavefunction also contains a small-mass branch proportional to
$\left(\frac{m}{2}\right)^{d-2\Delta}(\mp2Q\cdot X+i0^+)^{-\Delta}$.
For $\Delta=\tfrac d2+i\nu$ with $\nu\neq0$, this contribution
oscillates as $m\to0$; at $\nu=0$, the expansion is logarithmic.
See \cite[sec.~4.1]{Pasterski:2017kqt}.
}

\vskip 4pt
For massless scalars, the radial Mellin transform of the Wightman
function naturally yields conformal primary wave functions
in the \emph{shadow basis}. To see this, write $P=\omega q$ on the
future light cone, with $\omega>0$ and $q=(1,\mathbf n)$. The factor
$\omega^{-\Delta}$ in the momentum-space kernel \eqref{eq::cpwP}
combines with $\omega^{d-1}{\rm d}\omega$ from the mass-shell
measure to give the energy Mellin transform of weight $d-\Delta$,
\begin{equation}
    \Phi_{d-\Delta}^{(\sigma)}(X;q)
    =
    \lim_{\epsilon\to0^+}
    \int_0^\infty \frac{{\rm d}\omega}{\omega}\,
    \omega^{d-\Delta}
    e^{-i\sigma\omega q\cdot X-\epsilon\omega}.
    \label{eq::cpwmlstand}
\end{equation}
The remaining integral over the momentum direction $q$ is the
scalar shadow transform of this wave function
\cite[eqs.~(4.4), (4.10)]{Pasterski:2017kqt}. With our
normalisation,
\begin{equation}
    \Psi_{\Delta,0}^{(\sigma)}(X;Q)
    =
    \frac{2^{\Delta-1}\Gamma(\Delta)}
         {i^\Delta(2\pi)^{d+1}}
    \int_{S^d}
    \frac{{\rm d}\Omega_d(q)}{(-2q\cdot Q)^\Delta}\,
    \Phi_{d-\Delta}^{(\sigma)}(X;q).
    \label{eq:cpw-massless-shadow}
\end{equation}
The prescription for the power of $X^2$ in \eqref{eq:cpw-massless}
can also be read off from the energy Mellin transform. Since
$q^0=1$, the factor $e^{-\epsilon\omega}$ in \eqref{eq::cpwmlstand}
amounts to evaluating the plane wave at $X+i\sigma\epsilon e_0$
\cite{Donnay:2018neh,Donnay:2020guq,Pasterski:2020pdk}. This is
the shift into $T_\sigma$ selected by the Wightman ordering, so
the shadow transform inherits the same boundary value
$X^2-i\sigma 0^+\,\mathrm{sgn}(X^0)$.

\vskip 4pt
In the radial Mellin
representation \eqref{cpw:in/out}, a massless external leg is therefore selected by
the residue at $s=-\alpha$. In the celestial amplitude calculations later on, we will take the
massless limit of an external leg by evaluating the residue in its radial Mellin variable at
$s_i=-\alpha_i$.

\subsection{Orthogonality and completeness}
For a scalar of mass $m>0$, the radial Mellin transform
\eqref{eq::cpwP} gives the coefficient of each on-shell plane
wave in the conformal primary wave function
\begin{equation}
    \Psi_{\Delta,m}^{(\sigma)}(X;Q)
    =
    \int\frac{{\rm d}^{d+2}P}{(2\pi)^{d+2}}\,
    \delta_+(P^2+m^2)\,
    e^{-i\sigma P\cdot X}\,\Psi_{\Delta}(P,Q).
    \label{eq:primary-on-shell-superposition}
\end{equation}
For fixed $m>0$, the wave functions of dimensions
$\Delta_\nu=\tfrac d2+i\nu$ and $\Delta_{-\nu}=d-\Delta_\nu$
are related by a shadow transform. Taking $\nu>0$ therefore
counts each shadow pair once and gives a complete basis
\cite[Sec.~3.1]{Pasterski:2017kqt}. For $\nu,\nu'>0$, the overlap
of an incoming wave function of dimension $\Delta_{\nu'}$ with
an outgoing wave function of conjugate dimension $d-\Delta_\nu$
reads 
\begin{multline}
    \int_{\mathbb M^{d+2}}{\rm d}^{d+2}X\,
    \Psi_{\Delta_{\nu'},m'}^{(-)}(X;Q_1)\,
    \Psi_{d-\Delta_\nu,m}^{(+)}(X;Q_2)
    \\
=
    \pi e^{-i\pi d/2}\Gamma(i\nu)\Gamma(-i\nu)\,
    \delta(m'^2-m^2)\,\delta(\nu'-\nu)\,
    \delta_{S^d}(\mathbf n_1,\mathbf n_2).
\label{eq:primary-wavefunction-orthogonality}
\end{multline}
Here $Q_i=(1,\mathbf n_i)$. The overlaps of two incoming or two outgoing wave functions
vanish, since two future-directed massive momenta cannot sum
to zero.

\vskip 4pt
Conversely, we can expand a plane wave in conformal primary wave
functions,
\begin{equation}
    e^{-i\sigma P\cdot X}
    =
    \int_0^\infty {\rm d}\nu\,
    \frac{2e^{\frac{i\pi d}{2}}}{\Gamma(i\nu)\Gamma(-i\nu)}
    \int_{S^d}{\rm d}\Omega_d(\mathbf n)\,
    \Psi_{d-\Delta_\nu}(P,Q)\,
    \Psi_{\Delta_\nu,m}^{(\sigma)}(X;Q).
    \label{eq:primary-inverse-superposition}
\end{equation}
The corresponding expansion of the free Wightman function is 
\begin{equation}
    W_{12}(X,Y)
    =
    \int_0^\infty {\rm d}\nu\,
    \frac{2e^{\frac{i\pi d}{2}}}{\Gamma(i\nu)\Gamma(-i\nu)}
    \int_{S^d}{\rm d}\Omega_d(\mathbf n)\,
    \Psi_{\Delta_\nu,m}^{(-)}(X;Q)\,
    \Psi_{d-\Delta_\nu,m}^{(+)}(Y;Q).
    \label{eq:wightman-primary-resolution}
\end{equation}

\subsection{Two-point function on the celestial sphere} 

Taking the radial Mellin transform of both insertions in the
free Wightman function gives the two-point function on the celestial sphere,
\begin{multline}
    \langle 0|
    \mathcal O_{d-\Delta_\nu}(Q_2)\,
    \mathcal O_{\Delta_{\nu'}}(-Q_1)
    |0\rangle_m \\ =
    \int_0^\infty \frac{{\rm d}R_2}{R_2}\,R_2^{d-\Delta_\nu}
    \int_0^\infty \frac{{\rm d}R_1}{R_1}\,R_1^{\Delta_{\nu'}}
    W_{12}(R_2Q_2,-R_1Q_1).
\end{multline}
For a scalar of mass $m>0$, its momentum-space representation gives, for $\nu,\nu'>0$,
\begin{equation}
\begin{aligned}
    \langle 0|
    \mathcal O_{d-\Delta_\nu}(Q_2)\,
    \mathcal O_{\Delta_{\nu'}}(-Q_1)
    |0\rangle_m &=
    \int\frac{{\rm d}^{d+2}P}{(2\pi)^{d+2}}\,
    \delta_+(P^2+m^2)\,
    \Psi_{\Delta_{\nu'}}(P,Q_1)\,
    \Psi_{d-\Delta_\nu}(P,Q_2)
    \\
    & =
    \frac{e^{-i\pi d/2}}{2}\,
    \Gamma(i\nu)\Gamma(-i\nu)\,
    \delta(\nu'-\nu)\,
    \delta_{S^d}(\mathbf n_1,\mathbf n_2).
\end{aligned}
\label{eq:celestial-two-point}
\end{equation}
The second equality uses the same fixed-mass overlap that enters
\eqref{eq:primary-wavefunction-orthogonality}. Its inverse
coefficient is the measure in the expansion
\eqref{eq:wightman-primary-resolution}.

\subsection{Propagators in the hyperbolic slicing}
\label{subsec:radial-reduction}

To separate the radial and angular integrations at each
interaction vertex, we express the conformal primary wave
functions and the Feynman propagator in a common radial
Mellin basis. Their $i\epsilon$ prescriptions determine the analytic continuations and relative phases with which the contributions from the different regions combine.

\paragraph{Conformal primary wave functions.}
To separate the radial and angular dependence of the external wave functions, it is useful to return to the complex wavefunction 
\begin{equation}
    \Psi_{\Delta,m}^{(\sigma)}(Z;Q)
    =
    \frac{1}{(-2\sigma Q\cdot Z)^\Delta}
    \int\frac{{\rm d}s}{2\pi i}\,
    w(s)\,\left(Z^2\right)^{-s+\alpha},
    \qquad Z\in T_\sigma,
    \label{eq:cpw-complex2}
\end{equation}
where $w(s)$ collects the mass dependence and normalisation
in the radial Mellin representation \eqref{cpw:in/out},
\begin{equation}
    w(s)
    =
    \frac{\Gamma(\Delta)}{4\pi^{\frac{d+2}{2}}}
    \left(\frac{m}{2}\right)^{-2(s+\alpha)}
    \Gamma(s+\alpha)\Gamma(s-\alpha),
    \qquad
    \alpha=\tfrac12\left(\Delta-\tfrac d2\right).
    \label{eq:general-contact-weight}
\end{equation}

To express the angular dependence we use the scalar
EAdS kernel
\begin{equation}\label{eq:eadskernel}
    K_\Delta(Z,Q)=(-2Q\cdot Z)^{-\Delta},
    \qquad Z^2=-1.
\end{equation}
We now take the boundary value $Z\to X=R\widehat X$ from $T_\sigma$
in \eqref{eq:cpw-complex2}. On the timelike sheets $\mathcal A_\pm$, the point
$\pm\widehat X$ lies on the future unit hyperboloid. In the space-like region ${\cal D}$, the Wightman prescription gives
\begin{equation}
    (-2\sigma Q\cdot\widehat X+i0^+)^{-\Delta}
    =
    e^{-\frac{i\pi\Delta}{2}}
    (0^++2i\sigma Q\cdot\widehat X)^{-\Delta}
    =
    e^{-\frac{i\pi\Delta}{2}}K_\Delta(-i\sigma\widehat X,Q).
\end{equation}
The angular kernels on the respective slices are thus
\begin{equation}
\begin{aligned}
    K_{\Delta,\sigma}^{\mathcal A_\pm}(\widehat X,Q)
    &=K_\Delta(\pm\widehat X,Q),\\
    K_{\Delta,\sigma}^{\mathcal D}(\widehat X,Q)
    &=K_\Delta(-i\sigma\widehat X,Q).
\end{aligned}
\label{eq:ex-main-angular-legs}
\end{equation}

Combining the radial and angular factors gives the external wave
function in each region,
\begin{equation}
    \Psi_{\Delta,m}^{(\sigma)}(R\widehat X;Q)
    =
    e^{-\frac{i\pi\Delta}{2}}
    \int\frac{{\rm d}s}{2\pi i}\,w(s)\,R^{-2s-\frac{d}{2}}
    \begin{cases}
        e^{\pm i\pi\sigma\left(s+\frac d4\right)}
        K_{\Delta,\sigma}^{\mathcal A_\pm}(\widehat X,Q),
        & \widehat X\in\mathcal A_\pm,\\[4pt]
        K_{\Delta,\sigma}^{\mathcal D}(\widehat X,Q),
        & \widehat X\in\mathcal D.
    \end{cases}
    \label{eq:region-factorisation}
\end{equation}

Each external wave function in \eqref{eq:region-factorisation}
contributes the factor $e^{-\frac{i\pi\Delta_i}{2}}$ in every region.
For $n$ external legs their product is
\begin{equation}
    \prod_{i=1}^{n} e^{-\frac{i\pi\Delta_i}{2}}
    =e^{-\frac{i\pi\Sigma_\Delta}{2}},
    \qquad
    \Sigma_\Delta=\sum_{i=1}^{n}\Delta_i .
    \label{eq:general-contact-external-phase}
\end{equation}
At a vertex in region $\mathcal R$, we write the remaining radial
factor as $e^{i\pi\theta_n^{\mathcal R}}$, with 
\begin{equation}
    \theta_n^{\mathcal A_\pm}
    =\pm\sum_{i=1}^{n}\sigma_i\left(s_i+\frac d4\right),
    \qquad
    \theta_n^{\mathcal D}=0.
    \label{eq:general-contact-radial-phases}
\end{equation}

\paragraph{Internal Feynman propagator.}
For a scalar of mass $M$, the Feynman propagator admits the radial reduction \cite{Iacobacci:2024nhw}
\begin{equation}
    G_T^{(M)}(X,Y)
    =
    \int_{-\infty}^{\infty}\frac{{\rm d}\nu}{2\pi}\,
    \rho_\nu^{(M)}(z_X,z_Y)\,\Omega_{\nu,0}(\chi_F),
    \label{eq:ex-main-radial-spectral}
\end{equation}
where 
\begin{equation}
   z_X=\sqrt{X^2+i0^+},
    \quad
    z_Y=\sqrt{Y^2+i0^+}, 
\end{equation}
and the angular invariant and its prescription are
\begin{equation}
    \chi_F
    =
    \frac{\widehat X\cdot\widehat Y-i0^+}
    {\sqrt{\widehat X^2+i0^+}\sqrt{\widehat Y^2+i0^+}}.
    \label{eq:ex-main-spectral-invariant}
\end{equation}
In our normalisation the scalar AdS harmonic function is\footnote{The function \eqref{eq:ex-main-omega-normalization} is a Legendre function of the first kind of degree $-\frac12+i\nu$, also known as a conical or Mehler function \cite{Mehler:1881}. For points of Euclidean AdS, where $\chi\leq-1$, it reads
\begin{equation*}
    \Omega_{\nu,0}(\chi)
    =
    \frac{\Gamma(\frac d2+i\nu)\Gamma(\frac d2-i\nu)}
         {2(2\pi)^{\frac{d+1}{2}}\Gamma(i\nu)\Gamma(-i\nu)}\,
    (\chi^2-1)^{-\frac{d-1}{4}}\,
    P^{\frac{1-d}{2}}_{-\frac12+i\nu}(-\chi) .
\end{equation*}
Up to the normalisation, this is the Wightman function of a scalar field in de Sitter space evaluated at purely imaginary points of its tubes of analyticity \cite[Eq.~(81)]{Moschella:2024kvk}.}
\begin{equation}
    \Omega_{\nu,0}(\chi)
    =
    \frac{\Gamma(\frac d2+i\nu)\Gamma(\frac d2-i\nu)}
    {(4\pi)^{\frac{d+1}{2}}\Gamma(\frac{d+1}{2})
     \Gamma(i\nu)\Gamma(-i\nu)}
    {}_2F_1\!\left(
        \frac d2+i\nu,\frac d2-i\nu;
        \frac{d+1}{2};\frac{1+\chi}{2}
    \right).
    \label{eq:ex-main-omega-normalization}
\end{equation}
For Euclidean AdS points its argument is
$\chi=\widehat X\cdot\widehat Y$. In
\eqref{eq:ex-main-radial-spectral} the prescribed invariant $\chi_F$
gives its continuation for each choice of regions containing $X$
and $Y$.

\vskip 4pt
The radial density factorises into a function of $z_X$ and a function of $z_Y$. For $M>0$ it is given by
\begin{align}
    \rho_\nu^{(M)}(z_X,z_Y)
    &=
    2(z_Xz_Y)^{-\frac{d}{2}}K_{i\nu}(Mz_X)K_{i\nu}(Mz_Y)
    \label{eq:ex-main-rho-bessel}\\
    &=
    \int\frac{{\rm d}s\,{\rm d}\bar s}{(2\pi i)^2}\,
    w_{\nu,M}(s,\bar s)\,
    z_X^{-\frac{d}{2}-2s}\,z_Y^{-\frac{d}{2}-2\bar s}.
    \label{eq:ex-main-rho-mellin}
\end{align}
Here $s$ and $\bar s$ are the radial Mellin variables associated
with the two endpoints $X$ and $Y$, respectively. The internal
weight is
\begin{equation}
    w_{\nu,M}(s,\bar s)
    =
    \frac12
    \Gamma\!\left(s\pm\frac{i\nu}{2}\right)
    \Gamma\!\left(\bar s\pm\frac{i\nu}{2}\right)
    \left(\frac M2\right)^{-2(s+\bar s)}.
    \label{eq:ex-main-internal-weight}
\end{equation}
At $X=R\widehat X$, the Feynman prescription gives $z_X=iR$ on
both timelike sheets and $z_X=R$ in the spacelike region. Hence
\begin{align}
    z_X^{-\frac{d}{2}-2s}
    &=
    R^{-\frac{d}{2}-2s}
    \begin{cases}
        e^{-i\pi\left(s+\frac{d}{4}\right)}, & \widehat X\in\mathcal A_\pm,\\
        1,                 & \widehat X\in\mathcal D .
    \end{cases}
\\
    z_Y^{-\frac{d}{2}-2{\bar s}}
    &=
    R^{-\frac{d}{2}-2{\bar s}}
    \begin{cases}
        e^{-i\pi\left({\bar s}+\frac{d}{4}\right)}, & \widehat Y\in\mathcal A_\pm,\\
        1,                 & \widehat Y\in\mathcal D .
    \end{cases}
\end{align}
At each endpoint, the internal propagator has the same radial
power as the external wave function in \eqref{eq:region-factorisation}.
Its phase on the timelike sheets is fixed by the Feynman prescription
and is the same on $\mathcal A_+$ and $\mathcal A_-$.

\subsection{Diagrammatic rules in the radial Mellin basis}
\label{subsec:radial-mellin-rules}

Consider a scalar interaction without derivatives at a point
$X=R\widehat X$. From \eqref{eq:region-factorisation} and
\eqref{eq:ex-main-rho-mellin}, each leg attached to the vertex
contributes a power $R^{-\frac{d}{2}-2s_i}$, irrespective of its mass
and of whether it is internal or external. For an internal
line, $s_i$ denotes the Mellin variable associated with the
endpoint at $X$.

\vskip 4pt
For a vertex with $n$ legs, the measure
${\rm d}^{d+2}X=R^{d+1}{\rm d}R\,{\rm d}\widehat X$
thus gives the same radial integral in all three regions,
\begin{equation}
    \int_0^\infty\frac{{\rm d}R}{R}\,
    R^{d+2-\frac{nd}{2}-2\sum_{i=1}^n s_i}
    =
    i\pi\,\delta\!\left(\sum_{i=1}^n s_i-\kappa_n\right).
    \label{eq:contact-radial-integral}
\end{equation}
There is therefore one constraint on the Mellin variables
at each interaction vertex,
\begin{equation}
    \sum_{i=1}^n s_i=\kappa_n,
    \qquad
    \kappa_n=1-\frac{(n-2)d}{4}.
    \label{eq:contact-radial-constraint}
\end{equation}
The delta function in \eqref{eq:contact-radial-integral}
is understood along the Mellin contours. To make its
normalisation explicit, write
\begin{equation}
    s_i=c_i+i\xi_i,
    \qquad
    \xi_i\in\mathbb R,
    \qquad
    \sum_{i=1}^n c_i=\kappa_n.
    \label{eq:contact-radial-contours}
\end{equation}
Setting $R=e^u$, the radial integral then becomes
\begin{equation}
    \int_{-\infty}^{+\infty}{\rm d}u\,
    e^{-2iu\sum_{i=1}^n\xi_i}
    =
    \pi\,\delta\!\left(\sum_{i=1}^n\xi_i\right).
    \label{eq:contact-radial-delta}
\end{equation}
With the measure ${\rm d}s_i/(2\pi i)={\rm d}\xi_i/(2\pi)$,
using the delta function to perform one Mellin integral
therefore gives a factor of $1/2$.

\vskip 4pt
The above results allow us to write down the radial Mellin
representation of a scalar Feynman diagram directly.
To each interaction vertex $v$ we assign a region
$\mathcal R_v\in\{\mathcal A_+,\mathcal A_-,\mathcal D\}$.
For a given assignment, the diagrammatic rules are as
follows, suppressing the usual coupling constants and
symmetry factors.

\paragraph{External lines.}
To each external leg $i$ attached to the vertex $v$
we associate the factor
\begin{equation}
    e^{-i\pi\Delta_i/2}\,
    \frac{{\rm d}s_i}{2\pi i}\,w_i(s_i)\,
    K_{\Delta_i,\sigma_i}^{\mathcal R_v}
    (\widehat X_v,Q_i),
    \label{eq:rules-external-line}
\end{equation}
where the weight and angular kernel are given in
\eqref{eq:general-contact-weight} and
\eqref{eq:ex-main-angular-legs}, respectively.
For a massless external leg we replace
${\rm d}s_i\,w_i(s_i)/(2\pi i)$ by the residue of
$w_i(s_i)$ at $s_i=-\alpha_i$, as in
section~\ref{subsec::masslesscpw}, setting
$s_i=-\alpha_i$ also in the vertex factor below.

\paragraph{Internal lines.}
To each internal line of mass $M>0$ joining two
interaction points $X$ and $Y$ we associate the factor
\begin{equation}
    \frac{{\rm d}\nu}{2\pi}\,
    \frac{{\rm d}s\,{\rm d}\bar s}{(2\pi i)^2}\,
    w_{\nu,M}(s,\bar s)\,
    \Omega_{\nu,0}(\chi_F),
    \label{eq:rules-internal-line}
\end{equation}
with $w_{\nu,M}$ given in
\eqref{eq:ex-main-internal-weight} and $\chi_F$ in
\eqref{eq:ex-main-spectral-invariant}.
The spectral parameter $\nu\in\mathbb R$ is common to
both endpoints, while $s$ and $\bar s$ are associated
with $X$ and $Y$, respectively.

\paragraph{Interaction vertices.}
To each interaction vertex $v$ with $n$ legs we
associate the factor
\begin{equation}
    {\rm d}\widehat X_v\,
    i\pi\,\delta\!\left(\sum_{i=1}^n s_i-\kappa_n\right)
    e^{i\pi\theta_v^{\mathcal R_v}},
    \qquad
    \widehat X_v\in\mathcal R_v,
    \label{eq:rules-vertex}
\end{equation}
where $\kappa_n$ is given in
\eqref{eq:contact-radial-constraint} and
\begin{equation}
    \theta_v^{\mathcal A_\pm}
    =
    \pm\sum_{i\in{\rm ext}(v)}
    \sigma_i\left(s_i+\frac d4\right)
    -\sum_{i\in{\rm int}(v)}
    \left(s_i+\frac d4\right),
    \qquad
    \theta_v^{\mathcal D}=0.
    \label{eq:rules-vertex-phase}
\end{equation}
The two sums run over the external legs and the
endpoints of internal lines attached to the vertex $v$,
respectively. The relative sign between the phases
of the external legs on $\mathcal A_+$ and
$\mathcal A_-$ follows from the Wightman prescription,
while the phase of each internal line is the same on
both sheets owing to the Feynman prescription.

\vskip 4pt
The contribution of the diagram is obtained by
integrating the product of the above factors over
the hyperbolic slices, the radial Mellin variables
and the spectral parameters, and summing over all
assignments of regions to the interaction vertices.

\paragraph{Choice of Mellin contours.}
Consider first a diagram in which all particles are
massive. For each external leg the fundamental strip
of the radial Mellin representation
\eqref{eq:region-factorisation} requires
$\mathrm{Re}\,s_i>|\mathrm{Re}\,\alpha_i|$.
For each internal line, since the spectral parameter
$\nu$ is real, the corresponding requirements
from \eqref{eq:ex-main-rho-mellin} are
$\mathrm{Re}\,s>0$ and $\mathrm{Re}\,\bar s>0$.

\vskip 4pt
Since the radial Mellin variables associated with the
two endpoints of each internal line are independent,
compatibility with the radial constraints
\eqref{eq:contact-radial-constraint} can be examined
at each vertex separately. For a vertex $v$ with
$n$ legs this requires
\begin{equation}
    \mathrm{Re}\,\kappa_n >
    \sum_{i\in{\rm ext}(v)}
    |\mathrm{Re}\,\alpha_i|.
    \label{eq:general-contact-contour-condition}
\end{equation}
For external dimensions on the principal series,
$\Delta_i=\frac{d}{2}+i\nu_i$, with $\nu_i\in\mathbb R$,
this condition reduces to
\begin{equation}
    0<d<\frac{4}{n-2},
    \qquad n\geq3.
    \label{eq:radial-contour-dimension}
\end{equation}
One initially works in the domain in which these
conditions are satisfied at every vertex and define
the expressions at other values of $d$ by analytic
continuation, keeping the $\nu_i$ fixed. In performing
this continuation, the Mellin contours are deformed
so as to preserve the separation of the pole sequences,
with the corresponding residue contributions included
whenever poles cross the original contours.

\vskip 4pt
In this representation all dependence on the particle
masses is contained in the radial Mellin weights
\eqref{eq:general-contact-weight} and
\eqref{eq:ex-main-internal-weight}. In the following
sections we show how the angular integrals can be
expressed in terms of EAdS Witten diagrams and their
analytic continuations for contact interactions of
arbitrary multiplicity and for four-point scalar
exchange.

\section{Contact diagrams}
\label{sec:general-contact}

For a scalar contact interaction without derivatives,
the celestial amplitude is given, suppressing the
overall vertex factor, by
\begin{equation}
    \mathcal V_n^{\boldsymbol{\sigma}}
    =
    \int_{\mathbb M^{d+2}} {\rm d}^{d+2}X\,
    \prod_{i=1}^{n}
    \Psi_{\Delta_i,m_i}^{(\sigma_i)}(X;Q_i),
    \label{eq:general-contact-integral}
\end{equation}
where $\boldsymbol{\sigma}=(\sigma_1,\ldots,\sigma_n)$
specifies the assignment of incoming ($\sigma_i=-1$)
and outgoing ($\sigma_i=+1$) particles.

\vskip 4pt
For massive external particles, applying the diagrammatic
rules of Section~\ref{subsec:radial-mellin-rules} gives
\begin{multline}
    \mathcal V_n^{\boldsymbol{\sigma}}
    =
    e^{-\frac{i\pi\Sigma_\Delta}{2}}
    \int \prod_{i=1}^{n}
    \left[
        \frac{{\rm d}s_i}{2\pi i}\,w_i(s_i)
    \right]
    i\pi\,\delta\!\left(\sum_{i=1}^{n}s_i-\kappa_n\right)
    \\
    {}\times
    \sum_{\mathcal R\in\{\mathcal A_+,\mathcal A_-,\mathcal D\}}
    e^{i\pi\theta_n^{\mathcal R}}
    \int_{\mathcal R}{\rm d}\widehat X\,
    \prod_{i=1}^{n}
    K_{\Delta_i,\sigma_i}^{\mathcal R}(\widehat X,Q_i).
    \label{eq:general-contact-MB}
\end{multline}
Since all legs are external, the vertex phase
\eqref{eq:rules-vertex-phase} reduces to
\eqref{eq:general-contact-radial-phases}.
For external dimensions on the principal series,
the condition \eqref{eq:radial-contour-dimension}
on the Mellin contours is $0<d<4/(n-2)$.\footnote{Since $2\kappa_n$ is the mass dimension of the coupling of a non-derivative interaction of $n$ scalar fields in $d+2$ dimensions, this is the requirement that the coupling is relevant. For $n=4$ the domain is $d<2$, so that the quartic interaction in four-dimensional Minkowski space, for which $d=2$ and the coupling is marginal, lies at its boundary and is reached by the analytic continuation in $d$ described above.}
Massless external legs are obtained by taking the
corresponding residues at $s_i=-\alpha_i$.

\vskip 4pt
In the following we express the angular integrals
in \eqref{eq:general-contact-MB} in terms of the
contact Witten diagram in EAdS (the $D$-function)
and its analytic continuations. After summing over
the three regions of Minkowski space, we specialise
to the three- and four-point amplitudes.

\subsection{Angular integrals}
\label{subsec:general-contact-angular}

Both timelike regions ${\cal A}_\pm$ reduce to the same angular integral
over the future unit hyperboloid. Writing 
\begin{equation}
    \widehat X_{\mathcal A_\pm}=\pm\widehat Y,
    \qquad
    \widehat Y\in H_{d+1},
\end{equation}
the common angular integral is
\begin{equation}
    {\cal D}_n(\Delta_i;Q_i)
=
\int_{H_{d+1}}\mathrm d\hat Y
\prod_{i=1}^n K_{\Delta_i}(\hat Y,Q_i),
    \label{eq:general-contact-D}
\end{equation}
which is the standard $D$-function \cite{DHoker:1999kzh,Penedones:2010ue}. Introducing a Schwinger parameter for each external leg gives
\begin{equation}
    \mathcal D_n
    =
    \frac{1}{\prod_i\Gamma(\Delta_i)}
    \int_0^\infty
    \prod_{i=1}^{n}
    \left(
        \frac{{\rm d}t_i}{t_i}\,t_i^{\Delta_i}
    \right)
    \int_{H_{d+1}}{\rm d}\widehat Y\,
    \exp\!\left[
        2\sum_{i=1}^{n}t_iQ_i\cdot\widehat Y
    \right].
    \label{eq:general-contact-Schwinger-hyperboloid}
\end{equation}
To evaluate the integral over $\widehat Y$, define
\begin{equation}
    P=\sum_{i=1}^{n}t_iQ_i,
    \qquad
    F=-P^2=\sum_{i<j}t_it_jQ_{ij},
    \qquad
    Q_{ij}=-2Q_i\cdot Q_j.
\end{equation}
For positive Schwinger parameters $P$ is future-directed and timelike.
The exponential therefore decays over the future
hyperboloid, and Lorentz invariance implies that the
integral depends only on $F$. We denote it by
\begin{equation}
    \mathcal J_E(F)
    =
    \int_{H_{d+1}}{\rm d}\widehat Y\,
    e^{2P\cdot\widehat Y}
    =
    \pi^{\frac d2}
    \int_0^\infty\frac{{\rm d}u}{u}\,
    u^{-\frac d2}e^{-u-F/u}.
    \label{eq:general-contact-E-kernel}
\end{equation}
Substituting into
\eqref{eq:general-contact-Schwinger-hyperboloid}
this gives,\footnote{In particular, rescaling the Schwinger parameters $t_i=\sqrt{u}\,\tau_i$ separates the auxiliary integral:
\begin{equation}
    \int_0^\infty\frac{{\rm d}u}{u}\,
    u^{\frac{\Delta_1+\ldots +\Delta_n -d}{2}}e^{-u}
    =
    \Gamma\!\left(\frac{\Delta_1+\ldots +\Delta_n-d}{2}\right).
\end{equation}
Renaming $\tau_i$ as $t_i$ then gives \eqref{eq:general-contact-Schwinger}.} for generic
parameters at $n\geq3$,
\begin{equation}
    \mathcal D_n
    =
    \frac{
        \pi^{\frac d2}
        \Gamma\!\left(\frac{\Delta_1+\ldots+\Delta_n-d}{2}\right)
    }{
        \prod_i\Gamma(\Delta_i)
    }
    \int_0^\infty
    \prod_{i=1}^{n}
    \left(
        \frac{{\rm d}t_i}{t_i}\,t_i^{\Delta_i}
    \right)
    \exp\!\left[
        -\sum_{i<j}t_it_jQ_{ij}
    \right].
    \label{eq:general-contact-Schwinger}
\end{equation}

\vskip 4pt
In the spacelike region, the angular integral reads
\begin{equation}
    \mathcal H_n^{\boldsymbol{\sigma}}(\Delta_i;Q_i)
    =
    \int_{{\cal D}}{\rm d}\widehat X\,
    \prod_{i=1}^{n}
    \frac{1}{
        (-2\sigma_iQ_i\cdot\widehat X+i0^+)^{\Delta_i}
    }.
    \label{eq:general-contact-H}
\end{equation}
The Wick rotation of the embedding coordinates suggests a relation to the Euclidean hyperboloid integral
\eqref{eq:general-contact-D}:
\begin{equation}
    \widehat X=\pm i\widehat Y,
    \qquad
    \widehat Y^2=-1,
    \qquad
    \widehat X^2=+1.
\end{equation}
Under this continuation, the oscillatory Schwinger factors
become real exponentials. For mixed incoming and outgoing
legs, however, these need not decay. We therefore determine
the continuation and its phases from a global evaluation
of the regulated integral, retaining the boundary values
specified by the original $i0^+$ prescriptions. Introducing
\begin{equation}
    P_{\boldsymbol{\sigma}}
    =
    \sum_{i=1}^{n}\sigma_i t_iQ_i,
    \qquad
    \mathcal J_{{\cal D}}(P)
    =
    \int_{{\cal D}}{\rm d}\widehat X\,
    e^{-2iP\cdot\widehat X},
    \label{eq:general-contact-dS-kernel}
\end{equation}
we obtain
\begin{equation}
    \mathcal H_n^{\boldsymbol{\sigma}}
    =
    \frac{e^{-\frac{i\pi}{2}\Sigma_\Delta}}
         {\prod_i\Gamma(\Delta_i)}
    \int_0^\infty
    \prod_{i=1}^{n}
    \left(
        \frac{{\rm d}t_i}{t_i}\,t_i^{\Delta_i}
    \right)
    \mathcal J_D(P_{\boldsymbol{\sigma}}).
    \label{eq:general-contact-H-Schwinger}
\end{equation}
The exponential kernel can be evaluated globally by
implementing the hyperboloid constraint with a delta
function:
\begin{align}
    \mathcal J_{{\cal D}}(P)
    &=
    2\int_{\mathbb M^{d+2}}{\rm d}^{d+2}X\,
    \delta(X^2-1)e^{-2iP\cdot X}
    \nonumber\\
    &=
    \frac{1}{\pi}
    \int_{-\infty}^{+\infty}{\rm d}\lambda\,
    e^{-i\lambda}
    \int_{\mathbb M^{d+2}}{\rm d}^{d+2}X\,
    e^{i\lambda X^2-2iP\cdot X}.
    \label{eq:general-contact-dS-constraint}
\end{align}
The factor of two converts the ambient delta-function
measure into the induced hyperboloid measure.
Performing the Gaussian integral and collecting the
positive and negative values of the Fourier parameter gives
\begin{equation}
    \mathcal J_{{\cal D}}(P)
    =
    \pi^{\frac d2}
    \int_0^\infty\frac{{\rm d}\lambda}{\lambda}\,
    \lambda^{-\frac d2}
    \left[
        e^{+\frac{i\pi d}{4}}
        e^{-i(\lambda+P^2/\lambda)}
        +
        e^{-\frac{i\pi d}{4}}
        e^{+i(\lambda+P^2/\lambda)}
    \right].
    \label{eq:general-contact-dS-Fourier}
\end{equation}
For $F=-P^2>0$, the first contour in
\eqref{eq:general-contact-dS-Fourier} can be rotated
clockwise and the second counterclockwise:
\begin{equation}
    \lambda=-iu,
    \qquad
    \lambda=+iu,
    \qquad u>0,
    \label{eq:general-contact-contour-rotations}
\end{equation}
respectively. Both exponentials then become the decaying
exponential in \eqref{eq:general-contact-E-kernel}.
The rotation of the power of $\lambda$ supplies an
additional phase, giving
\begin{equation}
    \mathcal J_D(P)
    =
    e^{+\frac{i\pi d}{2}}
    \mathcal J_E(-P^2+i0^+)
    +
    e^{-\frac{i\pi d}{2}}
    \mathcal J_E(-P^2-i0^+).
    \label{eq:general-contact-kernel-continuation}
\end{equation}

\vskip 4pt
The sides of the continuation are fixed by convergence
near $\lambda=0$: the first term in
\eqref{eq:general-contact-dS-Fourier} is damped when
$\operatorname{Im}F>0$, and the second when
$\operatorname{Im}F<0$. For the vector entering
\eqref{eq:general-contact-H-Schwinger}, the invariant
argument becomes
\begin{equation}
    F_{\boldsymbol{\sigma}}(t_i)
    =
    -P_{\boldsymbol{\sigma}}^2
    =
    \sum_{i<j}
    \sigma_i\sigma_j t_it_jQ_{ij}.
    \label{eq:general-contact-signed-form}
\end{equation}
For mixed incoming and outgoing legs, this expression
can take either sign on the Schwinger integration domain.
The Euclidean kernel must therefore be continued with
the boundary values prescribed by
\eqref{eq:general-contact-kernel-continuation}.

\vskip 4pt
The two boundary values obtained above define the
corresponding continuations of the Euclidean angular
integral:
\begin{equation}
    \mathcal D_{n,\boldsymbol{\sigma}}^{(\pm)}
    =
    \frac{1}{\prod_i\Gamma(\Delta_i)}
    \int_0^\infty
    \prod\limits_{i=1}^{n}
    \left(
        \frac{{\rm d}t_i}{t_i}\,t_i^{\Delta_i}
    \right)
    \mathcal J_E\!\left(
        F_{\boldsymbol{\sigma}}(t_i)\mp i0^+
    \right).
    \label{eq:general-contact-boundary-values}
\end{equation}
Substituting \eqref{eq:general-contact-kernel-continuation}
into \eqref{eq:general-contact-H-Schwinger} then gives,
for generic parameters at $n\geq3$,
\begin{equation}
    \mathcal H_n^{\boldsymbol{\sigma}}
    =
    e^{-i\pi\Sigma_\Delta/2}
    \left[
          e^{+\frac{i\pi d}{2}}
        \mathcal D_{n,\boldsymbol{\sigma}}^{(-)}
        +
          e^{-\frac{i\pi d}{2}}
        \mathcal D_{n,\boldsymbol{\sigma}}^{(+)}
    \right].
        \label{eq:general-contact-H-continuation}
\end{equation}

\subsection{Sum over regions}

We now combine the contributions from the different
spacetime regions. The two timelike regions multiply
the same angular integral $\mathcal D_n$, and their
phases in \eqref{eq:region-factorisation} sum to a cosine.
Adding the spacelike contribution
\eqref{eq:general-contact-H-continuation}, the complete
angular factor is
\begin{equation}
    \begin{aligned}
    \mathcal K_n^{\boldsymbol{\sigma}}(\boldsymbol s;Q_i)
    =
    e^{-\frac{i\pi}{2}\Sigma_\Delta}
    \Biggl[
        2\cos\!\left(
            \pi\sum_{i=1}^{n}
            \sigma_i\left(s_i+\frac d4\right)
        \right)\mathcal D_n
        +
         e^{+\frac{i\pi d}{2}}
        \mathcal D_{n,\boldsymbol{\sigma}}^{(-)}
        +
         e^{-\frac{i\pi d}{2}}
        \mathcal D_{n,\boldsymbol{\sigma}}^{(+)}
    \Biggr].
    \end{aligned}
    \label{eq:general-contact-region-sum}
\end{equation}

Substituting the sum over regions
\eqref{eq:general-contact-region-sum} into
\eqref{eq:general-contact-MB}, we obtain
\begin{shaded}
    \begin{equation}
    \mathcal V_n^{\boldsymbol{\sigma}}
    =
    \int \prod_{i=1}^{n}
    \left[\frac{{\rm d}s_i}{2\pi i}\,w_i(s_i)\right]
    i\pi\,\delta\!\left(\sum_{i=1}^{n}s_i-\kappa_n\right)
    \mathcal K_n^{\boldsymbol{\sigma}}(\boldsymbol s;Q_i).
    \label{eq:general-contact-master}
\end{equation}   
\end{shaded}

At arbitrary multiplicity, the region sum
\eqref{eq:general-contact-region-sum} simplifies when all external signs agree or a single leg has the opposite sign. In these cases the required continuation involves at most one point on the celestial sphere, so
homogeneity fixes both boundary values in terms of the Euclidean $D$-function at the original $Q_i$. 

\paragraph{All legs incoming or all outgoing.}
The all-incoming and all-outgoing integrals vanish:
\begin{equation}
    \mathcal V_n^{(+,\ldots,+)}
    =
    \mathcal V_n^{(-,\ldots,-)}
    =
    0.
    \label{eq:general-contact-same-sign}
\end{equation}
This follows directly from the on-shell plane-wave representation:
a sum of future-directed massive momenta cannot vanish.
In the calculation above, the same result follows
from the cancellation between the timelike and spacelike
contributions. Indeed, the radial constraint gives
\begin{equation}
    \sum_i\left(s_i+\frac d4\right)
    =
    1+\frac d2,
\end{equation}
while both continued angular integrals reduce to
$\mathcal D_n$. Consequently, on the radial constraint,
\begin{equation}
    \begin{aligned}
    \mathcal K_n^{(+,\ldots,+)}
    =
    \mathcal K_n^{(-,\ldots,-)}
    &=
    2e^{-\frac{i\pi}{2}\Sigma_\Delta}
    \left[
        \cos\!\left(\pi+\frac{\pi d}{2}\right)
        +
        \cos\!\left(\frac{\pi d}{2}\right)
    \right]\mathcal D_n
    \\
    &=0.
    \end{aligned}
\end{equation}
The Mellin integrand therefore vanishes for both sign
choices, giving \eqref{eq:general-contact-same-sign}.

\paragraph{One incoming or one outgoing leg.} Take leg $a$ to be incoming and all other legs to be outgoing.
In this case both continuations of the Euclidean $D$-function
can be obtained by rotating $Q_a$ alone. To see this, write the
Schwinger quadratic form as $F=A+B$, where
\begin{equation}
    A=\sum_{\substack{i<j\\ i,j\neq a}}t_it_jQ_{ij},
    \qquad
    B=t_a\sum_{j\neq a}t_jQ_{aj}.
\end{equation}
The Euclidean angular integral has argument $F=A+B$,
whereas the single-incoming configuration gives
$F_{\boldsymbol{\sigma}}=A-B$. Thus the required continuation
changes the sign of $B$ while leaving $A$ fixed. For positive Schwinger parameters and generic Euclidean
boundary points, $A,B>0$. The two prescribed boundary values
$F_{\boldsymbol{\sigma}}\pm i0^+$ can therefore be reached along
\begin{equation}
    F_\pm(\theta)=A+e^{\pm i\theta}B,
    \qquad
    0\leq\theta\leq\pi.
\end{equation}
Indeed, $\operatorname{Im}F_\pm(\theta)=\pm B\sin\theta$,
so the endpoint $A-B$ is approached from the appropriate
half-plane. These paths can be realised by the complex rescaling $Q_a\to e^{\pm i\theta}Q_a$, with all other boundary vectors
fixed. Along this rescaling, the defining hyperboloid
integral gives
\begin{equation}
    \mathcal D_n(\ldots,e^{\pm i\theta}Q_a,\ldots)
    =
    e^{\mp i\theta\Delta_a}\mathcal D_n(Q_i),
\end{equation}
where the branch is followed continuously from $\theta=0$. Taking $\theta\to\pi$ therefore yields
\begin{equation}
    \mathcal D_{n,\boldsymbol{\sigma}}^{(-)}
    =
    e^{-i\pi\Delta_a}\mathcal D_n,
    \qquad
    \mathcal D_{n,\boldsymbol{\sigma}}^{(+)}
    =
    e^{+i\pi\Delta_a}\mathcal D_n.
    \label{eq:general-contact-single-leg-continuation}
\end{equation}
Using the radial constraint in
\eqref{eq:general-contact-region-sum}, we obtain
\begin{equation}
    \mathcal K_n^{\boldsymbol{\sigma}}
    =
    4e^{-\frac{i\pi}{2}\Sigma_\Delta}
    \sin\!\bigl[\pi(s_a-\alpha_a)\bigr]\,
    \sin\!\bigl[\pi(s_a+\alpha_a)\bigr]\,
    \mathcal D_n.
    \label{eq:general-contact-single-incoming}
\end{equation}
The configuration with a single outgoing leg follows by
reversing all external signs and changing variables
$X\to-X$. 

\vskip 4pt
Note that the two sine factors \eqref{eq:general-contact-single-incoming} cancel both families of poles in the external
weight $w_a(s_a)$. In particular, the residue at $s_a=-\alpha_a$
that selects a massless incoming leg (see section \ref{subsec::masslesscpw}) vanishes, as required for the
decay of a massless particle into massive particles. 

\vskip 4pt
The configurations considered above exhaust all possible
assignments of incoming and outgoing particles at three points. In Section~\ref{sec:3pt-contact} we evaluate the three-point amplitude for arbitrary masses and discuss the
various massless limits. At four points we encounter for the first time configurations
with two incoming and two outgoing particles, for which the
analytic continuation of the $D$-function is no longer fixed
by homogeneity. In Section~\ref{sec:4pt-contact} we derive the conformal partial wave and block expansions of the four-point contact amplitude.

\newpage

\subsection{Three-point amplitude}
\label{sec:3pt-contact}

For a non-derivative cubic interaction with vertex factor $-ig$,
the celestial amplitude is
\begin{equation}
    \mathcal A^{\boldsymbol{\sigma}}_{\Delta_1\Delta_2\Delta_3}
    (Q_1,Q_2,Q_3)
    =
    -ig\,\mathcal V_3^{\boldsymbol{\sigma}}.
    \label{eq:3pt-definition}
\end{equation}
The all-incoming
and all-outgoing amplitudes vanish by
\eqref{eq:general-contact-same-sign}. Up to permutations and
simultaneous reversal of all signs, the only remaining process
is the decay $3\to1+2$. Taking $\boldsymbol{\sigma}=(+,+,-)$,
the single-incoming kernel \eqref{eq:general-contact-single-incoming} gives
\begin{multline}
    \mathcal A_{\Delta_1\Delta_2\Delta_3}^{(+,+,-)}(Q_i)
    =
    -4ig\,e^{-\frac{i\pi}{2}\Sigma_\Delta}\,
    \mathcal D_3(\Delta_i;Q_i)
    \int\prod_{i=1}^{3}
    \left[\frac{{\rm d}s_i}{2\pi i}\,w_i(s_i)\right]
    \\
    {}\times
    i\pi\,\delta\!\left(s_1+s_2+s_3-\kappa_3\right)
    \sin\!\bigl[\pi(s_3-\alpha_3)\bigr]\,
    \sin\!\bigl[\pi(s_3+\alpha_3)\bigr].
    \label{eq:3pt-contact-amplitude}
\end{multline}
The dependence on points on the celestial sphere is contained in the
angular integral $\mathcal D_3$. Setting $n=3$ in the Schwinger
representation \eqref{eq:general-contact-Schwinger} gives
\begin{equation}\label{D3schw}
    \mathcal D_3(\Delta_i;Q_i)
    =
    \frac{\pi^{\frac{d}{2}}\Gamma\!\left(\tfrac{\Sigma_\Delta-d}{2}\right)}
         {\prod_{i=1}^{3}\Gamma(\Delta_i)}
    \int_0^\infty
    \prod\limits_{i=1}^{3}
    \left[\frac{{\rm d}t_i}{t_i}\,t_i^{\Delta_i}\right]
    e^{-t_1t_2Q_{12}-t_1t_3Q_{13}-t_2t_3Q_{23}} .
\end{equation}
For distinct points on the celestial sphere, the three quantities
$u_{ij}=t_it_jQ_{ij}$ can be used as independent positive
integration variables. Writing
$a_{ij}=\tfrac12(\Delta_i+\Delta_j-\Delta_k)$, with
$\{i,j,k\}=\{1,2,3\}$, the measure becomes
\begin{equation}
    \prod_{i=1}^{3}
    \left[\frac{{\rm d}t_i}{t_i}\,t_i^{\Delta_i}\right]
    =
    \frac12\prod_{i<j}
    \left[
        \frac{{\rm d}u_{ij}}{u_{ij}}
        \left(\frac{u_{ij}}{Q_{ij}}\right)^{a_{ij}}
    \right].
\end{equation}
The exponential in \eqref{D3schw} now factorises, and each integral over $u_{ij}$
gives $\Gamma(a_{ij})$. This gives the three-point scalar conformal structure 
\begin{align}
    \mathcal D_3(\Delta_i;Q_i)
    =
    \frac{b(\Delta_1,\Delta_2,\Delta_3)}
         {Q_{12}^{a_{12}}Q_{13}^{a_{13}}Q_{23}^{a_{23}}},
    \label{eq:3pt-contact-D-function}
\end{align}
and its coefficient,
\begin{equation}
     b(\Delta_1,\Delta_2,\Delta_3)
    =\pi^{\frac{d}{2}}
    \frac{1}{2}\Gamma\!\left(\frac{\Sigma_\Delta-d}{2}\right)\,
    \frac{\Gamma(a_{12})\Gamma(a_{13})\Gamma(a_{23})}
         {\Gamma(\Delta_1)\Gamma(\Delta_2)\Gamma(\Delta_3)} .
    \label{eq:three-point-contact-coefficient}
\end{equation}

\vskip 4pt
The integrals over the radial Mellin variables $s_i$ in \eqref{eq:3pt-contact-amplitude}
determine the mass dependence of the amplitude. We first use the
radial delta function to perform the $s_3$ integral. This gives
a factor of $1/2$ and fixes $s_3=\kappa_3-s_1-s_2$. By the
reflection formula, the two sine factors cancel the poles of the
incoming leg,
\begin{equation}
    \Gamma(s_3+\alpha_3)\Gamma(s_3-\alpha_3)
    \sin[\pi(s_3+\alpha_3)]\sin[\pi(s_3-\alpha_3)]
    =
    \frac{\pi^2}{
        \Gamma(1-s_3-\alpha_3)\Gamma(1-s_3+\alpha_3)} .
\end{equation}
Introducing the mass ratios
\begin{equation}
    x=\frac{m_1^2}{m_3^2},
    \qquad
    y=\frac{m_2^2}{m_3^2},
\end{equation}
and extracting the factors independent of $s_1,s_2$, we are left
with the inverse Mellin transform
\begin{equation}
    \int\frac{{\rm d}s_1}{2\pi i}\frac{{\rm d}s_2}{2\pi i}\,
    x^{-s_1}y^{-s_2}
    \frac{\Gamma(s_1+\alpha_1)\Gamma(s_2+\alpha_2)}
         {\Gamma(s_1+s_2+\tfrac{\Delta_3}{2})}
    \frac{\Gamma(s_1-\alpha_1)\Gamma(s_2-\alpha_2)}
         {\Gamma(s_1+s_2+\tfrac{d-\Delta_3}{2})}.
    \label{eq:3pt-contact-mass-mellin}
\end{equation}
The inverse Mellin transform \eqref{eq:3pt-contact-mass-mellin}
has support only for
\begin{equation}
    \sqrt{x}+\sqrt{y}\leq1,
    \qquad\text{or equivalently}\qquad
    m_1+m_2\leq m_3 .
    \label{eq:3pt-contact-mass-support}
\end{equation}
To see this, we write each of the two
Gamma-function ratios as a Dirichlet integral,
\begin{equation}
    \frac{\Gamma(a)\Gamma(b)}{\Gamma(a+b+c)}
    =
    \frac{1}{\Gamma(c)}
    \int_{\substack{u,v>0\\u+v<1}}
    \frac{{\rm d}u}{u}\frac{{\rm d}v}{v}\,
    u^a v^b(1-u-v)^{c-1},
\end{equation}
Denote the integration variables for the
first ratio by $u,v$ and those for the second by $u',v'$.
The two inverse Mellin integrals impose $x=uu'$ and $y=vv'$,
\begin{equation}
    \int\frac{{\rm d}s_1}{2\pi i}\frac{{\rm d}s_2}{2\pi i}\,
    \left(\frac{uu'}{x}\right)^{s_1}
    \left(\frac{vv'}{y}\right)^{s_2}
    =
    xy\,\delta(x-uu')\,\delta(y-vv').
\end{equation}
Since $u+v<1$ and $u'+v'<1$,
the Cauchy-Schwarz inequality gives
\begin{equation}
    \sqrt{x}+\sqrt{y}
    =
    \sqrt{uu'}+\sqrt{vv'}
    \leq
    \sqrt{(u+v)(u'+v')}
    <1 .
\end{equation}
Conversely, every point in this open region is reached by taking
$u=u'=\sqrt{x}$ and $v=v'=\sqrt{y}$. The boundary is therefore
$m_3=m_1+m_2$, and the Mellin integral vanishes for
$m_3<m_1+m_2$. This gives the two-particle threshold directly
in the celestial representation.

\vskip 4pt
In the decay region $m_3>m_1+m_2$, we close both contours in
\eqref{eq:3pt-contact-mass-mellin} to the left. For each outgoing
leg, the poles of $\Gamma(s_i\pm\alpha_i)$ form two families
starting at $s_i=\pm\alpha_i$. Choosing one family at each leg
gives a double residue sum of Appell $F_4$ type, with the two
upper parameters coming from the Gamma functions that depend on
$s_1+s_2$. Summing over the four pairs of leading poles gives
\begin{multline}
    \mathcal A_{\Delta_1\Delta_2\Delta_3}^{(+,+,-)}(Q_i)
    =
    -ig\,\mathcal D_3(\Delta_i;Q_i)\,
    \frac{e^{-i\pi\Sigma_\Delta/2}\prod_{i=1}^{3}\Gamma(\Delta_i)}
         {32\pi^{3d/2+1}}
    \left(\frac{m_3}{2}\right)^{d/2-2}
    \prod_{i=1}^{3}
    \left(\frac{m_i}{2}\right)^{d/2-\Delta_i}
    \\
    {}\times
    \sum_{\substack{s_1=\pm\alpha_1\\s_2=\pm\alpha_2}}
    \left(\frac{m_1}{m_3}\right)^{-2s_1}
    \left(\frac{m_2}{m_3}\right)^{-2s_2}
    \frac{\Gamma(2s_1)\Gamma(2s_2)}
         {\Gamma\!\left(\tfrac{\Delta_3}{2}+s_1+s_2\right)
          \Gamma\!\left(\tfrac{d-\Delta_3}{2}+s_1+s_2\right)}
    \\
    {}\times
    F_4\!\left(
        1-\tfrac{\Delta_3}{2}-s_1-s_2,\,
        1-\tfrac{d-\Delta_3}{2}-s_1-s_2;\,
        1-2s_1,1-2s_2;\,
        \frac{m_1^2}{m_3^2},\frac{m_2^2}{m_3^2}
    \right).
    \label{eq:3pt-contact-appell}
\end{multline}
The Appell series converge throughout the decay region. The three-point coefficient for three massive scalars was obtained in \cite{Liu:2024lbs} in the
form of a triple Mellin-Barnes integral, from which an
expansion around the two-particle threshold was derived.

\vskip 4pt
As shown in Section~\ref{subsec::masslesscpw},
the massless wave function on leg $i$ is obtained from the residue
at $s_i=-\alpha_i$. We now illustrate how this prescription works
directly in the radial Mellin representation of the three-point
amplitude \eqref{eq:3pt-contact-amplitude}, taking first one,
then two, and finally all three external legs massless.

\paragraph{One massless leg.}
Take particle $2$ massless, keeping $m_1,m_3>0$. The
dependence on $m_2$ is through $y^{-s_2-\alpha_2}$. For
$0<\operatorname{Re}\Delta_2<\frac{d}{2}$, we shift the $s_2$ contour
to the left. The first pole crossed is at $s_2=-\alpha_2$, where
\begin{equation}
    \underset{s_2=-\alpha_2}{\operatorname{Res}}\,
    y^{-s_2-\alpha_2}
    \Gamma(s_2+\alpha_2)\Gamma(s_2-\alpha_2)
    =
    \Gamma\!\left(\frac d2-\Delta_2\right).
\end{equation}
The integral on the shifted contour vanishes as $y\to0$.
Evaluating the two denominator Gamma functions in
\eqref{eq:3pt-contact-mass-mellin} at this residue leaves
\begin{multline}
    \left.
    \mathcal A_{\Delta_1\Delta_2\Delta_3}^{(+,+,-)}(Q_i)
    \right|_{m_2=0}
    =
    -ig\,\mathcal D_3(\Delta_i;Q_i)\,
    \frac{e^{-i\pi\Sigma_\Delta/2}\prod_{i=1}^{3}\Gamma(\Delta_i)}
         {32\pi^{3d/2+1}}
    \left(\frac{m_3}{2}\right)^{2d-\Sigma_\Delta-2}
    \Gamma\!\left(\frac d2-\Delta_2\right)
    \\
    {}\times
    \int\frac{{\rm d}s_1}{2\pi i}\,
    x^{-s_1-\alpha_1}
    \frac{\Gamma(s_1+\alpha_1)\Gamma(s_1-\alpha_1)}
         {\Gamma(s_1+\frac{\Delta_3}{2}-\alpha_2)
          \Gamma(s_1+\frac{d-\Delta_3}{2}-\alpha_2)} .
    \label{eq:3pt-one-massless-MB}
\end{multline}
To evaluate the $s_1$ integral in \eqref{eq:3pt-one-massless-MB},
we use Euler's beta integral
\begin{equation*}
    \frac{\Gamma(s+a)}{\Gamma(s+b)}
    =
    \frac{1}{\Gamma(b-a)}
    \int_0^1\frac{{\rm d}u}{u}\,
    u^{s+a}(1-u)^{b-a-1}.
\end{equation*}
Introducing a variable $u$ for the ratio containing
$\Gamma(s_1+\alpha_1)$ and a variable $v$ for the ratio
containing $\Gamma(s_1-\alpha_1)$, we see that the dependence
on $s_1$ is entirely through $(uv/x)^{s_1}$. 
Mellin inversion gives
\begin{equation*}
    \int\frac{{\rm d}s_1}{2\pi i}
    \left(\frac{uv}{x}\right)^{s_1}
    = x\,\delta(x-uv).
\end{equation*}
The $u$ integral sets $u=x/v$. Since $0<u,v<1$, this requires
$x<v<1$, so the amplitude vanishes for $m_1>m_3$. In the decay
region $0<x<1$, the remaining integral is proportional to
\begin{equation*}
    \int_x^1\frac{{\rm d}v}{v}\,v^{-2\alpha_1}
    \left(1-\frac{x}{v}\right)^{
        \frac{\Delta_3}{2}-\alpha_2-\alpha_1-1}
    (1-v)^{\frac{d-\Delta_3}{2}-\alpha_2+\alpha_1-1}.
\end{equation*}
Setting $v=1-(1-x)t$ brings this to Euler's integral for
${}_2F_1$ with argument $1-x$. Restoring the prefactors gives
\begin{multline}
    \left.
    \mathcal A_{\Delta_1\Delta_2\Delta_3}^{(+,+,-)}(Q_i)
    \right|_{m_2=0}
    =
    -ig\,\mathcal D_3(\Delta_i;Q_i)\,
    \frac{e^{-i\pi\Sigma_\Delta/2}\prod_{i=1}^{3}\Gamma(\Delta_i)}
         {32\pi^{3d/2+1}}
    \left(\frac{m_3}{2}\right)^{2d-\Sigma_\Delta-2}
    \\
    {}\times
    \frac{\Gamma(\frac d2-\Delta_2)}{\Gamma(d-\Delta_2)}
    \Theta(1-x)(1-x)^{d-\Delta_2-1} \\ \times 
    {}_2F_1\!\left(
        \frac{\Delta_1-\Delta_2+\Delta_3}{2},
        \frac{d+\Delta_1-\Delta_2-\Delta_3}{2};
        d-\Delta_2;1-x
    \right).
    \label{eq:3pt-one-massless-result}
\end{multline}
The result for $m_1=0$ follows by interchanging legs $1$ and $2$.
If the incoming leg is massless and either outgoing leg is
massive, the amplitude vanishes by
\eqref{eq:3pt-contact-mass-support}.

\vskip 4pt
The expression~\eqref{eq:3pt-one-massless-result} agrees with
that obtained in
\cite[eq.~(4.11)]{Liu:2024lbs}, after shadow-transforming
the massless leg and translating the external-wavefunction normalisations.

\paragraph{Two massless legs.}
To take particle $1$ massless as well, we return to the
$s_1$ integral in \eqref{eq:3pt-one-massless-MB}. For
$0<\operatorname{Re}\Delta_1<d/2$, shifting its contour to
the left selects the pole at $s_1=-\alpha_1$. Its residue
removes the remaining power of $x$ and gives
\begin{multline}
    \left.
    \mathcal A_{\Delta_1\Delta_2\Delta_3}^{(+,+,-)}(Q_i)
    \right|_{m_1=m_2=0}
    =
    -ig\,\mathcal D_3(\Delta_i;Q_i)\,
    \frac{e^{-i\pi\Sigma_\Delta/2}\prod_{i=1}^{3}\Gamma(\Delta_i)}
         {32\pi^{3d/2+1}}
    \left(\frac{m_3}{2}\right)^{2d-\Sigma_\Delta-2}
    \\
    {}\times
    \frac{\Gamma(\frac d2-\Delta_1)\Gamma(\frac d2-\Delta_2)}
         {\Gamma(\frac{d+\Delta_3-\Delta_1-\Delta_2}{2})
          \Gamma(d-\frac{\Sigma_\Delta}{2})}.
    \label{eq:3pt-two-massless-result}
\end{multline}
The decay into two massless particles is allowed for every
$m_3>0$.

\vskip 4pt
The expression~\eqref{eq:3pt-two-massless-result} agrees with
that in
\cite[eq.~(3.6)]{Lam:2017ofc}, after shadow-transforming
the two massless legs and translating the external-wavefunction normalisations.

\paragraph{Three massless legs.}
Taking the residue of each external weight at $s_i=-\alpha_i$,
the radial delta function in \eqref{eq:3pt-contact-amplitude}
becomes
\begin{equation}
    \left.
    i\pi\,\delta\!\left(\sum_{i=1}^{3}s_i-\kappa_3\right)
    \right|_{s_i=-\alpha_i}
    =
    i\pi\,\delta\!\left(\frac{2d-2-\Sigma_\Delta}{2}\right).
    \label{eq:3pt-all-massless-scale}
\end{equation}
To evaluate its coefficient, we return to the region sum
\eqref{eq:general-contact-region-sum}, since the single-incoming
formula \eqref{eq:general-contact-single-incoming} already uses
the radial constraint. Setting $s_i=-\alpha_i$ in the region sum
gives
\begin{equation}
    \left.\mathcal K_3^{(+,+,-)}\right|_{s_i=-\alpha_i}
    =
    4e^{-i\pi\Sigma_\Delta/2}
    \cos\!\left[\frac{\pi}{4}(2d-\Sigma_\Delta)\right]
    \cos\!\left[\pi\left(\Delta_3-\frac{\Sigma_\Delta}{4}\right)\right]
    \mathcal D_3(\Delta_i;Q_i)\,.
    \label{eq:3pt-all-massless-angular}
\end{equation}
The first cosine vanishes on the support of the delta function,
$\Sigma_\Delta=2d-2$. For $d>2$ and generic external dimensions,
$\mathcal D_3$ is regular there for separated $Q_i$, so the
amplitude vanishes.

\vskip 4pt
In four spacetime dimensions ($d=2$), the factor
$\Gamma((\Sigma_\Delta-2)/2)$ in the three-point coefficient
\eqref{eq:three-point-contact-coefficient} has a pole at
$\Sigma_\Delta=2$. We therefore take the limit of its product
with the first cosine in \eqref{eq:3pt-all-massless-angular},
\begin{equation}
    \lim_{\Sigma_\Delta\to2}
    \Gamma\!\left(\frac{\Sigma_\Delta-2}{2}\right)
    \cos\!\left[\frac{\pi}{4}(4-\Sigma_\Delta)\right]
    =\frac{\pi}{2}.
\end{equation}
On the support of the delta
function \eqref{eq:3pt-all-massless-scale}, we obtain
\begin{multline}
    \left.
    \mathcal A_{\Delta_1\Delta_2\Delta_3}^{(+,+,-)}(Q_i)
    \right|_{m_1=m_2=m_3=0,\,d=2}
    =
    \frac{ig}{64\pi^3}\,
    i\pi\,\delta\!\left(\frac{2-\Sigma_\Delta}{2}\right)
    \\
    {}\times
    \frac{\Gamma(1-\Delta_1)\Gamma(1-\Delta_2)}
         {\Gamma(\Delta_3)}
    \prod_{i<j}\frac{\Gamma(a_{ij})}{Q_{ij}^{a_{ij}}}.
    \label{eq:3pt-all-massless-result}
\end{multline}
The same dependence on the celestial points and dimensions was obtained from a momentum-space calculation in
\cite[eqs.~(B.3)--(B.4)]{Chang:2022seh}. Momentum conservation requires the three massless momenta to be
collinear. In the shadow basis their common direction is
integrated over, giving the three-point structure in
\eqref{eq:3pt-all-massless-result} at separated celestial points.

\subsection{Four-point contact amplitude}
\label{sec:4pt-contact}

At four points we can consider $2\to2$ scattering as well as
$1\to3$ decay and its inverse. For $2\to2$ scattering the
continuation of the contact integral depends on whether the two
incoming particles belong to the same pair in the chosen channel.
We keep the $12|34$ channel fixed and derive the conformal partial
wave expansion for all assignments of incoming and outgoing particles.

\vskip 4pt
For a non-derivative quartic interaction with vertex factor
$-i\lambda$, the amplitude is
\begin{equation}
    \mathcal A^{\boldsymbol\sigma}_{\Delta_1\Delta_2\Delta_3\Delta_4}
    (Q_i)
    =
    -i\lambda\,\mathcal V_4^{\boldsymbol\sigma},
    \label{eq:4pt-definition}
\end{equation}
where \eqref{eq:general-contact-master} gives
\begin{equation}
    \mathcal V_4^{\boldsymbol\sigma}
    =
    \int\prod_{i=1}^{4}
    \left[\frac{{\rm d}s_i}{2\pi i}\,w_i(s_i)\right]
    i\pi\,\delta\!\left(\sum_{i=1}^{4}s_i-\kappa_4\right)
    \mathcal K_4^{\boldsymbol\sigma}(\boldsymbol s;Q_i).
    \label{eq:4pt-contact-master}
\end{equation}
On the support of the radial delta function, the region sum
\eqref{eq:general-contact-region-sum} vanishes if all particles
are incoming or all are outgoing. If $a$ is the only incoming
or the only outgoing leg, \eqref{eq:general-contact-single-incoming}
gives
\begin{equation}
    \mathcal K_4^{\boldsymbol\sigma}(\boldsymbol s;Q_i)
    =
    4e^{-i\pi\Sigma_\Delta/2}
    \sin[\pi(s_a-\alpha_a)]\sin[\pi(s_a+\alpha_a)]\,
    \mathcal D_4(Q_i).
    \label{eq:4pt-contact-one-incoming}
\end{equation}
For two incoming legs $a,b$, the kernel is
\begin{multline}
    \mathcal K_4^{\boldsymbol\sigma}(\boldsymbol s;Q_i)
    =
    e^{-i\pi\Sigma_\Delta/2}
    \Biggl[
        -2\cos\!\left[\pi\left(\tfrac d2+2s_a+2s_b\right)\right]
        \mathcal D_4
+e^{i\pi d/2}\mathcal D_{4,\boldsymbol\sigma}^{(-)}
        +e^{-i\pi d/2}\mathcal D_{4,\boldsymbol\sigma}^{(+)}
    \Biggr].
    \label{eq:4pt-contact-two-incoming}
\end{multline}
Here $\mathcal D_{4,\boldsymbol\sigma}^{(\pm)}$ are the two
boundary values defined in \eqref{eq:general-contact-boundary-values}.
We first expand $\mathcal D_4$ on the Euclidean sheet and then
follow the two continuations in \eqref{eq:4pt-contact-two-incoming}.

\paragraph{Euclidean contact integral.}
To expand $\mathcal D_4$ in the $12|34$ channel, we evaluate the
kernels \eqref{eq:eadskernel} for legs $1,2$ at $Z$ and those for
legs $3,4$ at $W$, inserting $\delta_{H_{d+1}}(Z,W)$ between the
two pairs. On the unit mass shell, the completeness relation
\eqref{eq:primary-inverse-superposition} reads
\begin{equation}
    \delta_{H_{d+1}}(Z,W)
    =
    2\int_0^\infty {\rm d}\nu\,\Omega_{\nu,0}(Z\cdot W).
    \label{eq:hyperboloid-kernel-completeness}
\end{equation}
In the split representation \eqref{eq:app-harmonic-split}, the
harmonic function contributes a kernel of dimension
$\Delta_+=\tfrac d2+i\nu$ at $Z$ and one of dimension
$\Delta_-=\tfrac d2-i\nu$ at $W$. The integrals over $Z$ and $W$
are then the three-point contact integrals evaluated in
\eqref{eq:3pt-contact-D-function}. Integrating the two three-point
structures over their common boundary point gives the scalar
partial wave \eqref{eq:app-cpw-shadow-integral}. Hence
\begin{equation}
    \mathcal D_4(Q_i)
    =
    2\int_0^\infty {\rm d}\nu\,
    \mathcal N_\nu\,\mathcal F_{\nu,0}^{(0,0)}(Q_i),
    \label{eq:D-split-representation}
\end{equation}
where $(0,0)$ denotes the Euclidean sheet and
\begin{equation}
    \mathcal N_\nu
    =
    \frac{\Gamma(\Delta_+)\Gamma(\Delta_-)}
         {4\pi^{d+1}\Gamma(i\nu)\Gamma(-i\nu)}
    \,b(\Delta_1,\Delta_2,\Delta_+)\,
      b(\Delta_3,\Delta_4,\Delta_-).
    \label{eq:4pt-contact-normalisation}
\end{equation}
For a single incoming or outgoing particle, the expansion follows
immediately by inserting \eqref{eq:D-split-representation} into
\eqref{eq:4pt-contact-one-incoming}.

\paragraph{Continuation for two incoming particles.}
To determine the two boundary values of the contact integral
appearing in \eqref{eq:4pt-contact-two-incoming}, we write
$\mathcal D_4$ in terms of the cross-ratios $U,V$ introduced
in Section~\ref{subsec:g&s},
\begin{equation}
    \mathcal D_4(Q_i)
    =
    \mathcal P_{12|34}(Q_i)\,\overline{\mathcal D}_4(U,V),
    \label{eq:D-function-reduced}
\end{equation}
with
\begin{equation}
    \mathcal P_{12|34}(Q_i)
    =
    \frac{
        (Q_{24}/Q_{14})^{\Delta_{12}/2}
        (Q_{14}/Q_{13})^{\Delta_{34}/2}
    }{
        Q_{12}^{(\Delta_1+\Delta_2)/2}
        Q_{34}^{(\Delta_3+\Delta_4)/2}
    },
    \qquad \Delta_{ij}=\Delta_i-\Delta_j .
    \label{eq:D-function-prefactor}
\end{equation}
Up to simultaneous reversal of all signs, the incoming pairs
are $12$, $13$ and $14$. Continuing the invariants $Q_{ij}$
with $\sigma_i\sigma_j=-1$ as in
\eqref{eq:general-contact-boundary-values} gives
\begin{equation}
\begin{aligned}
    \mathcal D_{4,--++}^{(\pm)}
    &=
    \mathcal P_{12|34}\,
    \overline{\mathcal D}_4(e^{\pm2\pi i}U,V),
    \\[3pt]
    \mathcal D_{4,-+-+}^{(\pm)}
    &=
    e^{\pm i\pi(\Delta_1+\Delta_4)}\,
    \mathcal P_{12|34}\,
    \overline{\mathcal D}_4(e^{\mp2\pi i}U,e^{\mp2\pi i}V),
    \\[3pt]
    \mathcal D_{4,-++-}^{(\pm)}
    &=
    e^{\pm i\pi(\Delta_2+\Delta_3)}\,
    \mathcal P_{12|34}\,
    \overline{\mathcal D}_4(U,e^{\pm2\pi i}V).
\end{aligned}
\label{eq:4pt-contact-continued-D}
\end{equation}

For incoming pair $12$ only $U$ winds, for pair $13$ both
cross-ratios wind at fixed $U/V$, and for pair $14$ only $V$
winds. We denote the corresponding continuations of the scalar
partial wave by $\mathcal F_{\nu,0}^{(n_U,n_V)}$, where
$n_U$ and $n_V$ specify the winding numbers of the two
cross-ratios as in \eqref{eq:app-continuation-paths}.
Since the external prefactor $\mathcal P_{12|34}$ is held
fixed in defining these continuations, its phases in
\eqref{eq:4pt-contact-continued-D} enter the coefficients
of the partial wave expansion.

\vskip 4pt
For each of the three continuations, a particular linear
combination of the two opposite windings is proportional to
the Euclidean partial wave. We recall here the identities
derived in Appendix~\ref{app:partial-wave-monodromy}, which
will also be useful for the four-point exchange.

\vskip 4pt
For a winding of $U$ at fixed $V$, we have
\begin{equation}
    e^{i\pi d/2}\mathcal F_{\nu,0}^{(1,0)}
    +
    e^{-i\pi d/2}\mathcal F_{\nu,0}^{(-1,0)}
    =
    2\cosh(\pi\nu)\,\mathcal F_{\nu,0}^{(0,0)} .
    \tag{\ref{eq:partial-wave-U-monodromy}}
\end{equation}
For a winding of $V$ at fixed $U$, and for a simultaneous
winding of $U$ and $V$ at fixed $U/V$, respectively, we have
\begin{align}
    \sum_{\pm}
    e^{\pm i\pi(\Delta_{12}-\Delta_{34})/2}
    \mathcal F_{\nu,0}^{(0,\pm 1)}
    &=
    2\cos\!\left[\tfrac{\pi}{2}
        (\Delta_{12}-\Delta_{34})\right]
    \mathcal F_{\nu,0}^{(0,0)},
    \tag{\ref{eq:partial-wave-V-only-monodromy}}\\[4pt]
    \sum_{\pm}
    e^{\pm i\pi(\Delta_{12}-\Delta_{34})/2}
    \mathcal F_{\nu,0}^{(\pm1,\pm1)}
    &=
    2\cos\!\left[\tfrac{\pi}{2}
        (\Delta_{12}+\Delta_{34})\right]
    \mathcal F_{\nu,0}^{(0,0)} .
    \tag{\ref{eq:partial-wave-UV-monodromy}}
\end{align}

For incoming pair $12$, the two continuations in
\eqref{eq:4pt-contact-two-incoming} enter with precisely the
relative phase in \eqref{eq:partial-wave-U-monodromy}.
Their sum therefore reduces to a Euclidean partial wave.
For incoming pairs $13$ and $14$, the additional phases
of the external prefactor in
\eqref{eq:4pt-contact-continued-D} give relative weights
that differ in general from those in
\eqref{eq:partial-wave-V-monodromy}. We shall see below
that this gives rise to a light-transform contribution
in the conformal block expansion.

\subsubsection{Conformal partial wave expansion}
Inserting \eqref{eq:D-split-representation} and its continuations
into \eqref{eq:4pt-contact-master} gives
\begin{multline}
    \mathcal A^{\boldsymbol\sigma}_{\Delta_1\Delta_2\Delta_3\Delta_4}
    (Q_i)
    =
    -2i\lambda\,e^{-i\pi\Sigma_\Delta/2}
    \int_0^\infty {\rm d}\nu\,\mathcal N_\nu
    \int\prod_{i=1}^{4}
    \left[\frac{{\rm d}s_i}{2\pi i}\,w_i(s_i)\right]
    \\
    {}\times
    i\pi\,\delta\!\left(\sum_{i=1}^{4}s_i-\kappa_4\right)
    \sum_{n_U,n_V}
    c_{\nu;n_U,n_V}^{\boldsymbol\sigma}(\boldsymbol s)\,
    \mathcal F_{\nu,0}^{(n_U,n_V)}(Q_i).
    \label{eq:4pt-contact-cpw-expansion}
\end{multline}
The nonzero weights on the radial constraint are:
\begin{equation}
\renewcommand{\arraystretch}{1.45}
\begin{array}{c c l}
    \text{Incoming legs} & (n_U,n_V)
    & c_{\nu;n_U,n_V}^{\boldsymbol\sigma}(\boldsymbol s)
    \\ \hline
    a & (0,0)
      & 4\sin[\pi(s_a-\alpha_a)]\sin[\pi(s_a+\alpha_a)]
    \\[2pt]
    1,2 & (0,0)
      & 2\cosh(\pi\nu)
        -2\cos[\pi(\tfrac d2+2s_1+2s_2)]
    \\[2pt]
    1,3 & (0,0)
      & -2\cos[\pi(\tfrac d2+2s_1+2s_3)]
    \\
        & (\pm,\pm)
      & e^{\pm i\pi\left(\Delta_1+\Delta_4-\frac{d}{2}\right)}
    \\[2pt]
    1,4 & (0,0)
      & -2\cos[\pi(\tfrac d2+2s_1+2s_4)]
    \\
        & (0,\pm)
      & e^{\pm i\pi\left(\frac{d}{2}-\Delta_2-\Delta_3\right)}
\end{array}
\label{eq:4pt-contact-partial-wave-weights}
\end{equation}
The reversal of all external signs gives
the same weights. For incoming pair $12$ the factor
$2\cosh(\pi\nu)$ comes from \eqref{eq:partial-wave-U-monodromy}.
For pairs $13$ and $14$ the relative phases in the table
generically differ from those in \eqref{eq:partial-wave-V-monodromy},
so the two windings do not reduce to the Euclidean partial wave.

\subsubsection{Conformal block expansion}
We continue the block and its shadow in
\eqref{eq:app-block-shadow} along the same path on each
sheet of \eqref{eq:4pt-contact-cpw-expansion}. The sheet weights
are even in $\nu$. Changing $\nu\to-\nu$ in the shadow term
and using
$\mathcal N_{-\nu}\kappa_{\Delta_-}^{12}
 =\mathcal N_\nu\kappa_{\Delta_-}^{34}$
therefore gives a single contour in $\Delta=\frac{d}{2}+i\nu$.
At fixed radial Mellin variables $s_i$, the angular kernel reads
\begin{equation}
    \mathcal K_4^{\boldsymbol\sigma}(\boldsymbol s;Q_i)
    =
    e^{-i\pi\Sigma_\Delta/2}
    \int_{\frac d2-i\infty}^{\frac d2+i\infty}
    \frac{{\rm d}\Delta}{2\pi i}\,
    4\pi\,\kappa_{d-\Delta}^{34}\mathcal N_\nu
\sum_{n_U,n_V}
    c_{\nu;n_U,n_V}^{\boldsymbol\sigma}(\boldsymbol s)\,
    \mathcal G_{\Delta,0}^{12,34;(n_U,n_V)}(Q_i).
    \label{eq:4pt-contact-kernel-block-contour}
\end{equation}
The two orientations of the $V$ winding multiply the same
scalar block, but give different boundary values of the
light-transform block. Applying
\eqref{eq:ex-alt-rotated-scalar-block} and suppressing the
external labels $12,34$, we find
\begin{multline}
    \sum_{n_U,n_V}
    c_{\nu;n_U,n_V}^{\boldsymbol\sigma}\,
    \mathcal G_{\Delta,0}^{(n_U,n_V)}
    =
    \Biggl[
        \sum_{n_U,n_V}
        c_{\nu;n_U,n_V}^{\boldsymbol\sigma}
        e^{-i\pi n_U\Delta}
        +S_\Delta L_\Delta^{\boldsymbol\sigma}
    \Biggr]\mathcal G_{\Delta,0}
    \\
    {}+2iB_\Delta
    \sum_{\pm}\sum_{n_U}
    \pm\,c_{\nu;n_U,\pm}^{\boldsymbol\sigma}\,
    e^{-i\pi[n_U\Delta\pm(\Delta_{12}-\Delta_{34})/2]}
    \mathcal G_{1,1-\Delta}^{(\pm)} .
    \label{eq:4pt-contact-block-content}
\end{multline}
The signed sum multiplying $S_\Delta\mathcal G_{\Delta,0}$ in
the first line is
\begin{align}
    L_\Delta^{\boldsymbol\sigma}
    &=
    2i\sum_{n_U,n_V} n_V\,
    c_{\nu;n_U,n_V}^{\boldsymbol\sigma}\,
    e^{-i\pi[n_U\Delta+n_V(\Delta_{12}-\Delta_{34})/2]}
    \notag\\[3pt]
    &=
    \begin{cases}
        0, & \text{one incoming or one outgoing leg},\\
        0, & \text{incoming pair }12,\\
        4\sin\!\left[\pi\left(\Delta-
                        \tfrac{\Sigma_\Delta-d}{2}\right)\right],
        & \text{incoming pair }13,\\
        4\sin\!\left[\tfrac{\pi}{2}(\Sigma_\Delta-d)\right],
        & \text{incoming pair }14 .
    \end{cases}
    \label{eq:4pt-contact-light-transform}
\end{align}
The second line of \eqref{eq:4pt-contact-block-content} is
present only for pairs $13$ and $14$. Both boundary values
have dimension and spin\footnote{Related light-ray contributions have been identified for
massless external scalars in split signature
\cite{Atanasov:2021cje} and in a basis with one
shadow-transformed external leg \cite{Liu:2026rui}.}
\begin{equation}
    \Delta_{\rm L}=1,
    \qquad
    J_{\rm L}=1-\Delta=1-\frac d2-i\nu,
    \qquad \nu\in\mathbb R .
\end{equation}

\vskip 4pt
For a single incoming or outgoing leg and for incoming pair
$12$, only the Euclidean scalar block contributes. In terms of
the three-point coefficients \eqref{eq:three-point-contact-coefficient},
the common factor in the block density is
\begin{equation}
    4\pi\,\kappa_{d-\Delta}^{34}\mathcal N_\nu
    =
    \frac{\Gamma(\Delta)}
         {\pi^{d/2}\Gamma(\Delta-\frac d2)}
    b(\Delta_1,\Delta_2,\Delta)\,
    b(\Delta_3,\Delta_4,\Delta).
    \label{eq:contact-block-measure}
\end{equation}

For generic external dimensions on the principal series,
the poles of \eqref{eq:contact-block-measure} to the
right of the principal contour arise from the factors
$\Gamma((\Delta_i+\Delta_j-\Delta)/2)$ in the two
three-point coefficients. These give the familiar
double-trace families
\begin{equation}
    \Delta_n^{ij}=\Delta_i+\Delta_j+2n,
    \qquad (i,j)=(1,2),(3,4),
    \qquad n=0,1,\ldots\,.
    \label{eq:4pt-contact-block-dimensions}
\end{equation}
Deforming the contour in
\eqref{eq:4pt-contact-kernel-block-contour} to the right,
each pole crossed contributes a scalar conformal block
of dimension $\Delta_n^{ij}$. For a single incoming or outgoing leg and for incoming pair $12$, the only nonzero weight in \eqref{eq:4pt-contact-partial-wave-weights} is $c_{\nu;0,0}^{\boldsymbol\sigma}$. For distinct towers,
the corresponding coefficient is then
\begin{equation}
    a_n^{ij,\boldsymbol\sigma}(\boldsymbol s)
    =
    -e^{-i\pi\Sigma_\Delta/2}
    \underset{\Delta=\Delta_n^{ij}}{\operatorname{Res}}
    \left[
        4\pi\,\kappa_{d-\Delta}^{34}\mathcal N_\nu\,
                c_{\nu;0,0}^{\boldsymbol\sigma}(\boldsymbol s)
    \right].
\end{equation}
The conformal block expansion of the Euclidean contact
integral $\mathcal D_4$ is well known
\cite{El-Showk:2011yvt,Hijano:2015zsa}. It consists of the two
towers of scalar double-trace blocks
\eqref{eq:4pt-contact-block-dimensions}. To obtain the
corresponding expansion of the celestial amplitude, we can
therefore first perform the conformal block expansion on
the Euclidean sheet and then follow the continuations
\eqref{eq:4pt-contact-continued-D}. Whether the resulting
sums converge on the celestial sphere requires a separate
analysis, to which we return below.

\paragraph{Light-transform contribution.}
For incoming pairs $13$ and $14$, the second line of
\eqref{eq:4pt-contact-block-content} involves both boundary
values of the light-transform block. We can express this
contribution in terms of a single boundary value by making
use of the partial wave identities
\eqref{eq:partial-wave-V-monodromy}.

\vskip 4pt
To this end, consider the two continued partial waves in
\eqref{eq:4pt-contact-cpw-expansion}. Writing $r=1$ for
incoming pair $13$ and $r=0$ for incoming pair $14$, these
enter in the combination
\begin{equation*}
    \left.
    \sum_{n_U,n_V}
    c_{\nu;n_U,n_V}^{\boldsymbol\sigma}
    \mathcal F_{\nu,0}^{(n_U,n_V)}
    \right|_{n_V\neq0}
    =
    c_{\nu;r,1}^{\boldsymbol\sigma}
    \mathcal F_{\nu,0}^{(r,1)}
    +
    c_{\nu;-r,-1}^{\boldsymbol\sigma}
    \mathcal F_{\nu,0}^{(-r,-1)}.
\end{equation*}
Using \eqref{eq:partial-wave-V-monodromy} to express
$\mathcal F_{\nu,0}^{(-r,-1)}$ in terms of
$\mathcal F_{\nu,0}^{(r,1)}$ and the Euclidean partial wave,
only the former generates a light-transform block.
Its coefficient, using the weights
\eqref{eq:4pt-contact-partial-wave-weights}, is
\begin{equation} \nonumber
    c_{\nu;r,1}^{\boldsymbol\sigma}
    -e^{i\pi(\Delta_{12}-\Delta_{34})}
     c_{\nu;-r,-1}^{\boldsymbol\sigma}
    =
    2i\,e^{i\pi(\Delta_{12}-\Delta_{34})/2}
    \sin\!\left[\tfrac{\pi}{2}(\Sigma_\Delta-d)\right]
    \begin{cases}
        +1,& \text{incoming pair }13,\\
        -1,& \text{incoming pair }14 .
    \end{cases}
\end{equation}
Combining the block and shadow terms into a single contour
as in \eqref{eq:4pt-contact-kernel-block-contour}, the
light-transform contribution of the remaining sheet $(r,1)$
follows from \eqref{eq:ex-alt-rotated-scalar-block},
\begin{equation*}
    \left.
    \mathcal G_{\Delta,0}^{12,34;(r,1)}
    \right|_{\rm light}
    =
    2i\,e^{-i\pi[r\Delta+(\Delta_{12}-\Delta_{34})/2]}
    B_\Delta\,
    \mathcal G_{1,1-\Delta}^{12,34;(+)} .
\end{equation*}
Multiplying by the above coefficient, we obtain
\begin{multline*}
    \left.\mathcal K_4^{\boldsymbol\sigma}(\boldsymbol s;Q_i)
    \right|_{\rm light}
    =
    4e^{-i\pi\Sigma_\Delta/2}
    \sin\!\left[\tfrac{\pi}{2}(\Sigma_\Delta-d)\right]
    \int_{\frac d2-i\infty}^{\frac d2+i\infty}
    \frac{{\rm d}\Delta}{2\pi i}\,
    4\pi\,\kappa_{d-\Delta}^{34}\mathcal N_\nu B_\Delta
    \\
    {}\times \mathcal G_{1,1-\Delta}^{12,34;(+)}(Q_i)
    \begin{cases}
        -e^{-i\pi\Delta},& \text{incoming pair }13,\\
        1,               & \text{incoming pair }14 .
    \end{cases}
\end{multline*}
The factor $e^{-i\pi\Delta}$ for pair $13$ comes from the winding of $U$.
The reduction to a single boundary value uses both the block
and its shadow and hence holds under the spectral integral. It leaves the coefficient of the scalar block in \eqref{eq:4pt-contact-block-content} unchanged.

\vskip 4pt
From \eqref{eq:contact-block-measure} and
\eqref{eq:app-block-monodromy-coefficients}, the common
factor in the coefficients of the light-transform block
is given by
\begin{equation}
    4\pi\,\kappa_{d-\Delta}^{34}\mathcal N_\nu B_\Delta
    =
    \frac{\pi^{\frac d2+1}}{4\prod_i\Gamma(\Delta_i)}\,
    \frac{\Gamma(\Delta-1)}{\Gamma(\Delta-\frac d2)}
    \prod_{(i,j)}
    \Gamma\!\left(x_{ij}\pm\frac{i\nu}{2}\right),
    \label{eq:4pt-contact-light-density}
\end{equation}
where the product is over $(i,j)=(1,2),(3,4)$ and
\begin{equation}
    x_{ij}=\frac{\Delta_i+\Delta_j}{2}-\frac d4,
    \qquad
    x_{ij}-\frac{i\nu}{2}
    =\frac{\Delta_i+\Delta_j-\Delta}{2}.
    \label{eq:contact-gamma-pair}
\end{equation}
For generic external dimensions on the principal series,
the only poles of \eqref{eq:4pt-contact-light-density}
to the right of the contour are therefore the double-trace
poles \eqref{eq:4pt-contact-block-dimensions}.
For the light-transform block these correspond to
\begin{equation}
    \Delta_{\rm L}=1,
    \qquad
    J_{\rm L}=1-\Delta_i-\Delta_j-2n,
    \qquad n=0,1,\ldots\,.
\end{equation}
Both types of blocks thus have the same towers of twists.
For the scalar blocks these arise from increasing the
dimension at fixed spin zero, while for the light-transform
blocks they arise from varying the spin at fixed dimension
one.

\vskip 4pt
\paragraph{Convergence of the conformal block expansion.}
To examine the convergence of the two towers we first
determine the large-$\Delta$ behaviour of their coefficients.
By the reflection formula and Stirling's approximation,
for $i\nu=\Delta-\tfrac d2$ we have
\begin{equation}
    \Gamma\!\left(x\pm\frac{i\nu}{2}\right)
    =
    \frac{\pi}{\sin[\pi(x-\tfrac{i\nu}{2})]}
    \frac{\Gamma(x+\tfrac{i\nu}{2})}
         {\Gamma(1-x+\tfrac{i\nu}{2})}\sim
    \frac{\pi\,(\Delta/2)^{2x-1}}
         {\sin[\pi(x-\tfrac{i\nu}{2})]} .
    \label{eq:contact-gamma-pair-asymptotics}
\end{equation}
Applying this to \eqref{eq:4pt-contact-light-density}
and using $\Gamma(\Delta-1)/\Gamma(\Delta-\tfrac d2)
\sim\Delta^{d/2-1}$, we obtain, up to a factor independent
of $\Delta$,
\begin{equation}
    4\pi\,\kappa_{d-\Delta}^{34}\mathcal N_\nu B_\Delta
    \propto
    \frac{\Delta^{\Sigma_\Delta-\frac d2-3}}
         {\sin\!\left[\tfrac{\pi}{2}
          (\Delta_1+\Delta_2-\Delta)\right]
          \sin\!\left[\tfrac{\pi}{2}
          (\Delta_3+\Delta_4-\Delta)\right]} .
    \label{eq:4pt-contact-light-density-asymptotics}
\end{equation}

\vskip 4pt
The product of the two sine functions in the denominator
is periodic under $\Delta\to\Delta+2$, as is the phase
$e^{-i\pi\Delta}$ for incoming pair $13$. It follows that
the residues at the double-trace poles
$\Delta=\Delta_n^{ij}$ behave in magnitude as
$n^{p_{\rm c}}$, with
\begin{equation}
    p_{\rm c}=\mathrm{Re}\,\Sigma_\Delta-\frac d2-3 .
    \label{eq:contact-residue-growth}
\end{equation}
For the scalar block the factor $B_\Delta$ is absent.
Since $B_\Delta\simeq4^\Delta/8$ at large $\Delta$,
the corresponding residues behave in magnitude as
$4^{-\mathrm{Re}\,\Delta_n^{ij}}n^{p_{\rm c}}$.

\vskip 4pt
Combining these estimates with the large-$\Delta$
behaviour of the conformal blocks
\eqref{eq:app-large-Delta}, we find that for
$0<z<\bar z<1$ the terms in both expansions are
exponentially suppressed at large $n$. On the celestial
sphere, where $\bar z=z^*$, this suppression persists
for the scalar blocks, while for the light-transform
blocks the exponential dependence on $n$ becomes a
pure phase. For external dimensions on the principal
series we have
\begin{equation}
    p_{\rm c}=\frac32(d-2),
\end{equation}
which is non-negative for $d\geq2$. The scalar block
expansion therefore converges geometrically, while for
the light-transform blocks there is no suppression of
the higher members of the tower from either the
exponential factor or the residues.

\vskip 4pt
To obtain the discrete expansion on the continued sheets,
we first take the double-trace residues on the Euclidean
sheet and then continue the resulting blocks according
to \eqref{eq:ex-alt-rotated-scalar-block}. In this way
the apparent poles at integer $\Delta$ in the separate
scalar and light-transform contributions cancel in the
full continued block.

\vskip 4pt
For distinct towers, the coefficients of the
light-transform blocks are
\begin{equation}
    a_{{\rm L},n}^{ij,\boldsymbol\sigma}
    =
    -4e^{-i\pi\Sigma_\Delta/2}
    \sin\!\left[\tfrac{\pi}{2}(\Sigma_\Delta-d)\right]
    \underset{\Delta=\Delta_n^{ij}}{\operatorname{Res}}
    \left[
        4\pi\,\kappa_{d-\Delta}^{34}\mathcal N_\nu B_\Delta
    \right]
    \begin{cases}
        -e^{-i\pi\Delta_n^{ij}},& \text{incoming pair }13,\\
        1,                      & \text{incoming pair }14 .
    \end{cases}
    \label{eq:4pt-contact-light-coefficients}
\end{equation}
On the celestial sphere we understand the discrete
expansion of the light-transform contribution as the
boundary value of the sum obtained in the region
$0<z<\bar z<1$,
\begin{equation}
    \left.\mathcal K_4^{\boldsymbol\sigma}
    (\boldsymbol s;Q_i)\right|_{\rm light}
    =
    \mathcal P_{12|34}(Q_i)
    \lim_{\eta\to0^+}
    \sum_{(i,j)}\sum_{n=0}^{\infty}
    a_{{\rm L},n}^{ij,\boldsymbol\sigma}\,
    g_{1,1-\Delta_n^{ij}}(U,V+i\eta).
    \label{eq:4pt-contact-light-discrete}
\end{equation}
In particular, the prescription $V\to V+i0^+$ inherited
from the winding of $V$ is applied after summing over
the poles, with the external prefactor held fixed.

\section{Four-point exchange}
\label{sec:4pt-exchange}

Consider a four-point scalar exchange in the $12|34$ channel, with external masses $m_i$ and exchanged mass $M$.
Suppressing the two cubic couplings, we write the exchange
amplitude as
\begin{equation}
 \mathcal A_{12|34}^{\boldsymbol\sigma}(Q_i)
 =\int{\rm d}^{d+2}X\,{\rm d}^{d+2}Y\,
 \prod_{i=1,2}\Psi_{\Delta_i,m_i}^{(\sigma_i)}(X;Q_i)
 G_T^{(M)}(X,Y)
 \prod_{j=3,4}\Psi_{\Delta_j,m_j}^{(\sigma_j)}(Y;Q_j).
 \label{eq:ex-main-full-amplitude}
\end{equation}
Here $\boldsymbol{\sigma}=(\sigma_1,\sigma_2,\sigma_3,\sigma_4)$, with $\sigma_i=\pm1$, collects the incoming/outgoing labels of the external wavefunctions.

\subsection{Representation in terms of EAdS exchanges}
\label{subsec::repeadsexch}

Applying the diagrammatic rules of
section~\ref{subsec:radial-mellin-rules} to the two
cubic vertices in \eqref{eq:ex-main-full-amplitude}
gives
\begin{multline}
    \mathcal A_{12|34}^{(\boldsymbol\sigma)}
    =
    \int\prod_{i=1}^4
    \left[\frac{{\rm d}s_i}{2\pi i}\,w_i(s_i)\right]
    \int_{-\infty}^{\infty}\frac{{\rm d}\nu}{2\pi}
    \int\frac{{\rm d}s\,{\rm d}\bar s}{(2\pi i)^2}\,
    w_{\nu,M}(s,\bar s)
    \\
    {}\times i\pi\,\delta(s_1+s_2+s-\kappa_3)\,
    i\pi\,\delta(s_3+s_4+\bar s-\kappa_3)
    \mathcal K_{\nu;12|34}^{\boldsymbol\sigma}
    (\boldsymbol s,s,\bar s;Q_i).
    \label{eq:ex-main-mellin-spacetime}
\end{multline}
In analogy with the contact diagram
\eqref{eq:general-contact-region-sum}, we have defined
\begin{equation}
    \mathcal K_{\nu;12|34}^{\boldsymbol\sigma}
    (\boldsymbol s,s,\bar s;Q_i)
    =
    e^{-i\pi\Sigma_\Delta/2}
    \sum_{\mathcal R_X,\mathcal R_Y}
    e^{i\pi(\theta_X^{\mathcal R_X}+\theta_Y^{\mathcal R_Y})}
    \mathcal H_{\nu;\mathcal R_X\mathcal R_Y}
    ^{\boldsymbol\sigma}(Q_i).
    \label{eq:ex-main-angular-kernel}
\end{equation}
The sum runs over
$\mathcal R_X,\mathcal R_Y\in\{\mathcal A_+,\mathcal A_-,\mathcal D\}$.
At each vertex the exponent receives contributions from the two
external legs and from the internal propagator,
\begin{align}
    \theta_X^{\mathcal A_\pm}
    &=
    -\left(s+\frac d4\right)
    \pm\sum_{i=1}^{2}\sigma_i\left(s_i+\frac d4\right),
    \\
    \theta_Y^{\mathcal A_\pm}
    &=
    -\left(\bar s+\frac d4\right)
    \pm\sum_{i=3}^{4}\sigma_i\left(s_i+\frac d4\right),
    \\
    \theta_X^{\mathcal D}
    &=\theta_Y^{\mathcal D}=0 .
    \label{eq:ex-main-radial-phase}
\end{align}
The remaining angular integrals are
 \begin{equation}
 \mathcal H_{\nu;\mathcal R_X\mathcal R_Y}
 ^{\boldsymbol\sigma}(Q_i)
 =
 \int_{\mathcal R_X}{\rm d}\widehat X
 \int_{\mathcal R_Y}{\rm d}\widehat Y\,
 \Omega_{\nu,0}(\chi_F)
 \prod_{i=1,2}
 K_{\Delta_i,\sigma_i}^{\mathcal R_X}(\widehat X;Q_i)
 \prod_{j=3,4}
 K_{\Delta_j,\sigma_j}^{\mathcal R_Y}(\widehat Y;Q_j).
 \label{eq:ex-main-angular-harmonic}
\end{equation}
The argument $\chi_F$ and its Feynman prescription are given in \eqref{eq:ex-main-spectral-invariant}.

\vskip 4pt
To express the angular integrals in terms of EAdS exchanges, we write the harmonic function as a difference of two bulk-to-bulk propagators,
\begin{equation}
 \Omega_{\nu,0}(\chi_F)
 =
 \frac{i\nu}{2\pi}
 \left[
 G_{\Delta_+}^{\mathrm{AdS}}(\chi_F)
 -
 G_{\Delta_-}^{\mathrm{AdS}}(\chi_F)
 \right],
 \qquad
 \Delta_\pm=\frac d2\pm i\nu.
 \label{eq:ex-main-harmonic-split}
\end{equation}
We denote by
$\mathcal E_{\Delta;\mathcal R_X\mathcal R_Y}^{\boldsymbol\sigma}$
the integral \eqref{eq:ex-main-angular-harmonic} with
$\Omega_{\nu,0}(\chi_F)$ replaced by
$G_\Delta^{\mathrm{AdS}}(\chi_F)$.
The Euclidean exchange of dimension $\Delta$ in the
$12|34$ channel is
\begin{equation}
 \mathcal E_{\Delta}(Q_{ij})
 :=
 \int_{H_{d+1}}{\rm d}Z
 \int_{H_{d+1}}{\rm d}W\,
 G_{\Delta}^{\mathrm{AdS}}(Z\cdot W)
 \prod_{i=1,2}
 K_{\Delta_i}(Z,Q_i)
 \prod_{j=3,4}
 K_{\Delta_j}(W,Q_j).
 \label{eq:ex-main-euclidean}
\end{equation}
For each pair of hyperbolic regions ${\cal R}_X,{\cal R}_Y$ in \eqref{eq:ex-main-angular-harmonic}, the Feynman prescription for the internal line and the Wightman prescriptions
for the external legs determine the continuation of the exchange. To specify the resulting sheets, we separate the external
conformal prefactor \eqref{eq:D-function-prefactor} as for
the four-point contact diagram,
\begin{equation}
    \mathcal E_\Delta(Q_{ij})
    =
    \mathcal P_{12|34}(Q_i)\,
    \overline{\mathcal E}_\Delta(U,V).
\end{equation}
Following the conventions of
Appendix~\ref{app:partial-wave-monodromy}, we denote the
continuations along the paths
\eqref{eq:app-continuation-paths} by
\begin{equation}
    \mathcal E_\Delta^{(n_U,n_V)}(Q_{ij})
    :=
    \mathcal P_{12|34}(Q_i)\,
    \overline{\mathcal E}_\Delta
    (e^{-2\pi i n_U}U,e^{-2\pi i n_V}V).
    \label{eq:ex-main-continued-exchange}
\end{equation}
As for the contact diagram, the phases acquired by the
external prefactor are included in the coefficients
multiplying the exchanges on the various sheets. For each choice of external signs $\boldsymbol\sigma$,
the sum over regions \eqref{eq:ex-main-angular-kernel}
takes the form
\begin{shaded}
 \begin{multline}
 \mathcal K_{\nu;12|34}^{\boldsymbol\sigma}
 (\boldsymbol s,s,\bar s;Q_i)
 =
 e^{-i\pi\Sigma_\Delta/2}
 \frac{i\nu}{2\pi}
 \sum_{n_U,n_V}
 \Big[
 \Phi_{\Delta_+;n_U,n_V}^{\boldsymbol\sigma}\,
 \mathcal E_{\Delta_+}^{(n_U,n_V)}(Q_{ij})
 \\
 {}-
 \Phi_{\Delta_-;n_U,n_V}^{\boldsymbol\sigma}\,
 \mathcal E_{\Delta_-}^{(n_U,n_V)}(Q_{ij})
 \Big].
 \label{eq:ex-intro-angular-sum}
\end{multline}   
\end{shaded}
\noindent Table~~\ref{tab:ex-intro-exchange-continuations} gives the nonzero coefficients $\Phi_{{\Delta};n_U,n_V}^{\boldsymbol\sigma}$ for the four inequivalent
assignments $\boldsymbol\sigma$ of incoming and outgoing legs. 

\begin{table}[!t]
\centering

\small
\setlength{\arraycolsep}{5pt}
\renewcommand{\arraystretch}{1.3}
\(
\begin{array}{@{}c@{\quad}c@{\qquad}l@{}}
 \hline
 \boldsymbol\sigma
 & (n_U,n_V)
 & \Phi_{{\Delta};n_U,n_V}^{\boldsymbol\sigma}
 \\ \hline
 ++++
 &(0,0)
 &\begin{aligned}[t]
  &e^{i\pi{\Delta}}
   \left(e^{-2\pi i(s+\bar s)}+e^{-i\pi d}\right)
   -e^{\frac{i\pi d}{2}}
   \left(e^{-2\pi i s}+e^{-2\pi i\bar s}\right)
  \\
  &\quad
   +2e^{i\pi\left(\frac{d}{2}-{\Delta}\right)}\cos\left(\tfrac{\pi d}{2}\right)
 \end{aligned}
 \\[2pt]
 &(\pm,0)
 &-e^{\frac{i\pi d}{2}(\pm1-1)}
 \\[2pt] \hline
 -+++
 &(0,0)
 &\begin{aligned}[t]
  &\left(e^{-2\pi i\bar s}-e^{i\pi\left(\frac{d}{2}-{\Delta}\right)}\right)
   \left[e^{i\pi({\Delta}+2s_2)}
         -2\cos\!\left(\pi\left(\Delta_1-\tfrac{d}{2}\right)\right)\right]
  \\
  &\quad
   +e^{2\pi i s_1}
    \left(e^{-2\pi i\bar s}+e^{i\pi\left({\Delta}-\frac{d}{2}\right)}\right)
 \end{aligned}
 \\[2pt]
 &(\pm,0)
 &-e^{i\pi\left(2s_1\pm \frac{d}{2}\right)}
 \\[2pt] \hline
 --++
 &(0,0)
 &e^{-2\pi i(s+\bar s)}-1
  +e^{i\pi\left({\Delta}-\frac{d}{2}\right)}
   \left(e^{-2\pi i s}+e^{-2\pi i\bar s}\right)
 \\
 &(\pm,0)
 &e^{\pm \tfrac{i\pi d}{2}}
  \left(e^{i\pi\left(\frac{d}{2}-{\Delta}\right)}
        -e^{-2\pi i s}-e^{-2\pi i\bar s}\right)
 \\[2pt] \hline
 -+-+
 &(0,0)
 &\begin{aligned}[t]
  &e^{i\pi{\Delta}}
   \left(e^{2\pi i(s_1+s_3)}+e^{2\pi i(s_2+s_4)}\right)
   +e^{2\pi i(s_1+s_4)}+e^{2\pi i(s_2+s_3)}
  \\
  &\quad
   -2\sum_{j=1}^{4}e^{2\pi i s_j}
    \cos\!\left(\pi\left(\Delta_{5-j}-\tfrac{d}{2}\right)\right)
 \end{aligned}
 \\[2pt]
 &(-1,-1)
 &e^{i\pi(d-\Delta_1-\Delta_4-{\Delta})}
 \\
 &(0,-1)
 &e^{i\pi(\Delta_2+\Delta_3-d)}
 \\
 &(0,1)
 &e^{i\pi(\Delta_1+\Delta_4-d)}
 \\
 &(1,1)
 &e^{i\pi(\Delta_1+\Delta_4-d)}
  \left[e^{i\pi(d-\Delta_1-\Delta_2)}
       +e^{i\pi(d-\Delta_3-\Delta_4)}
       -e^{i\pi{\Delta}}\right]
 \\[2pt] \hline
\end{array}
\)
\caption{Coefficients of the EAdS exchanges in
\eqref{eq:ex-intro-angular-sum}. The entry $(0,0)$ denotes the
Euclidean exchange \eqref{eq:ex-main-euclidean}. Each entry
$(\pm,0)$ represents the two windings of $U$ at fixed $V$. For the first three assignments, only $U$ winds. For the
alternating assignment, $V$ also winds, either on its own
or together with $U$.}
\label{tab:ex-intro-exchange-continuations}
\end{table}

\vskip 4pt
The contribution from two timelike vertices can be read off
directly. Write $\widehat X=aZ$ and $\widehat Y=bW$, with
$Z,W\in\mathcal A_+$ and $a,b=\pm1$. The external angular
kernels then reduce to their Euclidean form at both vertices.
For opposite sheets, $ab=-1$, the internal propagator has the
Euclidean argument $Z\cdot W$. For equal sheets, $ab=+1$, the inherited prescription
instead gives $-Z\cdot W+i0^+$, and
\begin{equation}
 G_{\Delta}^{\mathrm{AdS}}(-Z\cdot W+i0^+)
 =
 e^{i\pi{\Delta}}G_{\Delta}^{\mathrm{AdS}}(Z\cdot W).
 \label{eq:ex-main-timelike-propagator-phase}
\end{equation}
The phase follows from the branch of $(-\chi)^{-{\Delta}}$
in the hypergeometric representation of the propagator.%
\footnote{For $|\chi|>1$, the propagator has the form
$G_{\Delta_\nu}^{\mathrm{AdS}}(\chi)
=(-\chi)^{-{\Delta}}f_{\Delta}(\chi^{-2})$,
where $f_{\Delta}(z)$ is analytic for $|z|<1$. Continuing $\chi$ from $-\xi$ to $\xi+i0^+$, with $\xi>1$,
along the upper semicircle leaves $f_{\Delta}$ unchanged,
while $(-\xi-i0^+)^{-{\Delta}}=e^{i\pi{\Delta}}\xi^{-{\Delta}}$.} Consequently, all four timelike contributions are
\begin{equation}
 \mathcal E_{{\Delta};\mathcal A_a\mathcal A_b}
 ^{\boldsymbol\sigma}(Q_i)
 =
 e^{i\pi{\Delta}(1+ab)/2}\,
 \mathcal E_{\Delta}(Q_{ij}),
 \qquad a,b=\pm1.
 \label{eq:ex-main-timelike-exchange}
\end{equation}
Thus all four timelike pairs contribute to the Euclidean sheet $(n_U,n_V)=(0,0)$ in \eqref{eq:ex-intro-angular-sum}

\vskip 4pt
The exchanges on the continued sheets arise from terms with one
or both vertices on a de Sitter slice. The Wightman prescriptions
for the external wave functions and the Feynman prescription for
the internal propagator fix the contour deformation in each case.
When both vertices lie on de Sitter slices, the contour can be
pinched, and the discontinuity across the cut then contributes. We give the region-by-region contour analysis in
Appendix~\ref{app:exchange-continuation}, where we combine the resulting
angular integrals with the radial phases to obtain the coefficients
in Table~\ref{tab:ex-intro-exchange-continuations}.

\subsection{Conformal partial wave and block expansions}

To obtain the conformal partial wave expansion from
\eqref{eq:ex-intro-angular-sum}, consider the difference of the
two EAdS exchanges on a given sheet. On the Euclidean sheet this
difference is proportional to the scalar conformal partial wave
defined in \eqref{eq:app-exchange-partial-wave}. Continuing both exchanges along the same path
in $(U,V)$, with the external prefactor held fixed, gives 
\begin{equation}
 \frac{i\nu}{2\pi}
 \left[
 \mathcal E_{\Delta_+}^{(n_U,n_V)}(Q_{ij})
 -
 \mathcal E_{\Delta_-}^{(n_U,n_V)}(Q_{ij})
 \right]
 =
 \mathcal N_\nu\,\mathcal F_{\nu,0}^{(n_U,n_V)}(Q_i),
 \label{eq:ex-intro-continued-partial-wave}
\end{equation}
where the coefficient $ \mathcal N_\nu$ is given in \eqref{eq:app-harmonic-normalisation}. In Table~\ref{tab:ex-intro-exchange-continuations}, the two
exchanges generally carry different coefficients
$\Phi_{\Delta_+;n_U,n_V}^{\boldsymbol\sigma}$ and
$\Phi_{\Delta_-;n_U,n_V}^{\boldsymbol\sigma}$. To apply
\eqref{eq:ex-intro-continued-partial-wave}, we would therefore
like to bring them to the same coefficient under the spectral
integral.

\vskip 4pt
To this end, we make use of the following identity for
Euclidean AdS exchanges, derived in
Appendix~\ref{app:exchproof},
\begin{equation}
 \int_{-\infty}^{\infty}\frac{{\rm d}\nu}{2\pi}\,
 w_{\nu,M}(s,\bar s)\,\frac{i\nu}{2\pi}
 \left[
 p_\nu\,\mathcal E_{\Delta_+}(Q_{ij})
 -
 p_{-\nu}\,\mathcal E_{\Delta_-}(Q_{ij})
 \right]=0,
 \label{eq:ex-intro-null-integral}
\end{equation}
where
\begin{equation}
 p_\nu =
 \sin\!\left[\pi\left(s-\frac{i\nu}{2}\right)\right]
 \sin\!\left[\pi\left(\bar s-\frac{i\nu}{2}\right)\right].
\end{equation}
The two sine factors in $p_\nu$ cancel the poles of the
internal weight $w_{\nu,M}(s,\bar s)$ in the lower half of
the complex $\nu$-plane, where $\mathcal E_{\Delta_+}$ is
analytic. The corresponding statement holds in the upper
half-plane for $p_{-\nu}$ and $\mathcal E_{\Delta_-}$.
The identity then follows by closing the contour. The same mechanism was used in \cite[App.~A]{Pacifico:2025emk}
to decompose the Feynman propagator into EAdS harmonic functions \eqref{eq:app-harmonic-split}.

\vskip 4pt
Continuing \eqref{eq:ex-intro-null-integral} along the path
defining each sheet, we may subtract a $\nu$-independent multiple
of the vanishing integral so that the two exchanges carry the
same weight. For a fixed sign assignment and sheet, the resulting
common coefficient is\footnote{Subtracting $c$ times \eqref{eq:ex-intro-null-integral}
shifts the coefficients to $\Phi_{\Delta_+}-c\,p_\nu$ and
$\Phi_{\Delta_-}-c\,p_{-\nu}$. Equating them gives
$c=(\Phi_{\Delta_+}-\Phi_{\Delta_-})/(p_\nu-p_{-\nu})$.
For the entries in Table~\ref{tab:ex-intro-exchange-continuations},
the common factor $\sinh(\pi\nu)$ cancels in this ratio, leaving
$c$ independent of $\nu$.}
\begin{equation}
    \Xi_\nu
    =
    \frac{p_\nu\Phi_{\Delta_-}-p_{-\nu}\Phi_{\Delta_+}}
         {p_\nu-p_{-\nu}}.
    \label{eq:ex-intro-common-spectral-weight}
\end{equation}
Using \eqref{eq:ex-intro-continued-partial-wave} on each sheet
and restoring the Mellin weights in
\eqref{eq:ex-main-mellin-spacetime}, we obtain the conformal
partial wave expansion
\begin{shaded}
 \begin{equation}
 \mathcal A_{12|34}^{\boldsymbol\sigma}(Q_i)
 =
 \sum_{n_U,n_V}
 \int_{-\infty}^{\infty}\frac{{\rm d}\nu}{2\pi}\,
 \rho_{0;n_U,n_V}^{\boldsymbol\sigma}(\nu)\,
 \mathcal F_{\nu,0}^{(n_U,n_V)}(Q_i),
 \label{eq:ex-intro-spectral-reduction}
\end{equation}   
\end{shaded}
\noindent with the spectral density on each sheet given by
\begin{equation}
\begin{aligned}
    \rho_{0;n_U,n_V}^{\boldsymbol\sigma}(\nu)
    &=
    e^{-i\pi\Sigma_\Delta/2}\,\mathcal N_\nu
    \int\prod_{i=1}^{4}
    \left[\frac{{\rm d}s_i}{2\pi i}\,w_i(s_i)\right]
    \int\frac{{\rm d}s\,{\rm d}\bar s}{(2\pi i)^2}\,
    w_{\nu,M}(s,\bar s)
    \\
    &\qquad\times
    i\pi\,\delta(s_1+s_2+s-\kappa_3)\,
    i\pi\,\delta(s_3+s_4+\bar s-\kappa_3)\,
    \Xi_{\nu;n_U,n_V}^{\boldsymbol\sigma}.
\end{aligned}
\label{eq:ex-intro-cpw-density}
\end{equation}
The weights $\Xi_{\nu;n_U,n_V}^{\boldsymbol\sigma}$ for each $\boldsymbol\sigma$ assignment and sheet $(n_U,n_V)$ are given in
Table~\ref{tab:ex-partial-wave-weights}.

\begin{table}[tbp]
\centering
\small
\setlength{\tabcolsep}{4pt}
\renewcommand{\arraystretch}{1.3}
\begin{tabular}{@{}c c l@{}}
\hline
$\boldsymbol\sigma$ & $(n_U,n_V)$
& $\Xi_{\nu;n_U,n_V}^{\boldsymbol\sigma}$ \\
\hline
$++++$ & $(0,0)$
& $2e^{-i\pi d/2}\cosh(\pi\nu)$ \\
& $(\pm,0)$
& $-e^{i\pi(\pm1-1)d/2}$ \\
\hline
$-+++$ & $(0,0)$
& $\begin{aligned}[t]
    &2e^{2\pi i s_1}\cosh(\pi\nu)+
    \frac{8i\,e^{-i\pi(s+\bar s)}}{\sin[\pi(s+\bar s)]}
    \sin[\pi(s_1\pm \alpha_1)]
    \sin\!\left[\pi\left(\bar s\pm \tfrac{i\nu}{2}\right)\right]
   \end{aligned}$ \\
& $(\pm,0)$
& $-e^{i\pi(2s_1\pm \frac{d}{2})}$ \\
\hline
$--++$ & $(0,0)$
& $\begin{aligned}[t]
    &e^{-2\pi i(s+\bar s)}-1+
    \frac{i\bigl(e^{-2\pi i s}+e^{-2\pi i\bar s}\bigr)}
         {\sin[\pi(s+\bar s)]}
    \left[\cos[\pi(s-\bar s)]
          -e^{i\pi(s+\bar s)}\cosh(\pi\nu)\right]
   \end{aligned}$ \\
& $(\pm,0)$
& $\displaystyle
   -\frac{i\,e^{i\pi[\pm \frac{d}{2}-2(s+\bar s)]}}
         {\sin[\pi(s+\bar s)]}
    \left[\cos[\pi(s-\bar s)]
          -e^{i\pi(s+\bar s)}\cosh(\pi\nu)\right]$ \\
\hline
$-+-+$ & $(0,0)$
& $\begin{aligned}[t]
    &\frac{i e^{i\pi d/2}}{\sin[\pi(s+\bar s)]}
     \left[\cos[\pi(s-\bar s)]
           -e^{i\pi(s+\bar s)}\cosh(\pi\nu)\right]
      \left[e^{2\pi i(s_1+s_3)}+e^{2\pi i(s_2+s_4)}\right]\\
    &\quad+e^{2\pi i(s_1+s_4)}+e^{2\pi i(s_2+s_3)}-2\sum_{j=1}^{4}e^{2\pi i s_j}
       \cos\!\left[\pi\left(\Delta_{5-j}-\tfrac d2\right)\right]
   \end{aligned}$ \\
& $(-1,-1)$
& $\displaystyle
    -\frac{i e^{i\pi\left(\frac{d}{2}-\Delta_1-\Delta_4\right)}}{\sin[\pi(s+\bar s)]}
    \left[\cos[\pi(s-\bar s)]
          -e^{-i\pi(s+\bar s)}\cosh(\pi\nu)\right]$ \\
& $(0,-1)$
& $e^{i\pi(\Delta_2+\Delta_3-d)}$ \\
& $(0,1)$
& $e^{i\pi(\Delta_1+\Delta_4-d)}$ \\
& $(1,1)$
& $\begin{aligned}[t]
    &e^{i\pi(\Delta_4-\Delta_2)}+e^{i\pi(\Delta_1-\Delta_3)}-
    \frac{i e^{i\pi\left(\Delta_1+\Delta_4-\frac{d}{2}\right)}}{\sin[\pi(s+\bar s)]}
    \left[\cos[\pi(s-\bar s)]
          -e^{i\pi(s+\bar s)}\cosh(\pi\nu)\right]
   \end{aligned}$ \\
\hline
\end{tabular}
\caption{Nonzero scalar partial wave weights
$\Xi_{\nu;n_U,n_V}^{\boldsymbol\sigma}$ on the support of the
two radial constraints \eqref{eq:ex-intro-cpw-density}. Each entry $(\pm,0)$ denotes the
two windings of $U$ at fixed $V$.}
\label{tab:ex-partial-wave-weights}
\end{table}

\vskip 4pt
To determine the conformal block content of the exchange
amplitude, we proceed as for the four-point contact diagram.
We first decompose each partial wave into a conformal block
and its shadow. On the Euclidean sheet, the decomposition
\eqref{eq:app-block-shadow} for scalar exchange reads\footnote{In each sheet, note that the ratio
$\rho_{0;n_U,n_V}^{\boldsymbol\sigma}(\nu)/\mathcal N_\nu$
is even in $\nu$ by \eqref{eq:ex-intro-cpw-density}.
Using $\mathcal N_{-\nu}\kappa_{d-{\Delta}}^{12}
=\mathcal N_\nu\kappa_{d-{\Delta}}^{34}$, the two terms then
give equal contributions to the spectral integral.}
\begin{equation}
 \mathcal F_{\nu,0}^{(0,0)}(Q_i)
 =
 \kappa_{d-{\Delta}}^{34}\,
 \mathcal G_{{\Delta},0}^{12,34}(Q_i)
 +
 \kappa_{\Delta}^{12}\,
 \mathcal G_{d-{\Delta},0}^{12,34}(Q_i).
 \label{eq:ex-intro-partial-wave-blocks}
\end{equation}
Here $\mathcal G_{{\Delta},0}^{12,34}$ is the scalar block in the
$12|34$ channel with unit leading OPE coefficient, and the coefficient $\kappa_\beta^{ij}$ is given in \eqref{eq:app-scalar-shadow-coefficient}.\footnote{On each sheet $(n_U,n_V)$,
both blocks follow the same continuation in $(U,V)$ as the
partial wave. We denote the resulting blocks by
$\mathcal G_{{\Delta},0}^{(n_U,n_V)}$ and
$\mathcal G_{d-{\Delta},0}^{(n_U,n_V)}$.} In the shadow term of \eqref{eq:ex-intro-partial-wave-blocks},
we change variables $\nu\mapsto-\nu$, which exchanges ${\Delta}$
and $d-{\Delta}$. This gives the full
amplitude in the form
\begin{equation}
 \mathcal A_{12|34}^{\boldsymbol\sigma}(Q_i)
 =
 \sum_{n_U,n_V}
 \int_{\frac d2-i\infty}^{\frac d2+i\infty}
 \frac{{\rm d}{\Delta}}{2\pi i}\,
 \mathcal B_{n_U,n_V}^{\boldsymbol\sigma}({\Delta})\,
 \mathcal G_{{\Delta},0}^{(n_U,n_V)}(Q_i),
 \label{eq:ex-intro-block-contour}
\end{equation}
with spectral density
\begin{equation}
 \mathcal B_{n_U,n_V}^{\boldsymbol\sigma}({\Delta})
 =
 2\kappa_{d-{\Delta}}^{34}\,
 \rho_{0;n_U,n_V}^{\boldsymbol\sigma}(\nu).
 \label{eq:ex-intro-block-density}
\end{equation}
As for the four-point contact diagram, deforming the
spectral contour in \eqref{eq:ex-intro-block-contour} to
the right gives a contribution from each pole crossed,
together with an integral along the displaced contour.
Whether the latter vanishes as
$\mathrm{Re}\,\Delta\to+\infty$ depends on the
large-$\Delta$ behaviour of both the conformal blocks
and their coefficients.

\vskip 4pt
We first determine the poles of the conformal block
coefficients for each assignment of incoming and outgoing
particles, keeping the external masses arbitrary.
We return to the convergence of the resulting expansions
at the end of this section.

\paragraph{Candidate poles.}
Before specialising to a choice of incoming and outgoing legs,
we identify the possible poles of the conformal block density
\eqref{eq:ex-intro-block-density} in $\Delta=\tfrac d2+i\nu$.

\vskip 4pt
The integrations over the hyperbolic directions give the three-point
coefficients $b(\Delta_1,\Delta_2,\Delta)$ at the $12$ vertex and
$b(\Delta_3,\Delta_4,d-\Delta)$ at the $34$ vertex, which are given
in \eqref{eq:app-three-point-contact-coefficient}. Including the  coefficient $\kappa^{34}_{d-\Delta}$ from \eqref{eq:ex-intro-block-density} gives
\begin{equation}
    2\kappa^{34}_{d-\Delta}\,\mathcal N_\nu
    =
    \frac{\Gamma(\Delta)}
         {2\pi^{d/2+1}\Gamma(\Delta-\tfrac d2)}\,
    b(\Delta_1,\Delta_2,\Delta)\,
    b(\Delta_3,\Delta_4,\Delta).
    \label{eq:ex-block-angular-factor}
\end{equation}
For generic external dimensions on the principal series, the poles
of \eqref{eq:ex-block-angular-factor} to the right of
$\operatorname{Re}\Delta=d/2$ come entirely from the factor
$\Gamma\!\left(\tfrac{\Delta_i+\Delta_j-\Delta}{2}\right)$
at each vertex. They give the two scalar double-trace families:
\begin{equation}
    \Delta=\Delta_1+\Delta_2+2n,
    \qquad
    \Delta=\Delta_3+\Delta_4+2n,
    \qquad n=0,1,\ldots\,.
    \label{eq:ex-block-double-trace-families}
\end{equation}

\vskip 4pt
The double-trace poles \eqref{eq:ex-block-double-trace-families}
arise from the angular integrals and are already present in
the contact diagram, cf.~\eqref{eq:4pt-contact-block-dimensions}.
For exchange diagrams, additional poles in $\Delta$ can arise
from the radial part of the internal Feynman propagator; the positions of the poles of the internal Mellin
weight $w_{\nu,M}(s,\bar s)$ in
\eqref{eq:ex-main-internal-weight} depend on $\Delta$. The radial delta functions in \eqref{eq:ex-intro-cpw-density}
relate the internal and external Mellin variables at each
vertex through
$s=\kappa_3-s_1-s_2$ and $\bar s=\kappa_3-s_3-s_4$.
Consequently, as we vary $\Delta$, the poles of the internal
propagator can pinch the radial Mellin contours against the
poles of the external wave functions. We refer to the
resulting poles in $\Delta$ as \emph{radial poles}. 

\vskip 4pt
At the $12$ vertex, the two Gamma functions
in the internal weight $w_{\nu,M}(s,\bar s)$ have poles at
\begin{equation}
        \Gamma\left(s\mp \tfrac{i\nu}{2}\right):\qquad
        s =\pm \tfrac{1}{2}\left(\Delta-\tfrac{d}{2}\right)-k,
    \qquad k=0,1,\ldots.
    \label{eq:ex-block-moving-radial-poles}
\end{equation}
For $\Delta$ on the principal series, both sequences lie to the left
of the initial $s$ contour. As $\operatorname{Re}\Delta$ increases,
the poles of $\Gamma(s-\tfrac{i\nu}{2})$ move to the right and can pinch the
contour against the external $s_i$ poles via the constraint $s=\kappa_3-s_1-s_2$. For massive external scalars, a pinch
requires a pole from each external weight,
$s_i=-\epsilon_i\alpha_i-n_i$, with $\epsilon_i=\pm1$, where $\alpha_i=\frac{1}{2}\left(\Delta_i-\frac{d}{2}\right)$ and
$n_i=0,1,\ldots\,$. The two choices at each leg therefore give four
candidate radial families. Applying the same argument to $\bar s$
at the $34$ vertex gives
\begin{equation}
    \Delta
    =
    2+2\epsilon_i\alpha_i+2\epsilon_j\alpha_j+2N,
    \qquad
    (i,j)=(1,2),(3,4),
    \qquad
    N=0,1,\ldots ,
    \label{eq:ex-block-radial-families}
\end{equation}
where $\epsilon_i,\epsilon_j=\pm1$ are independent and
$N=k+n_i+n_j$. These four families at each vertex are the candidate radial poles of the massive scalar exchange in the time-ordered celestial correlator \cite[App.~B, Eqs.~(B.4) and~(B.5)]{Pacifico:2024dyo}. For generic external dimensions the residue of the family with $\epsilon_i=\epsilon_j=-1$ vanishes in the correlator, which is left with three families at each vertex.

\vskip 4pt
For a massless external leg $i$, we take the residue at
$s_i=-\alpha_i$, which in the above parametrisation sets
$\epsilon_i=+1$ and $n_i=0$. If both external legs at the vertex are
massless, we are left with a single family \cite{Pacifico:2024dyo},
\begin{equation}
    \Delta=\Delta_i+\Delta_j+2-d+2k,
    \qquad k=0,1,\ldots\,.
    \label{eq:ex-block-radial-two-massless}
\end{equation}
In this case both external Mellin variables are fixed and
the radial poles follow directly from the Gamma functions
of the internal propagator. Note that for $d=2$ this family
coincides with the corresponding double-trace family
\eqref{eq:ex-block-double-trace-families}.

\vskip 4pt
For celestial amplitudes, the sum over sheets $(n_U,n_V)$
can cancel some or all of the candidate radial poles.
We now determine which families survive for each assignment
of incoming and outgoing particles.

\subsection{All-outgoing and all-incoming configurations}

We take $\boldsymbol\sigma=(\sigma,\sigma,\sigma,\sigma)$, with
$\sigma=\pm1$. Simultaneous reflection of the two interaction
points, $X\to-X$ and $Y\to-Y$, interchanges the all-outgoing
and all-incoming assignments. The $++++$ entries of
Table~\ref{tab:ex-partial-wave-weights} therefore apply to both,
\begin{equation}
    \Xi_{\nu;0,0}^{\boldsymbol\sigma}
    =2e^{-i\pi d/2}\cosh(\pi\nu),
    \qquad
    \Xi_{\nu;1,0}^{\boldsymbol\sigma}=-1,
    \qquad
    \Xi_{\nu;-1,0}^{\boldsymbol\sigma}=-e^{-i\pi d}.
\end{equation}
The identity \eqref{eq:partial-wave-U-monodromy} for continued partial waves gives 
\begin{equation}
 \mathcal F_{\nu,0}^{(1,0)}
 +e^{-i\pi d}\mathcal F_{\nu,0}^{(-1,0)}
 =
 2e^{-i\pi d/2}\cosh(\pi\nu)\,
 \mathcal F_{\nu,0}^{(0,0)}.
 \label{eq:ex-same-sign-harmonic-monodromy}
\end{equation}
The two continued partial waves therefore cancel the
Euclidean contribution,
\begin{equation}
    \sum_{n=0,\pm1}
    \Xi_{\nu;n,0}^{\boldsymbol\sigma}\,
    \mathcal F_{\nu,0}^{(n,0)}
    =
    \left[
       \Xi_{\nu;0,0}^{\boldsymbol\sigma}
       +2e^{-i\pi d/2}\cosh(\pi\nu)\,
        \Xi_{\nu;1,0}^{\boldsymbol\sigma}
    \right]\mathcal F_{\nu,0}^{(0,0)}
    =0 .
    \label{eq:ex-same-sign-angular-sum}
\end{equation}
We thus obtain
\begin{equation}
    \mathcal A_{12|34}^{++++}(Q_i)
    =
    \mathcal A_{12|34}^{----}(Q_i)
    =
    0,
\end{equation}
as required by momentum conservation, since a sum of
future-directed massive momenta cannot vanish.

\subsection{One incoming leg}

We take $\boldsymbol\sigma=(-,+,+,+)$, with leg $1$ incoming.
The simultaneous reflection $X\to-X$, $Y\to-Y$ reverses all
external signs, so the same result applies to the inverse process,
\begin{equation}
    \mathcal A_{12|34}^{+---}(Q_i)
    =
    \mathcal A_{12|34}^{-+++}(Q_i).
\end{equation}

For this assignment, the two windings of $U$ arise from the
mixed pair $\mathcal A_-\mathcal D$. From
Table~\ref{tab:ex-partial-wave-weights}, their weights are
$\Xi_{\nu;\pm 1,0}^{-+++}
=-e^{2\pi i s_1\pm i\pi d/2}$.
Using \eqref{eq:ex-same-sign-harmonic-monodromy}, their sum
therefore becomes
\begin{equation}
    \sum_{\pm}
    \Xi_{\nu;\pm 1,0}^{-+++}\,
    \mathcal F_{\nu,0}^{(\pm,0)}
    =
    -2e^{2\pi i s_1}\cosh(\pi\nu)\,
    \mathcal F_{\nu,0}^{(0,0)}.
\end{equation}
All three sheets thus contribute to a single Euclidean partial
wave. The two windings cancel the first term in the Euclidean
weight $\Xi_{\nu;0,0}^{-+++}$, leaving
\begin{multline}
    \Xi_{\nu;0,0}^{-+++}-2e^{2\pi i s_1}\cosh(\pi\nu)
    =
    \frac{8i\,e^{-i\pi(s+\bar s)}}{\sin[\pi(s+\bar s)]}
    \sin[\pi(s_1+\alpha_1)]\sin[\pi(s_1-\alpha_1)]
    \\
    {}\times
    \sin\!\left[\pi\left(\bar s+\frac{i\nu}{2}\right)\right]
    \sin\!\left[\pi\left(\bar s-\frac{i\nu}{2}\right)\right].
    \label{eq:ex-one-in-common-weight}
\end{multline}
The last two sine factors combine with the $\bar s$-dependent
Gamma functions in $w_{\nu,M}$ by the reflection formula.
Substituting into \eqref{eq:ex-intro-cpw-density}, we obtain
\begin{equation}
    \mathcal A_{12|34}^{-+++}(Q_i)
    =
    \int_{-\infty}^{\infty}\frac{{\rm d}\nu}{2\pi}\,
    \rho_0^{-+++}(\nu)\,
    \mathcal F_{\nu,0}^{(0,0)}(Q_i),
    \label{eq:ex-one-in-harmonic-amplitude}
\end{equation}
with spectral density
\begin{multline}
    \rho_0^{-+++}(\nu)
    =
    4i\pi^2\,e^{-i\pi\Sigma_\Delta/2}\,\mathcal N_\nu
    \int\prod_{i=1}^{4}
    \left[\frac{{\rm d}s_i}{2\pi i}\,w_i(s_i)\right]
    \int\frac{{\rm d}s\,{\rm d}\bar s}{(2\pi i)^2}\,\\ \times 
    i\pi\,\delta(s_1+s_2+s-\kappa_3)\,
    i\pi\,\delta(s_3+s_4+\bar s-\kappa_3)
    \\
\times
e^{-i\pi(s+\bar s)}\left(\frac{M}{2}\right)^{-2(s+\bar s)}
    \frac{\sin[\pi(s_1+\alpha_1)]\sin[\pi(s_1-\alpha_1)]}{\sin[\pi(s+\bar s)]}
    \\
\times
    \frac{\Gamma\left(s+\frac{i\nu}{2}\right)\Gamma\left(s-\frac{i\nu}{2}\right)}
         {\Gamma\left(1-\bar s+\frac{i\nu}{2}\right)\Gamma\left(1-\bar s-\frac{i\nu}{2}\right)} .
\label{eq:ex-one-in-density}
\end{multline}

\paragraph{Conformal block expansion.}
To determine the discrete expansion into conformal blocks, following \eqref{eq:ex-intro-block-contour} we write
\begin{equation}
    \mathcal A_{12|34}^{-+++}(Q_i)
    =
    \int_{\frac d2-i\infty}^{\frac d2+i\infty}
    \frac{{\rm d}\Delta}{2\pi i}\,
    2\kappa_{d-\Delta}^{34}\rho_0^{-+++}(\nu)\,
    G_{\Delta,0}^{12,34}(Q_i),
    \qquad \Delta=\frac d2+i\nu .
\end{equation}
The cancellation of the candidate radial poles \eqref{eq:ex-block-radial-families} can be seen
directly in \eqref{eq:ex-one-in-density}. At the $34$ vertex,
the $\nu$-dependent Gamma functions occur in the denominator,
so they supply no poles that could pinch the $\bar s$ contour.
At the $12$ vertex, the Gamma functions
$\Gamma(s\pm \frac{i\nu}{2})$ remain, but a pinch also requires a pole
of the incoming weight $w_1(s_1)$ at $s_1=\pm\alpha_1-n_1$.
The two sine factors cancel both pole families,
\begin{equation}
    \sin[\pi(s_1\pm\alpha_1)]\,
    \Gamma(s_1\pm\alpha_1)
    =
    \frac{\pi^2}
         {\Gamma(1-s_1-\alpha_1)\Gamma(1-s_1+\alpha_1)} .
\end{equation}
The right-hand side is entire in $s_1$. In particular,
the residue at $s_1=-\alpha_1$ vanishes, so that the
amplitude vanishes for a massless incoming particle. Thus neither vertex
gives a radial pinch, and the surviving poles are therefore the two scalar
double-trace families
\begin{equation}
    \Delta=\Delta_i+\Delta_j+2n,
    \qquad ij=12,34,
    \qquad n=0,1,\ldots .
    \label{eq:ex-one-in-block-families}
\end{equation}
For distinct towers, crossing each of these poles gives
a scalar conformal block with coefficient
\begin{equation}
    a_n^{ij}
    =
    -\underset{\Delta=\Delta_i+\Delta_j+2n}{\operatorname{Res}}
    \left[
        2\kappa_{d-\Delta}^{34}\,
        \rho_0^{-+++}\!\left(-i\left(\Delta-\tfrac d2\right)\right)
    \right].
\end{equation}
When poles from the two towers coincide, a double pole can also give a derivative of the scalar block.

\subsection{Two incoming legs at the same vertex}
\label{sec:ex-main-two-in}

We take $\boldsymbol\sigma=(-,-,+,+)$, with both incoming legs
attached to $X$. Simultaneous reflection $X\mapsto-X$,
$Y\mapsto-Y$ gives
\begin{equation}
    \mathcal A_{12|34}^{++--}=\mathcal A_{12|34}^{--++}.
\end{equation}

\vskip 4pt
For this assignment only $U$ winds. Since
$\Xi_{\nu;-1,0}^{--++}=e^{-i\pi d}\Xi_{\nu;1,0}^{--++}$,
the two continued waves enter in precisely the combination
appearing in \eqref{eq:partial-wave-U-monodromy}. Hence,
\begin{equation}
    \sum_{n=0,\pm1}
    \Xi_{\nu;n,0}^{--++}\,\mathcal F_{\nu,0}^{(n,0)}
    =
    \left[
        \Xi_{\nu;0,0}^{--++}
        +2e^{-i\pi d/2}\cosh(\pi\nu)\,\Xi_{\nu;1,0}^{--++}
    \right]\mathcal F_{\nu,0}^{(0,0)}.
    \label{eq:ex-two-in-continued-sum}
\end{equation}
Substituting the $(0,0)$ and $(1,0)$ entries of the table, the
coefficient in brackets factorises into a pair of sines at each
vertex,
\begin{multline}
    \Xi_{\nu;0,0}^{--++}
    +2e^{-i\pi d/2}\cosh(\pi\nu)\,\Xi_{\nu;1,0}^{--++}
    \\
    =
    \frac{8i\,e^{-i\pi(s+\bar s)}}{\sin[\pi(s+\bar s)]}
    \sin\!\left[\pi\left(s\pm\frac{i\nu}{2}\right)\right]
    \sin\!\left[\pi\left(\bar s\pm\frac{i\nu}{2}\right)\right].
    \label{eq:ex-two-in-common-weight}
\end{multline}
The four sine factors combine with the four Gamma functions in
$w_{\nu,M}(s,\bar s)$ by the reflection formula. The conformal
partial wave expansion therefore takes the form
\begin{equation}
 \mathcal A_{12|34}^{--++}(Q_i)
 =
 \int_{-\infty}^{\infty}\frac{{\rm d}\nu}{2\pi}\,
 \rho_0^{--++}(\nu)\,\mathcal F_{\nu,0}^{(0,0)}(Q_i),
 \label{eq:ex-two-in-harmonic-amplitude}
\end{equation}
with spectral density
\begin{multline}
    \rho_0^{--++}(\nu)
    =
    4i\pi^4\,e^{-i\pi\Sigma_\Delta/2}\,\mathcal N_\nu
    \int\prod_{i=1}^{4}
    \left[\frac{{\rm d}s_i}{2\pi i}\,w_i(s_i)\right]
    \int\frac{{\rm d}s\,{\rm d}\bar s}{(2\pi i)^2}
    \\
\times
    i\pi\,\delta(s_1+s_2+s-\kappa_3)\,
    i\pi\,\delta(s_3+s_4+\bar s-\kappa_3)
    \frac{e^{-i\pi(s+\bar s)}(M/2)^{-2(s+\bar s)}}
         {\sin[\pi(s+\bar s)]}
    \\
\times
    \frac{1}{
        \Gamma\left(1-s\pm \frac{i\nu}{2}\right)\,
        \Gamma\left(1-\bar s\pm \frac{i\nu}{2}\right)
    } . \label{eq:ex-two-in-cpw-density}
\end{multline}

\vskip 4pt
\paragraph{Conformal block expansion.} Combining the block and shadow
contributions as in \eqref{eq:ex-intro-block-contour}, we obtain
\begin{equation}
 \mathcal A_{12|34}^{--++}(Q_i)
 =
 \int_{\tfrac{d}{2}-i\infty}^{\tfrac{d}{2}+i\infty}
 \frac{{\rm d}{\Delta}}{2\pi i}\,
 2\kappa_{d-{\Delta}}^{34}\rho_0^{--++}(\nu)\,
 \mathcal G_{{\Delta},0}^{12,34}(Q_i).
 \label{eq:ex-two-in-block-contour}
\end{equation}
The sine factors in \eqref{eq:ex-two-in-common-weight}
cancel the poles of the internal weight
$w_{\nu,M}(s,\bar s)$ at both vertices.
Consequently, there are no radial poles in $\Delta$,
and the only poles of the block density to the right
of the principal series are the two scalar double-trace
families \eqref{eq:ex-block-double-trace-families},
\begin{equation}
 {\Delta}=\Delta_1+\Delta_2+2n,
 \qquad
 {\Delta}=\Delta_3+\Delta_4+2n,
 \qquad n=0,1,\ldots.
 \label{eq:ex-two-in-block-dimensions}
\end{equation}
For distinct towers, crossing each of these poles gives
a scalar conformal block with coefficient
\begin{equation}
 a_n^{ij}
 =
 -\underset{{\Delta}=\Delta_i+\Delta_j+2n}{\operatorname{Res}}
 \left[2\kappa_{d-{\Delta}}^{34}\rho_0^{--++}(\nu)\right],
 \qquad ij=12,34.
\end{equation}
By simultaneous reflection, the same expansion
holds for $\boldsymbol\sigma=(+,+,-,-)$.

\vskip 4pt
For massless external scalars in $d=2$, the same two towers of scalar double-trace blocks were obtained in \cite{Chang:2022jut}, where all four external particles are in the shadow basis. The result above extends this to general $d$ and to massive external particles. In these cases the candidate radial poles \eqref{eq:ex-block-radial-families} are distinct from the double-trace ones and cancel.

\subsection{One incoming leg at each vertex}
\label{sec:ex-main-alternating}

We take $\boldsymbol\sigma=(-,+,-,+)$, with one incoming leg
attached to each vertex. The simultaneous reflection
$X\mapsto-X$, $Y\mapsto-Y$ gives
\begin{equation}
    \mathcal A_{12|34}^{+-+-}=\mathcal A_{12|34}^{-+-+}.
\end{equation}

\vskip 4pt
For this assignment, the partial wave expansion receives
contributions from all five sheets listed in
Table~\ref{tab:ex-partial-wave-weights} for $-+-+$.
The timelike and mixed pairs contribute only to the Euclidean
sheet $(0,0)$. The four continued sheets arise from the
$\mathcal D\mathcal D$ integral. The sheets $(0,-1)$ and $(0,1)$
wind $V$ alone, while $(-1,-1)$ and $(1,1)$ wind both $U$ and $V$.
The conformal partial wave expansion therefore takes the form
\begin{equation}
 \mathcal A_{12|34}^{-+-+}(Q_i)
 =
 \sum_{(n_U,n_V)}
 \int_{-\infty}^{\infty}\frac{{\rm d}\nu}{2\pi}\,
 \rho_{0;n_U,n_V}^{-+-+}(\nu)\,
 \mathcal F_{\nu,0}^{(n_U,n_V)}(Q_i),
 \label{eq:ex-alt-harmonic-amplitude}
\end{equation}
where the sum runs over the five sheets above and
\begin{multline}
    \rho_{0;n_U,n_V}^{-+-+}(\nu)
    =
    e^{-i\pi\Sigma_\Delta/2}\,\mathcal N_\nu
    \int\prod_{i=1}^{4}
    \left[\frac{{\rm d}s_i}{2\pi i}\,w_i(s_i)\right]
    \int\frac{{\rm d}s\,{\rm d}\bar s}{(2\pi i)^2}\,
    w_{\nu,M}(s,\bar s)
    \\
\times
    i\pi\,\delta(s_1+s_2+s-\kappa_3)\,
    i\pi\,\delta(s_3+s_4+\bar s-\kappa_3)\,
    \Xi_{\nu;n_U,n_V}^{-+-+}.
\label{eq:ex-alt-cpw-density}
\end{multline}

\paragraph{Conformal block expansion.}
As for the four-point contact diagram, we first combine
the two orientations of each winding at the level of the
full partial wave.

\vskip 4pt
Consider first the two sheets on which only $V$ winds.
From Table~\ref{tab:ex-partial-wave-weights}, their weights
satisfy
\begin{equation}
    \Xi_{\nu;0,1}^{-+-+}
    =
    e^{i\pi(\Delta_{12}-\Delta_{34})}
    \Xi_{\nu;0,-1}^{-+-+}.
\end{equation}
Since the relative phase is independent of the radial
Mellin variables, the corresponding spectral densities
satisfy the same relation,
\begin{equation}
    \rho_{0;0,1}^{-+-+}(\nu)
    =
    e^{i\pi(\Delta_{12}-\Delta_{34})}
    \rho_{0;0,-1}^{-+-+}(\nu).
    \label{eq:ex-alt-V-density-pairing}
\end{equation}
The two continued partial waves thus enter in precisely
the combination \eqref{eq:partial-wave-V-only-monodromy},
giving
\begin{equation}
    \sum_{\pm}
    \rho_{0;0,\pm1}^{-+-+}(\nu)\,
    \mathcal F_{\nu,0}^{(0,\pm1)}
    =
    \Bigl[
        \rho_{0;0,1}^{-+-+}(\nu)
        +\rho_{0;0,-1}^{-+-+}(\nu)
    \Bigr]\mathcal F_{\nu,0}^{(0,0)} .
    \label{eq:ex-alt-V-only-sum}
\end{equation}

\vskip 4pt
For the two sheets on which $U$ and $V$ wind together,
the relative weights depend on the radial Mellin variables.
Using \eqref{eq:partial-wave-UV-monodromy} to express
$\mathcal F_{\nu,0}^{(-1,-1)}$ in terms of
$\mathcal F_{\nu,0}^{(1,1)}$ and the Euclidean partial
wave, the sum over all five sheets reduces to
\begin{equation}
    \sum_{n_U,n_V}
    \rho_{0;n_U,n_V}^{-+-+}(\nu)\,
    \mathcal F_{\nu,0}^{(n_U,n_V)}
    =
    \widehat\rho_{0;0,0}^{-+-+}(\nu)\,
    \mathcal F_{\nu,0}^{(0,0)}
    +
    \widehat\rho_{0;1,1}^{-+-+}(\nu)\,
    \mathcal F_{\nu,0}^{(1,1)},
    \label{eq:ex-alt-reduced-sum}
\end{equation}
where
\begin{align}
    \widehat\rho_{0;0,0}^{-+-+}(\nu)
    &=
    \rho_{0;0,0}^{-+-+}(\nu)
    +\rho_{0;0,1}^{-+-+}(\nu)
    +\rho_{0;0,-1}^{-+-+}(\nu)
+
    2e^{\frac{i\pi}{2}(\Delta_{12}-\Delta_{34})}
    \cos\!\left[\tfrac{\pi}{2}
    (\Delta_{12}+\Delta_{34})\right]
    \rho_{0;-1,-1}^{-+-+}(\nu),
    \notag\\[4pt]
    \widehat\rho_{0;1,1}^{-+-+}(\nu)
    &=
    \rho_{0;1,1}^{-+-+}(\nu)
    -e^{i\pi(\Delta_{12}-\Delta_{34})}
    \rho_{0;-1,-1}^{-+-+}(\nu).
    \label{eq:ex-alt-reduced-densities}
\end{align}

\vskip 4pt
Combining the block and shadow terms into a single
contour as in \eqref{eq:ex-intro-block-contour} and
applying the monodromy formula
\eqref{eq:ex-alt-rotated-scalar-block} on the remaining
sheet $(1,1)$, we obtain
\begin{multline}
    \mathcal A_{12|34}^{-+-+}(Q_i)
    =
    \int_{\frac d2-i\infty}^{\frac d2+i\infty}
    \frac{{\rm d}\Delta}{2\pi i}\,
    2\kappa_{d-\Delta}^{34}
    \Biggl\{
    \mathcal G_{\Delta,0}^{12,34}(Q_i)
    \\
    {}\times
    \Bigl[
        \widehat\rho_{0;0,0}^{-+-+}(\nu)
        +e^{-i\pi\Delta}
        \bigl(1+2i e^{-i\pi(\Delta_{12}-\Delta_{34})/2}
        S_\Delta\bigr)
        \widehat\rho_{0;1,1}^{-+-+}(\nu)
    \Bigr]
    \\
    {}+
    2i e^{-i\pi[\Delta+(\Delta_{12}-\Delta_{34})/2]}
    B_\Delta\,
    \widehat\rho_{0;1,1}^{-+-+}(\nu)\,
    \mathcal G_{1,1-\Delta}^{12,34;(+)}(Q_i)
    \Biggr\}.
    \label{eq:ex-alt-block-expansion}
\end{multline}
Here $S_\Delta$ and $B_\Delta$ are given in
\eqref{eq:app-block-monodromy-coefficients}, and
$\mathcal G_{1,1-\Delta}$ is the light-transform block
\eqref{eq:app-light-transform-block}, which solves the same Casimir
equations as the scalar block . Along the
principal contour it has dimension one and spin $J=1-\frac{d}{2}-i\nu$.

\paragraph{Radial poles.}
In addition to the double-trace poles
\eqref{eq:ex-block-double-trace-families} arising from the
angular integrations, the internal propagator gives the
candidate radial poles \eqref{eq:ex-block-radial-families}.
We determine which of these survive in the coefficients of
the two conformal blocks in \eqref{eq:ex-alt-block-expansion}.

\vskip 4pt
Consider first a pole $s-\frac{i\nu}{2}=-k$ of the internal
weight at the $12$ vertex. Since $p_\nu$ vanishes there,
\eqref{eq:ex-intro-common-spectral-weight} gives
\begin{equation}
    \left.\Xi_{\nu;n_U,n_V}^{-+-+}
    \right|_{s-\frac{i\nu}{2}=-k}
    =
    \Phi_{\Delta;n_U,n_V}^{-+-+},
    \qquad \Delta=\frac d2+i\nu .
\end{equation}
Substituting the entries of
Table~\ref{tab:ex-intro-exchange-continuations}
into the radial Mellin integrals
\eqref{eq:ex-alt-cpw-density} and combining the densities
according to \eqref{eq:ex-alt-reduced-densities}, the sum
over sheets multiplying the scalar block in
\eqref{eq:ex-alt-block-expansion} reduces to
\begin{multline}
    2\bigl[\cos(2\pi s_1)-\cos(2\pi\alpha_1)\bigr]
    \left[
        e^{2\pi i s_4}
        +i\frac{
            \cos(2\pi\alpha_3)
            -e^{-i\pi\Delta}\cos(2\pi\alpha_4)
        }{\sin(\pi\Delta)}
    \right]
    \\
    {}+
    2\bigl[\cos(2\pi s_2)-\cos(2\pi\alpha_2)\bigr]
    \left[
        e^{2\pi i s_3}
        +i\frac{
            \cos(2\pi\alpha_4)
            -e^{-i\pi\Delta}\cos(2\pi\alpha_3)
        }{\sin(\pi\Delta)}
    \right].
    \label{eq:ex-alt-scalar-pinch}
\end{multline}
A pinch at the $12$ vertex requires $s_j=\pm\alpha_j-n_j$
for both $j=1,2$. The two cosine differences therefore
vanish, while their coefficients are regular for generic
external dimensions. The same cancellation occurs at the
$34$ vertex.

\vskip 4pt
For the light-transform block, only the density
$\widehat\rho_{0;1,1}^{-+-+}(\nu)$ contributes.
At the same pole, the combination of sheet weights in
\eqref{eq:ex-alt-reduced-densities}, including the phase
$e^{-i\pi(\Delta_{12}-\Delta_{34})/2}$ from the monodromy
formula \eqref{eq:ex-alt-rotated-scalar-block}, gives
\begin{multline}
    e^{-i\pi(\Delta_{12}-\Delta_{34})/2}
    \Phi_{\Delta;1,1}^{-+-+}
    -
    e^{i\pi(\Delta_{12}-\Delta_{34})/2}
    \Phi_{\Delta;-1,-1}^{-+-+}
    \\
    =
    2\cos\!\left[
        \tfrac{\pi}{2}
        (\Delta_1+\Delta_2-\Delta_3-\Delta_4)
    \right]
    -
    2\cos\!\left[
        \pi\left(\Delta+\tfrac{\Sigma_\Delta}{2}-d\right)
    \right]
    \\
    =
    4\sin\!\left[
        \tfrac{\pi}{2}(\Delta+\Delta_1+\Delta_2-d)
    \right]
    \sin\!\left[
        \tfrac{\pi}{2}(\Delta+\Delta_3+\Delta_4-d)
    \right].
    \label{eq:ex-alt-light-pinch}
\end{multline}
The same expression is obtained at
$\bar s-\frac{i\nu}{2}=-k$ for the $34$ vertex.

\vskip 4pt
Of the four candidate radial families
\eqref{eq:ex-block-radial-families} at each vertex, the
family with $\epsilon_i=\epsilon_j=-1$ satisfies
\begin{equation}
    \frac{\Delta+\Delta_i+\Delta_j-d}{2}
    =1+N,
    \qquad N=0,1,\ldots .
\end{equation}
The corresponding sine in \eqref{eq:ex-alt-light-pinch}
therefore vanishes, cancelling this family of poles.
The remaining three families survive for generic external
dimensions.

\vskip 4pt
The double-trace and radial poles of the two conformal
block coefficients are thus
\begin{equation}
\begin{aligned}
    \Delta&=\Delta_i+\Delta_j+2n
    &&\text{in both coefficients},\\
    \Delta&=2+2\epsilon_i\alpha_i+2\epsilon_j\alpha_j+2N
    &&\text{in the light-transform coefficient only},
\end{aligned}
    \label{eq:ex-alt-block-poles}
\end{equation}
where $(i,j)=(1,2),(3,4)$, $n,N=0,1,\ldots$, and
\begin{equation*}
    (\epsilon_i,\epsilon_j)
    \in\{(+1,+1),(+1,-1),(-1,+1)\}.
\end{equation*}
The three surviving radial families at each vertex thus
appear as poles in the spin $J=1-\Delta$ of the
dimension-one light-transform block.

\vskip 4pt
For four massless external scalars and a massive exchanged
scalar, the external residues $s_i=-\alpha_i$ select the
family with $\epsilon_i=\epsilon_j=+1$ at each vertex.
The two sequences in \eqref{eq:ex-alt-block-poles} then
reduce to
\begin{equation}
    \Delta=\Delta_i+\Delta_j+2n,
    \qquad
    \Delta=\Delta_i+\Delta_j+2-d+2n,
    \qquad ij=12,34,\quad n=0,1,\ldots .
    \label{eq:ex-alt-massless-block-poles}
\end{equation}
The first sequence consists of the double-trace poles,
which contribute to both block coefficients. The second
consists of the radial poles of the internal propagator,
which survive only in the coefficient of the
light-transform block.

\vskip 4pt
Since the light-transform block has fixed dimension one,
the radial poles $\Delta_n=\Delta_i+\Delta_j+2-d+2n$
are poles in the spin,
\begin{equation}
    \Delta_L=1,
    \qquad
    J_{L,n}=1-\Delta_n=d-1-\Delta_i-\Delta_j-2n.
    \label{eq:discussion-radial-light-transform}
\end{equation}
The corresponding twists are $\Delta_L-J_{L,n}=\Delta_n$,
as follows from the invariance of the twist under the
light transform.

\vskip 4pt
For $d=2$ the double-trace and radial poles coincide
term by term. At each such location the radial and
double-trace Gamma functions together give a double
pole \cite{Pacifico:2024dyo,Pacifico:2025emk}. In the scalar coefficient the sum over sheets
cancels one power, leaving a simple pole. In the
light-transform coefficient the double pole survives.

\vskip 4pt
\paragraph{The OPE limit on the celestial sphere.}
Consider the contributions of successive poles
$\Delta_n=\Delta_0+2n$ to the conformal block expansion.
In the lightcone limit $U\to0$ at fixed $0<V<1$, both
the scalar block and its light transform have leading
behaviour $U^{\Delta_n/2}$, as follows from
\eqref{eq:app-collinear-scalar} and
\eqref{eq:app-collinear-light}. In this limit each
successive member of either tower is therefore suppressed
by an additional power of $U$.

\vskip 4pt
On the celestial sphere, however, $U\to0$ entails
$V\to1$. Writing $z=r e^{i\varphi}$ and
$\bar z=r e^{-i\varphi}$, the OPE limit corresponds to
$r\to0$ at fixed $\varphi$. From the pure power expansion
\eqref{eq:app-pure-power} we have, for $0<\varphi<\pi$,
\begin{equation}
    g_{\Delta_n,0}(U,V)\sim r^{\Delta_0+2n},
    \qquad
    g_{1,1-\Delta_n}(U,V+i0^+)
    \sim r\,f_{1-\Delta_0-2n}(\varphi),
    \label{eq:ex-alt-block-radial-behaviour}
\end{equation}
where $f_J(\varphi)$ is the angular solution of the
Casimir equation associated with the pure power solution
of spin $J$ \cite[App.~A.1]{Caron-Huot:2017vep}.

\vskip 4pt
For the scalar blocks, increasing $n$ increases the
scaling dimension at fixed spin zero, so that successive
terms are again suppressed by powers of $U=r^2$.
For the light-transform blocks, increasing $n$ changes
the spin at fixed dimension one. All members of the
tower therefore contribute at the same order in the
separation of the two points. In particular, already
the leading behaviour in the OPE limit receives
contributions from the entire tower of light-transform
blocks, which together determine its angular dependence.

\vskip 4pt
This is particularly transparent in $d=2$, where
$f_{1-\Delta}(\varphi)=e^{i(\Delta-1)\varphi}$.
The double poles found above also give rise to
derivatives of the light-transform block with respect
to its spin,
\begin{equation}
    \partial_\Delta g_{1,1-\Delta}
    =
    -\left.\partial_J g^{\rm pure}_{1,J}
    \right|_{J=1-\Delta}
    \sim i\varphi\,r\,e^{i(\Delta-1)\varphi}.
    \label{eq:ex-alt-light-spin-derivative}
\end{equation}
The logarithm generated by the double pole is therefore
$\tfrac12(\log z-\log\bar z)=i\varphi$, which likewise
leaves the leading power of $r$ unchanged.

\vskip 4pt
\paragraph{Connection with literature.} In \eqref{eq:ex-alt-block-expansion}, winding $V$ generates the
light-transform block of dimension one and spin $1-\Delta$.
The sum over sheets fixes its coefficient for general $d$ and
general external masses. At $d=2$ its spin is $J=-i\nu$. A
continuum with these quantum numbers was identified  in \cite[Eq.~(5.4)]{Atanasov:2021cje} in their split-signature
calculation with massless external scalars.

\vskip 4pt
In \cite{Chang:2023ttm} the same exchange for massless
external scalars was considered in general $d$. Their split representation gives an integral over scalar
principal-series partial waves together with a discrete sum
of residues \cite[Eq.~(5.24)]{Chang:2023ttm}. In $d=2$, they found that poles
of the scalar shadow block give rise to two chiral staggered
blocks \cite[Eq.~(5.48)]{Chang:2023ttm}.

\vskip 4pt
We observe that the shadow-block pole selects the same collinear
solution that appears through $V$-monodromy in
\eqref{eq:ex-alt-rotated-scalar-block}. To see this, consider a
discrete scalar of dimension $d-1+\ell$, with $\ell\geq1$. The shadow scalar has dimension $1-\ell$, at which its spin-$\ell$
descendant at level $\ell$ becomes a null primary,\footnote{See
\cite{Pasterski:2021fjn} for the $d=2$ classification
of primary descendants and \cite{Pano:2023slc}
for its extension to general $d$.} giving rise to
a pole in the scalar shadow block for generic external dimensions
\cite{Penedones:2015aga}.
In $d=2$, the shadow scalar has weights $h=\bar h=(1-\ell)/2$.
Each chiral factor of its block then has a pole whose residue is
proportional to the block of the descendant
\cite[App.~A]{Chang:2023ttm}. Taking the pole in one chiral
factor raises its weight by $\ell$, and at these dimensions
\begin{equation}
    h+\ell=1-h.
\end{equation}
This explains the primary weights $(1-h,h)$ and $(h,1-h)$
of the two staggered blocks. In our expansion, winding $V$
generates the solution with one reflected chiral weight already
at generic $h=\Delta/2$. It is this solution that gives the
light-transform block of dimension one and spin $1-\Delta$
in \eqref{eq:ex-alt-block-expansion}.

\subsection{Convergence of the conformal block expansions}
\label{subsec:ex-convergence}

The pole analysis of the preceding sections applies to
arbitrary external masses. To examine the convergence of
the corresponding conformal block expansions, we consider
four massless external scalars and a massive exchanged
scalar. In this case the external residues $s_i=-\alpha_i$
fix all radial Mellin variables and the spectral densities
are known in closed form.

\vskip 4pt
Since the amplitude with a single incoming particle
vanishes when the incoming particle is massless, it
suffices to consider the two scattering configurations
$\boldsymbol\sigma=(-,-,+,+)$ and
$\boldsymbol\sigma=(-,+,-,+)$.

\vskip 4pt
\paragraph{Large-$\Delta$ behaviour of the spectral densities.}
The angular integrals give the same three-point
coefficients as for the contact diagram. The additional
dependence on $\Delta$ arises from the internal propagator
and the sum over sheets. Setting
\begin{equation}
    s=\kappa_3+\alpha_1+\alpha_2,
    \qquad
    \bar s=\kappa_3+\alpha_3+\alpha_4,
    \label{eq:ex-massless-radial-variables}
\end{equation}
the spectral density on each sheet is given, up to factors
independent of $\Delta$, by
\begin{equation}
    \mathcal B^{\boldsymbol\sigma}_{n_U,n_V}(\Delta)
    \propto
    \kappa_{d-\Delta}^{34}\mathcal N_\nu\,
    \Gamma\!\left(s\pm\frac{i\nu}{2}\right)
    \Gamma\!\left(\bar s\pm\frac{i\nu}{2}\right)
    \Xi^{\boldsymbol\sigma}_{\nu;n_U,n_V}.
    \label{eq:ex-massless-sheet-density}
\end{equation}
Here and below we take generic external dimensions on
the principal series.

\vskip 4pt
As for the contact diagram, the reflection formula
and Stirling's approximation give, for $x=s,\bar s$
and $i\nu=\Delta-\tfrac d2$,
\begin{equation}
    \Gamma\!\left(x\pm\frac{i\nu}{2}\right)
    =
    \frac{\pi}{\sin[\pi(x-\tfrac{i\nu}{2})]}
    \frac{\Gamma(x+\tfrac{i\nu}{2})}
         {\Gamma(1-x+\tfrac{i\nu}{2})}
    \sim
    \frac{\pi\,(\Delta/2)^{2x-1}}
         {\sin[\pi(x-\tfrac{i\nu}{2})]} .
    \label{eq:ex-radial-Stirling}
\end{equation}
From Table~\ref{tab:ex-partial-wave-weights}, for both assignments the sheet weights
$\Xi^{\boldsymbol\sigma}_{\nu;n_U,n_V}$ are at most
linear in $\cosh(\pi\nu)$. The exponential growth of
this factor at large $|\mathrm{Im}\,\Delta|$ is compensated
by the two sine functions in the denominator of
\eqref{eq:ex-radial-Stirling}. The additional factor
in \eqref{eq:ex-massless-sheet-density} is therefore
bounded, away from its poles, by a power of $\Delta$
with exponent
\begin{equation}
    2\mathrm{Re}(s+\bar s)-2
    =
    \mathrm{Re}\,\Sigma_\Delta-3d+2 .
\end{equation}
Combining this with the estimate
\eqref{eq:4pt-contact-light-density-asymptotics}
for the angular integrals and using
$B_\Delta\simeq4^\Delta/8$, we obtain, for
$\mathrm{Re}\,\Delta\geq d/2$ away from the poles,
\begin{equation}
    \left|
    \mathcal B^{\boldsymbol\sigma}_{n_U,n_V}(\Delta)
    \right|
    \lesssim
    4^{-\mathrm{Re}\,\Delta}
    (1+|\Delta|)^p\,e^{-\pi|\mathrm{Im}\,\Delta|},
    \label{eq:ex-sheet-density-bound}
\end{equation}
where
\begin{equation}
    p=p_{\rm c}+2\mathrm{Re}(s+\bar s)-2
    =2\mathrm{Re}\,\Sigma_\Delta-\frac{7d}{2}-1 .
    \label{eq:ex-alt-residue-growth}
\end{equation}

\vskip 4pt
\paragraph{Closing the spectral contour.}
For each term in \eqref{eq:ex-intro-block-contour},
we first consider the spectral integral with the conformal
block on the Euclidean sheet, keeping its coefficient
$\mathcal B^{\boldsymbol\sigma}_{n_U,n_V}(\Delta)$ fixed.
Combining \eqref{eq:ex-sheet-density-bound} with the
large-$\Delta$ behaviour of the scalar conformal block
\eqref{eq:app-large-Delta}, we find that the integrand
is exponentially suppressed as $\mathrm{Re}\,\Delta
\to+\infty$ for $0<z<\bar z<1$. We may therefore close
the contour to the right. Continuing the resulting sum
of residues to the appropriate sheet gives
\begin{equation}
    \mathcal A_{12|34}^{\boldsymbol\sigma}(Q_i)
    =
    -\sum_{n_U,n_V}
    \sum_{\Delta_\star}
    \underset{\Delta=\Delta_\star}{\operatorname{Res}}
    \left[
        \mathcal B^{\boldsymbol\sigma}_{n_U,n_V}(\Delta)
        \mathcal G_{\Delta,0}^{12,34;(n_U,n_V)}(Q_i)
    \right].
        \label{eq:ex-discrete-sheet-expansion}
\end{equation}
The sum runs over the poles $\Delta_\star$ to the right of the spectral contour. For $d<4$ these are the poles with $\mathrm{Re}\,\Delta_\star>d/2$. For external dimensions on the principal series the radial poles $\Delta=\Delta_i+\Delta_j+2-d+2n$ have real part $2+2n$, so that for $d\geq4$ those with $2+2n\leq d/2$ would lie on the principal contour or to its left. In this case the spectral contour is deformed so as to keep them on its right, in accordance with the analytic continuation in $d$ described below \eqref{eq:radial-contour-dimension}.

\vskip 4pt
As for the contact diagram, the monodromy formula
\eqref{eq:ex-alt-rotated-scalar-block} is applied inside
each residue, so that the apparent poles at integer
$\Delta$ in the separate scalar and light-transform
contributions cancel in the full continued block.

\vskip 4pt
\paragraph{Two incoming legs at the same vertex.}
For $\boldsymbol\sigma=(-,-,+,+)$ only $U$ winds.
The sum over sheets cancels the radial poles at both
vertices, leaving the two scalar double-trace families
\eqref{eq:ex-block-double-trace-families}.
In this case the additional factors in the scalar
block coefficient take the form, for $x=s,\bar s$,
\begin{equation}
    \frac{1}{\Gamma(1-x\pm\tfrac{i\nu}{2})}
    =
    \frac{\sin[\pi(x+\tfrac{i\nu}{2})]}{\pi}
    \frac{\Gamma(x+\tfrac{i\nu}{2})}
         {\Gamma(1-x+\tfrac{i\nu}{2})}
    \sim
    \frac{\sin[\pi(x+\tfrac{i\nu}{2})]}{\pi}
    (\Delta/2)^{2x-1}.
\end{equation}
The product of the two sine functions is periodic
under $\Delta\to\Delta+2$. The residues at the
double-trace poles thus behave in magnitude as
\begin{equation}
    |a_n^{ij}|
    \sim
    4^{-\mathrm{Re}\,\Delta_n^{ij}}n^p,
    \qquad
    \Delta_n^{ij}=\Delta_i+\Delta_j+2n,
    \qquad ij=12,34 .
    \label{eq:ex-direct-residue-growth}
\end{equation}

\vskip 4pt
\paragraph{One incoming leg at each vertex.}
For $\boldsymbol\sigma=(-,+,-,+)$ the winding of $V$
also generates the light-transform block. The
trigonometric factors in the sheet weights and in
the monodromy formula
\eqref{eq:ex-alt-rotated-scalar-block} are periodic
under $\Delta\to\Delta+2$, as is the product of the
two sine functions in the denominator of
\eqref{eq:ex-radial-Stirling}.
The residues of the scalar block coefficient at
the double-trace poles therefore have the same
large-$n$ behaviour as
\eqref{eq:ex-direct-residue-growth}.

\vskip 4pt
For the light-transform block, the factor
$B_\Delta\simeq4^\Delta/8$ compensates the exponential
suppression in \eqref{eq:ex-direct-residue-growth}.
The residues of its coefficient thus behave in
magnitude as $n^p$, both at the double-trace poles
and at the radial poles
\begin{equation}
    \Delta=\Delta_i+\Delta_j+2-d+2n .
\end{equation}
These estimates hold uniformly on small circles of
fixed radius about the successive poles. In particular,
when the two families coincide in $d=2$, the coefficients
of both terms in the principal part of the double pole
are of order $n^p$.

\vskip 4pt
\paragraph{Convergence on the celestial sphere.}
Combining the above estimates with the large-$\Delta$
behaviour of the conformal blocks
\eqref{eq:app-large-Delta}, we find that for
$0<z<\bar z<1$ the terms in both expansions are
exponentially suppressed at large $n$. On the celestial
sphere, where $\bar z=z^*$, this suppression persists
for the scalar blocks, while for the light-transform
blocks the exponential dependence on $n$ becomes a
pure phase.

\vskip 4pt
For external dimensions on the principal series we have
\begin{equation}
    p=\frac d2-1 .
\end{equation}
The scalar block expansions for both assignments
therefore converge geometrically in the Euclidean
OPE domain. For the light-transform blocks, on the
other hand, the power $p$ is non-negative for $d\geq2$
and the individual terms generically fail to tend
to zero on the celestial sphere.

\vskip 4pt
As for the four-point contact diagram, we understand
the discrete expansion of the light-transform
contribution on the celestial sphere as the boundary
value of the sum obtained in the region
$0<z<\bar z<1$. In particular, the prescription
$V\to V+i0^+$ inherited from the winding of $V$ is
applied after summing over the poles, with the
external prefactor held fixed.

\section{Discussion}
\label{sec:discussion}

In the following we discuss some features of
celestial amplitudes that emerge from the examples
considered in this work.

\subsection{Celestial amplitudes and celestial correlators}

The appearance of the light-transform block in the celestial
amplitudes considered in this work raises the question of
whether the same contribution is present in the time-ordered
celestial correlators of
\cite{Sleight:2023ojm,Pacifico:2024dyo,Pacifico:2025emk,Malherbe:2025qex}.
To compare the two observables it is important to keep fixed
the positions of the external points on the two celestial
spheres.

\vskip 4pt
In perturbation theory the two observables differ in the
external legs. For celestial amplitudes these are obtained
by taking the radial Mellin transform of the Wightman
function, while for time-ordered celestial correlators
the same transform is applied to the Feynman propagator.
In momentum space, passing from the latter to the former
amounts to taking a discontinuity across the mass shell
of each external leg and selecting the appropriate sign
of the energy.

\vskip 4pt
For a massive scalar, the bulk-to-boundary propagator
for time-ordered celestial correlators
\cite{Sleight:2023ojm} and the conformal primary wave
function \eqref{CPWboxed} admit the radial Mellin
representations
\begin{subequations}
\begin{align}
    G_\Delta^{(m)}(X,Q_\sigma)
    &=
    \int\frac{{\rm d}s}{2\pi i}\,w(s)\,
    \frac{(X^2+i0^+)^{-s+\alpha}}
         {(-2\sigma Q\cdot X+i0^+)^\Delta},
    \label{eq:discussion-feynman-leg}
    \\
    \Psi_{\Delta,m}^{(\sigma)}(X;Q)
    &=
    \int\frac{{\rm d}s}{2\pi i}\,w(s)\,
    \frac{(X^2-i\sigma 0^+\,\mathrm{sgn}(X^0))^{-s+\alpha}}
         {(-2\sigma Q\cdot X+i0^+)^\Delta},
    \label{eq:discussion-wightman-leg}
\end{align}
\end{subequations}
where $Q_\sigma=\sigma Q$ with $Q$ future-directed and
$\alpha=\frac12(\Delta-\frac d2)$. The Mellin weight
$w(s)$ is the same in both cases. In particular, at
fixed $Q_\sigma$ the two external legs differ only in
the prescription for $X^2$.

\vskip 4pt
In the timelike regions $\mathcal A_\pm$, where $X^2=-R^2$,
the two prescriptions give
\begin{align}
    (X^2+i0^+)^{-s+\alpha}
    &=
    e^{-i\pi(s-\alpha)}R^{-2s+2\alpha},
    \\
    (X^2-i\sigma 0^+\,\mathrm{sgn}(X^0))^{-s+\alpha}
    &=
    e^{\pm i\pi\sigma(s-\alpha)}R^{-2s+2\alpha}.
\end{align}
The two external legs therefore coincide in
$\mathcal A_{-\sigma}$ and differ in $\mathcal A_\sigma$.
In the spacelike region $\mathcal D$, on the other hand,
$X^2=R^2$ and the two prescriptions coincide irrespective
of $\sigma$,
\begin{equation}
    G_\Delta^{(m)}(X,Q_\sigma)
    =
    \Psi_{\Delta,m}^{(\sigma)}(X;Q),
    \qquad X\in\mathcal D .
    \label{eq:discussion-common-spacelike-leg}
\end{equation}

\vskip 4pt
This observation has a simple consequence for the
conformal block expansions of the two observables.
Consider first the four-point contact diagram. The
contributions from $\mathcal A_\pm$ are proportional to
the Euclidean $D$-function in both cases, with different
coefficients owing to the radial phases above. The
contribution from $\mathcal D$, which gives rise to the
two boundary values in
\eqref{eq:general-contact-boundary-values}, is identical.
The difference between the two observables is therefore
proportional to the Euclidean $D$-function and involves
only scalar conformal blocks. In particular, the
coefficient of the light-transform block is the same
in both observables.

\vskip 4pt
A similar argument applies to the four-point exchange
diagram. The internal Feynman propagator is common to
the two observables, so that by
\eqref{eq:discussion-common-spacelike-leg} the contribution
with both vertices in $\mathcal D$ is identical.
When both vertices lie on timelike sheets the angular
integrals are proportional to Euclidean exchanges.
When only one vertex lies in $\mathcal D$, the
continuations derived in Appendix~\ref{subsec::aconteads} can give rise to
a winding of $U$ but leave $V$ unchanged. Indeed,
denoting by $\theta_{ij}$ the phase acquired by $Q_{ij}$
along the continuation, for $i=1,2$ and $j=3,4$ the
phase $\theta_{ij}$ depends only on the leg attached
to the vertex in $\mathcal D$. Consequently,
\begin{equation}
    -2\pi n_V
    =
    \theta_{14}+\theta_{23}-\theta_{13}-\theta_{24}
    =0.
\end{equation}
Since a winding of $U$ alone multiplies each scalar
block by a phase, the entire light-transform contribution
arises from the integration over $\mathcal D\mathcal D$.
Its coefficient is therefore identical in the two
observables, for general $d$ and arbitrary external
masses.

\vskip 4pt
\paragraph{Analytic continuation of celestial correlators.}
The appearance of the light-transform block in
time-ordered celestial correlators can also be understood
directly from their conformal partial wave expansion.
Consider the exchange of a scalar of mass $M$ in the
$12|34$ channel. We denote the corresponding contribution
to the time-ordered celestial correlator by
$\mathcal C_{12|34}^{\boldsymbol\sigma}(Q_i)$, where
$\boldsymbol\sigma=(\sigma_1,\ldots,\sigma_4)$ specifies
the celestial spheres $S^d_{\sigma_i}$ on which the
external points lie. For all four points on the future
celestial sphere, we have \cite{Pacifico:2025emk}
\begin{equation}
    \mathcal C_{12|34}^{++++}(Q_i)
    =
    \int_{-\infty}^{+\infty}
    \frac{{\rm d}\nu}{2\pi}\,
    \rho_{\rm E}(\nu)\,
    \mathcal F_{\nu,0}^{(0,0)}(Q_i),
    \label{eq:discussion-euclidean-exchange}
\end{equation}
where $\rho_{\rm E}(\nu)$ is the spectral density on
the Euclidean sheet, in the normalisation of the present
work and suppressing the two cubic vertex factors.

\vskip 4pt
The Feynman prescription on the pairwise invariants
\cite{Sleight:2023ojm} reads
\begin{equation}
    -2(\sigma_i Q_i)\cdot(\sigma_j Q_j)+i0^+
    =
    \sigma_i\sigma_j Q_{ij}+i0^+.
    \label{eq:discussion-correlator-prescription}
\end{equation}
The invariants associated with points on opposite
celestial spheres are thus continued through $+\pi$,
while those associated with points on the same sphere
are left unchanged.

\vskip 4pt
Up to a simultaneous reversal of all signs, it suffices
to consider configurations with at most two points on
the past celestial sphere. Following the continuations
of the cross-ratios and including the phase of the
external prefactor \eqref{eq:D-function-prefactor},
as in \eqref{eq:4pt-contact-continued-D}, the partial
wave in \eqref{eq:discussion-euclidean-exchange} is
replaced by
\begin{equation}
    \mathcal F_{\nu,0}^{(0,0)}
    \quad\longrightarrow\quad
    \begin{cases}
        \mathcal F_{\nu,0}^{(0,0)},
        & \text{all points on $S^d_+$},\\[4pt]
        e^{-i\pi\Delta_a}\,
        \mathcal F_{\nu,0}^{(0,0)},
        & \text{point $a$ on $S^d_-$},\\[4pt]
        \mathcal F_{\nu,0}^{(1,0)},
        & \text{points $1,2$ on $S^d_-$},\\[4pt]
        e^{-i\pi(\Delta_1+\Delta_4)}\,
        \mathcal F_{\nu,0}^{(-1,-1)},
        & \text{points $1,3$ on $S^d_-$},\\[4pt]
        e^{-i\pi(\Delta_2+\Delta_3)}\,
        \mathcal F_{\nu,0}^{(0,1)},
        & \text{points $1,4$ on $S^d_-$}.
    \end{cases}
    \label{eq:discussion-correlator-sheets}
\end{equation}
In all cases the spectral density $\rho_{\rm E}(\nu)$
is unchanged. The entire dependence of the time-ordered
celestial correlator on the assignment of external
points to the two celestial spheres is thus encoded
in the analytic continuation of a single function
of the pairwise invariants. In particular, it suffices
to determine the correlator on the Euclidean sheet
and subsequently implement the Feynman prescription
\eqref{eq:discussion-correlator-prescription}. In this sense, time-ordered celestial correlators
provide a simpler analytic starting point.

\vskip 4pt
For celestial amplitudes, on the other hand, the
assignment of incoming and outgoing particles also
determines the relative phases of the contributions
from the different regions of Minkowski space and
hence the spectral densities themselves, as in
\eqref{eq:intro-exchange-cpw}. A particularly simple
illustration of this distinction is provided by
configurations with all external points on the same
celestial sphere. The time-ordered celestial correlator
is generically non-vanishing, while the corresponding
all-incoming and all-outgoing celestial amplitudes
vanish by energy conservation.

\vskip 4pt
When a single point lies on the past celestial sphere,
the continuation can be implemented by a rescaling of
the corresponding null vector and gives an overall
phase by homogeneity. When points $1,2$ lie on the
past celestial sphere, only $U$ winds and each scalar
conformal block acquires a phase. For the remaining
two configurations $V$ also winds, either together
with $U$ or on its own. It follows from the monodromy
formula \eqref{eq:ex-alt-rotated-scalar-block} that
in both cases the conformal block expansion contains
light-transform blocks in addition to the scalar
blocks.

\vskip 4pt
For instance, for the exchange of a massive scalar between
four massless external scalars, the radial poles of the
time-ordered celestial correlator are located at
\cite{Pacifico:2024dyo,Pacifico:2025emk}
\begin{equation}
    \Delta_n=\Delta_i+\Delta_j+2-d+2n,
    \qquad ij=12,34,
    \qquad n=0,1,\ldots\,.
\end{equation}
On the Euclidean sheet these give rise to towers of
scalar conformal blocks of dimensions $\Delta_n$.
For each of the continuations in
\eqref{eq:discussion-correlator-sheets}, the scalar
block coefficient acquires, apart from the phase of
the external prefactor, the factor
\begin{equation}
    e^{-i\pi n_U\Delta}
    \left[
        1+2i n_V
        e^{-i\pi n_V(\Delta_{12}-\Delta_{34})/2}
        S_\Delta
    \right],
\end{equation}
which is non-vanishing at $\Delta=\Delta_n$ for generic
external dimensions. The radial poles thus persist in
the scalar block coefficient for all configurations
of the external points.

\vskip 4pt
Upon continuing points $1,3$ or $1,4$ to the past
celestial sphere, the same poles also appear in the
coefficient of the light-transform block, as poles
in the spin
\begin{equation}
    J_{L,n}=1-\Delta_n
    =d-1-\Delta_i-\Delta_j-2n.
\end{equation}
The two towers have the same twists, as follows from
the invariance of the twist under the light transform.

\vskip 4pt
Comparing with \eqref{eq:ex-alt-massless-block-poles},
we see that in the celestial amplitude the radial
poles survive only in the coefficient of the
light-transform block. Indeed, for massless external
particles $s_i=-\alpha_i$, so that the two cosine
differences in \eqref{eq:ex-alt-scalar-pinch} vanish,
cancelling the radial poles in the coefficient of the
scalar block. The coefficient of the light-transform
block, on the other hand, is identical in the two
observables, since it receives contributions only
from the region $\mathcal D\mathcal D$, where the
two prescriptions for the external legs coincide
by \eqref{eq:discussion-common-spacelike-leg}.

\subsection{OPE channels and light-ray operators}
The appearance of the light-transform block depends on the
choice of OPE channel relative to the assignment of incoming
and outgoing particles. Consider first the assignment
$\boldsymbol\sigma=(-,-,+,+)$. The pairs $12$ and $34$
are respectively the incoming and outgoing two-particle
states. The conformal partial wave expansion in the
$12|34$ channel then has the interpretation of a decomposition
into unitary representations of the Lorentz group
$SO(1,d+1)$. Only $U$ winds and, upon summing over sheets,
the expansion involves Euclidean partial waves only.

\vskip 4pt
For the assignment $\boldsymbol{\sigma}=(-,+,-,+)$, consider
the scattering process $1+3\to2+4$. The appearance of the
light-transform block in the conformal block expansion of this
amplitude depends on the choice of OPE channel. This is
particularly transparent for the contact diagram. In the
$12|34$ channel, each pair consists of one incoming and one
outgoing particle and therefore does not define a state. The expansion in this channel is then not a sum over intermediate states, and it contains both scalar and
light-transform blocks. In the $13|24$ channel, the two pairs
are instead the incoming and outgoing two-particle states, and
the same amplitude admits an expansion in scalar blocks alone.
Indeed, the cross-ratios in this channel are
\begin{equation}
    U'=\frac{1}{U},
    \qquad
    V'=\frac{V}{U},
    \label{eq:discussion-crossed-ratios}
\end{equation}
so that the simultaneous winding of $U$ and $V$ at fixed $U/V$,
which generates the light-transform block in the $12|34$
channel, is a winding of $U'$ alone in the $13|24$ channel.
The latter simply multiplies each conformal block by a phase.

\vskip 4pt
There is a suggestive parallel with the properties of
light-ray operators in Lorentzian conformal field theory.
The light transform of a local primary $\mathcal O$ of
dimension $\Delta$ and spin $J$ annihilates the vacuum for
$\Delta+J>1$ \cite[Lemma~2.1]{Kravchuk:2018htv},
\begin{equation}
    \mathbf L[\mathcal O]|0\rangle=0,
    \label{eq:discussion-light-transform-vacuum}
\end{equation}
while its matrix elements between excited states can be
non-vanishing. Suppose that the contribution of the
light-transform block admitted an interpretation in terms
of matrix elements of the light transform of the exchanged
primary. In the $13|24$ channel the relevant matrix elements
would schematically be
\begin{equation}
    \langle 0|\mathbf L[\mathcal O]|1,3\rangle,
    \qquad
    \langle 2,4|\mathbf L[\mathcal O]|0\rangle,
    \label{eq:discussion-light-transform-direct}
\end{equation}
which would vanish by
\eqref{eq:discussion-light-transform-vacuum} and its
conjugate. In the $12|34$ channel, on the other hand, we
would encounter matrix elements between one-particle states,
\begin{equation}
    \langle 2|\mathbf L[\mathcal O]|1\rangle,
    \qquad
    \langle 4|\mathbf L[\mathcal O]|3\rangle,
    \label{eq:discussion-light-transform-crossed}
\end{equation}
which need not vanish. This is consistent with the pattern
found for both contact and exchange diagrams, where the
light-transform block survives the sum over sheets only
when each pair consists of one incoming and one outgoing
particle. For massless external scalars in split signature, the coefficient of the light-ray contribution was matched in \cite[Eq.~(5.4)]{Atanasov:2021cje} with a product of two three-point coefficients involving the light transform of the exchanged operator, up to an overall factor. It would be interesting to understand whether
this observation can be made precise and, in particular,
whether the coefficient of the light-transform block obtained here factorises in terms of matrix elements of the form
\eqref{eq:discussion-light-transform-crossed}.

\vskip 4pt
An interesting question would also be to understand how the
representation \eqref{eq:intro-exchange-cpw} in terms
of analytically continued scalar partial waves is
related to the Euclidean conformal partial wave
expansion \eqref{eq:intro-cpwe} in the same OPE
channel. In particular, how is the contribution of
the light-transform block encoded in the spectral
densities of integer spin? Note that the light-transform block has dimension one and behaves as $U^{1/2}$ for $U\to0$ on the celestial sphere, so that for $d>2$ it is not normalisable with respect to the pairing under which the Euclidean partial waves, which behave as $U^{d/4}$, are orthogonal. In this respect, we note that the coefficient $B_\Delta$ of the light-transform block in the monodromy formula \eqref{eq:ex-alt-rotated-scalar-block} has poles at $\Delta=1$ and at $\Delta=-n$ with $n=0,1,2,\ldots\,$. At these points the quantum numbers \eqref{eq:intro-light-transform} of the light-transform block are $(1,0)$ and $(1,n+1)$, with dimension one and integer spin. The values $\Delta=-n$ are those of the scalar tachyons on a de Sitter slice, with squared mass $-n(n+d)$, which are related to the discrete series of representations of the de Sitter group \cite{Bros:2010wa,Epstein:2014jaa}. These poles cancel in the full continued block and lie to the left of the contour of the spectral integral, so that they do not contribute to the discrete expansions obtained above. They suggest, however, that the light-transform blocks are the continuation to non-integer spin of these representations.

\subsection{Convergence and unitarity}
In a unitary conformal field theory the convergence
of the Euclidean OPE follows from radial quantisation
and the state-operator correspondence
\cite{Pappadopulo:2012jk}. Inserting a complete set
of states on a sphere separating the two pairs of
operators gives an expansion in eigenstates of the
dilatation operator, whose convergence follows from
the finiteness of the norms of the states created
by the two pairs.

\vskip 4pt
For late-time correlators in de Sitter space, unitarity
refers to the Hilbert space of the bulk theory and
its decomposition into unitary representations of
$SO(1,d+1)$. In perturbation theory the representation
of Bunch-Davies correlators in terms of EAdS Witten
diagrams \cite{Sleight:2020obc,Sleight:2021plv}
gives rise to a conformal block expansion by deforming
the principal series contour. The dimensions obtained
in this way are generally complex and need not label
states in the de Sitter Hilbert space. The usual
argument for convergence based on radial quantisation
therefore does not directly apply.

\vskip 4pt
The situation is similar for celestial amplitudes.
Even when the principal series integral has an
interpretation as a decomposition into unitary
representations of the Lorentz group, the discrete
expansion involves poles away from the principal
series. Its convergence depends on the large-$\Delta$
behaviour of the spectral density and of the conformal
blocks. The contact and exchange diagrams studied here
provide examples in which two solutions of the same
Casimir equations, with the same twist, have different
domains of convergence. For the four-point contact
diagram and for the exchange diagram with massless
external legs, the scalar block expansion converges
geometrically in the Euclidean OPE domain. The
light-transform expansion converges for
$0<z<\bar z<1$, while on the celestial sphere its
individual terms generically fail to tend to zero
for external dimensions on the principal series
and $d\geq2$. There the discrete expansion is understood
as the boundary value of the sum, with the prescription
fixed by the external wave functions.

\vskip 4pt
It is interesting that the region $0<z<\bar z<1$, in which
both conformal block expansions converge, admits a natural
interpretation in terms of scattering in split signature.
In four spacetime dimensions, continuing from signature
$(1,3)$ to $(2,2)$ replaces the celestial sphere by a
celestial torus of Lorentzian signature, on which $z$ and
$\bar z$ are real and independent. More generally, the
Lorentz group in signature $(2,d)$ is $SO(2,d)$, the
conformal group of $d$-dimensional Lorentzian space,
which is the natural setting for the light transform
\cite{Kravchuk:2018htv}. Celestial amplitudes in split signature have also been studied
in an ambidextrous basis obtained by applying light transforms to the external massless states \cite{Sharma:2021gcz,Jorge-Diaz:2022dmy}. It would be interesting to
understand the relation between the discrete expansion
obtained here by analytic continuation and the conformal
block expansion of amplitudes computed directly in split
signature \cite{Atanasov:2021cje}.

\vskip 4pt
We emphasise, however, that the better behaviour of the conformal blocks in this region does not by itself imply the convergence of the discrete expansion. At tree level the convergence found above can be traced to the fact that the amplitudes are given by EAdS Witten diagrams and their analytic continuations, for which the conformal block expansion converges as in anti-de Sitter space. The situation is analogous to that of late-time correlators in de Sitter space \cite{Sleight:2020obc,Sleight:2021plv}. This is, however, a property of the perturbative expansion. The unitarity of the theory is that of Minkowski space with signature $(1,d+1)$, which organises the states into unitary representations of $SO(1,d+1)$ and not of $SO(2,d)$. There is therefore no analogue of the argument that guarantees the convergence of the operator product expansion in a unitary Lorentzian conformal field theory, and beyond perturbation theory the discrete expansion may be only asymptotic.

\subsection{The celestial OPE and quasi-normal modes} 

If the conformal dimensions appearing in the discrete
expansion need not label states in the Hilbert space of
the theory, what is their physical interpretation?

\vskip 4pt
For celestial amplitudes, the analogue of time evolution
is provided by a Lorentz boost of one pair of external
particles relative to the other. Such a boost acts as a dilatation on the
celestial sphere. In a conformal frame in which three of the points are
at $0$, $1$ and $\infty$, write
$z=re^{i\varphi}$, $\bar z=re^{-i\varphi}$ and set
$r=e^{-\tau}$. The OPE limit $r\to0$ corresponds to
a large boost $\tau\to+\infty$. Along the principal
series the leading behaviour of the scalar block is
\begin{equation}
    g_{\Delta,0}(U,V)
    \sim r^\Delta
    =e^{-\frac d2\tau}e^{-i\nu\tau},
    \qquad
    \Delta=\frac d2+i\nu .
    \label{eq:discussion-boost-modes}
\end{equation}
Up to the common factor $e^{-d\tau/2}$, the spectral
integral thus takes the form of a Fourier integral in
the boost parameter. A pole at $\Delta=\Delta_\star$
to the right of the principal contour corresponds to
a pole at
$\nu_\star=-i(\Delta_\star-\frac d2)$ in the lower
half of the complex $\nu$-plane. Its contribution
decays as $e^{-\Delta_\star\tau}$ at large $\tau$.
In this sense the poles of the scalar block coefficient
are the analogue of quasi-normal frequencies for
dilatations on the celestial sphere. A related
interpretation of the conformal block expansion of
late-time correlators in de Sitter space, in terms of
quasi-normal modes of the static patch, was discussed
in \cite{Arkani-Hamed:2015bza}.\footnote{Note that on the de Sitter slices of the region $\mathcal D$ this boost is the generator of time translations of the static patch.}

\vskip 4pt
For the light-transform block the scaling dimension
is fixed to one. The contribution of a pole at
$\Delta=\Delta_\star$ behaves instead as
\begin{equation}
    g_{1,1-\Delta_\star}(U,V+i0^+)
    \sim e^{-\tau}f_{1-\Delta_\star}(\varphi).
    \label{eq:discussion-angular-modes}
\end{equation}
All poles therefore give the same leading decay in
the boost parameter. They are poles in the complex
angular momentum at fixed scaling dimension, as for
Regge poles, and together determine the angular
dependence of the leading term in the OPE limit.

\newpage

\section*{Acknowledgments}

CS and MT thank Andrea Puhm for valuable discussions. This research was supported by the European Union (ERC grant ``HoloBoot'', project number 101125112),\footnote{Views and opinions expressed are however those of the author(s) only and do not necessarily reflect those of the European Union or the European Research Council. Neither the European Union nor the granting authority can be held responsible for them.} and by the INFN initiatives FLAG and STEFI. The authors made use of ChatGPT and Claude for some consistency checks, preparation of the figures, and editing of the manuscript. The authors take full responsibility for the content of this paper.

\appendix

\section{Conformal partial waves and conformal blocks}
\label{app:conformal-partial-waves}

Consider a four-point function of scalar primaries of dimensions
$\Delta_i$. The conformal block $\mathcal G_{\Delta,J}^{12,34}$
encodes the contribution of a primary of dimension $\Delta$ and
spin $J$ and all its descendants to the $12|34$ OPE channel.
We strip off the external prefactor defined in
\eqref{eq:D-function-prefactor} by writing
\begin{equation}
    \mathcal G_{\Delta,J}^{12,34}(Q_i)
    =
    \mathcal P_{12|34}(Q_i)\,g_{\Delta,J}(U,V).
\end{equation}
We normalise the block to have unit leading OPE coefficient.
For scalar exchange this means
$g_{\Delta,0}(U,V)\sim U^{\Delta/2}$ as $U\to0$ and $V\to1$.

\vskip 4pt
Conformal blocks of shadow dimensions $\Delta$ and $d-\Delta$
have the same quadratic Casimir eigenvalue. On the Euclidean
sheet, the conformal partial wave is the single-valued
combination of these two blocks. Writing
$\Delta_\pm=\tfrac d2\pm i\nu$, our normalisation is
\begin{equation}
    \mathcal F_{\nu,J}^{(0,0)}(Q_i)
    =
    \kappa_{\Delta_-,J}^{34}\,
    \mathcal G_{\Delta_+,J}^{12,34}(Q_i)
    +
    \kappa_{\Delta_+,J}^{12}\,
    \mathcal G_{\Delta_-,J}^{12,34}(Q_i),
    \label{eq:app-block-shadow}
\end{equation}
where
\begin{equation}
    \kappa_{\beta,J}^{ij}
    =
    \pi^{d/2}
    \frac{
        \Gamma(\beta-\tfrac d2)\,\Gamma(\beta+J-1)
    }{
        \Gamma(\beta-1)\,\Gamma(d-\beta+J)
    }
    \frac{
        \Gamma\!\left(\tfrac{d-\beta+J+\Delta_{ij}}{2}\right)
        \Gamma\!\left(\tfrac{d-\beta+J-\Delta_{ij}}{2}\right)
    }{
        \Gamma\!\left(\tfrac{\beta+J+\Delta_{ij}}{2}\right)
        \Gamma\!\left(\tfrac{\beta+J-\Delta_{ij}}{2}\right)
    } .
    \label{eq:app-scalar-shadow-coefficient}
\end{equation}
Here $\Delta_{ij}=\Delta_i-\Delta_j$. For scalar exchange we
write $\kappa_\beta^{ij}=\kappa_{\beta,0}^{ij}$.

\subsection{Conformal blocks and the light transform}
\label{app:scalar-light-transform-blocks}

Conformal blocks are simultaneous eigenfunctions of the
quadratic and quartic Casimir operators of the conformal
group. For an exchanged primary of dimension $\beta$ and
spin $J$, the corresponding eigenvalues are
\begin{equation}
    c_2=\tfrac12\bigl[J(J+d-2)+\beta(\beta-d)\bigr],
    \qquad
    c_4=J(J+d-2)(\beta-1)(\beta-d+1).
    \label{eq:app-casimir-eigenvalues}
\end{equation}
Both eigenvalues are invariant under the transformations
\begin{equation}
    J\to 2-d-J,
    \qquad
    \beta\to d-\beta,
    \qquad
    (\beta,J)\to(1-J,1-\beta).
\end{equation}
The second and third transformations correspond to the
shadow and light transforms, respectively
\cite{Kravchuk:2018htv}. For generic parameters these
transformations generate eight pairs of quantum numbers
with the same Casimir eigenvalues
\cite[App.~A]{Caron-Huot:2017vep}.

\vskip 4pt
\paragraph{Pure power solutions.}
To distinguish the corresponding solutions of the Casimir
equations, we write
\begin{equation}
    U=z\bar z,
    \qquad
    V=(1-z)(1-\bar z),
    \label{eq:app-complex-cross-ratios}
\end{equation}
and treat $z$ and $\bar z$ as independent complex variables.
On the Euclidean section $\bar z=z^*$.
A basis of solutions is given by the pure power solutions
\cite[App.~A]{Caron-Huot:2017vep}, defined by their expansion
for $0<z\ll\bar z\ll1$,
\begin{equation}
    g^{\rm pure}_{\beta,J}(z,\bar z)
    =
    z^{\frac{\beta-J}{2}}\bar z^{\frac{\beta+J}{2}}
    \sum_{m,n\geq0}c_{m,n}
    \left(\frac{z}{\bar z}\right)^m\bar z^{\,n},
    \qquad c_{0,0}=1 .
    \label{eq:app-pure-power}
\end{equation}
The light transform preserves the twist $\beta-J$ and
maps $\beta+J$ to $2-\beta-J$. The corresponding pure
power solution, which we refer to as the
\emph{light-transform block}, therefore behaves as
\begin{equation}
    g^{\rm pure}_{1-J,1-\beta}(z,\bar z)
    \sim
    z^{\frac{\beta-J}{2}}\bar z^{1-\frac{\beta+J}{2}} .
\end{equation}

\vskip 4pt
For scalar exchange, $(\beta,J)=(\Delta,0)$, the Euclidean
conformal block is itself a pure power solution,
$g_{\Delta,0}=g^{\rm pure}_{\Delta,0}$. Its light-transform
block has dimension one and spin $1-\Delta$,
\begin{equation}
    g_{1,1-\Delta}(U,V)
    :=
    g^{\rm pure}_{1,1-\Delta}(z,\bar z)
    =
    z^{\frac{\Delta}{2}}\bar z^{1-\frac{\Delta}{2}}
    \bigl(1+\ldots\bigr).
    \label{eq:app-light-transform-block}
\end{equation}
The Euclidean scalar block is symmetric under the
interchange of $z$ and $\bar z$ and regular at $z=\bar z$.
The light-transform block depends on the ordering of the
two variables and is generically multivalued around this
locus as a function of $U$ and $V$.

\vskip 4pt
\paragraph{The two lightcone solutions.}
Consider the limit $U\to0$ at fixed $0<V<1$, with $z\to0$
and $\bar z\to1-V$. The reduced scalar block behaves as
\cite[Eq.~(A.20)]{Caron-Huot:2017vep}
\begin{equation}
    g_{\Delta,0}(U,V)
    \sim U^{\Delta/2}F(V),
    \qquad
    F(V)={}_2F_1(a,b;\Delta;1-V),
    \label{eq:app-collinear-scalar}
\end{equation}
where
\begin{equation*}
    a=\frac{\Delta-\Delta_{12}}{2},
    \qquad
    b=\frac{\Delta+\Delta_{34}}{2}.
\end{equation*}
The hypergeometric equation has exponents $0$ and $1-\Delta$
at $V=1$. The scalar block selects the solution $F(V)$ regular
there. The second solution gives the lightcone limit of the
light-transform block \eqref{eq:app-light-transform-block},
\begin{equation}
\begin{aligned}
    g_{1,1-\Delta}(U,V)&\sim U^{\Delta/2}H(V),\\
    H(V)&=(1-V)^{1-\Delta}\,
    {}_2F_1(1+a-\Delta,1+b-\Delta;2-\Delta;1-V).
\end{aligned}
    \label{eq:app-collinear-light}
\end{equation}
Indeed, for $0<z\ll\bar z\ll1$ we have $1-V\sim\bar z$,
so that $U^{\Delta/2}(1-V)^{1-\Delta}
\sim z^{\Delta/2}\bar z^{1-\Delta/2}$, in agreement with
\eqref{eq:app-light-transform-block}.

\vskip 4pt
\paragraph{Behaviour at large $\Delta$.}
To determine the leading exponential behaviour of the two
blocks at large $\Delta$, we use the Casimir equations in
the variables $z$ and $\bar z$. The quadratic and quartic
Casimir operators read \cite[Eq.~(A.2)]{Caron-Huot:2017vep}
\begin{equation}
\begin{aligned}
    C_2&=D_z+D_{\bar z}
    +(d-2)\frac{z\bar z}{z-\bar z}
    \bigl[(1-z)\partial_z-(1-\bar z)\partial_{\bar z}\bigr],\\
    C_4&=\left(\frac{z\bar z}{z-\bar z}\right)^{d-2}
    (D_z-D_{\bar z})
    \left(\frac{z\bar z}{z-\bar z}\right)^{2-d}
    (D_z-D_{\bar z}),
\end{aligned}
    \label{eq:app-casimir-operators}
\end{equation}
where
\begin{equation}
    D_z
    =
    z^2\partial_z\bigl[(1-z)\partial_z\bigr]
    +\tfrac12(\Delta_{12}-\Delta_{34})\,z^2\partial_z
    +\tfrac14\Delta_{12}\Delta_{34}\,z ,
    \label{eq:app-casimir-Dz}
\end{equation}
and similarly for $D_{\bar z}$. For both blocks the eigenvalues
\eqref{eq:app-casimir-eigenvalues} are
$c_2=\tfrac12\Delta(\Delta-d)$ and $c_4=0$.

\vskip 4pt
At fixed $d$ and external dimensions, we consider the ansatz
\begin{equation}
    g(z,\bar z)
    =
    e^{\Delta\,\psi(z,\bar z)}
    \bigl[h(z,\bar z)+O(\Delta^{-1})\bigr],
    \label{eq:app-large-Delta-ansatz}
\end{equation}
with $\psi$ and $h$ independent of $\Delta$. Each derivative
acting on the exponential gives a factor of $\Delta$, so that
\begin{equation}
    D_z\,g
    =
    \bigl[\Delta^2 z^2(1-z)(\partial_z\psi)^2
    +O(\Delta)\bigr]g .
\end{equation}
Away from $z=\bar z$, the term proportional to $d-2$ in $C_2$
is subleading and the two powers of $z\bar z/(z-\bar z)$ in
$C_4$ cancel at leading order. Keeping the terms of order
$\Delta^2$ and $\Delta^4$ in the quadratic and quartic Casimir
equations, respectively, gives
\begin{equation}
\begin{aligned}
    z^2(1-z)(\partial_z\psi)^2
    +\bar z^2(1-\bar z)(\partial_{\bar z}\psi)^2
    &=\tfrac12,\\
    \bigl[z^2(1-z)(\partial_z\psi)^2
    -\bar z^2(1-\bar z)(\partial_{\bar z}\psi)^2\bigr]^2
    &=0 .
\end{aligned}
    \label{eq:app-large-Delta-leading}
\end{equation}
It follows that
\begin{equation}
    \partial_z\psi=\pm\frac{1}{2z\sqrt{1-z}},
    \qquad
    \partial_{\bar z}\psi=\pm\frac{1}{2\bar z\sqrt{1-\bar z}},
    \label{eq:app-large-Delta-eikonal}
\end{equation}
with independent signs. In terms of the radial variable
\cite{Hogervorst:2013sma}
\begin{equation}
    \rho(x)=\frac{x}{\bigl(1+\sqrt{1-x}\bigr)^2},
    \qquad
    \frac{{\rm d}\log\rho(x)}{{\rm d}x}
    =\frac{1}{x\sqrt{1-x}},
    \label{eq:app-radial-variable}
\end{equation}
the four solutions are
$\psi=\pm\tfrac12\log\rho(z)\pm\tfrac12\log\rho(\bar z)$
up to an additive constant.

\vskip 4pt
The signs and the additive constant are fixed by matching to
\eqref{eq:app-pure-power} for $0<z\ll\bar z\ll1$, where
$\rho(x)\sim x/4$. The scalar block behaves as
$(z\bar z)^{\Delta/2}$, selecting two positive signs and an
additive constant $\log 4$ \cite{Hogervorst:2013sma,Kos:2013tga}.
For the light-transform block, the behaviour
$z^{\Delta/2}\bar z^{1-\Delta/2}$ selects the positive sign
for $z$ and the negative sign for $\bar z$, and the factors
of $4$ cancel in the ratio of radial variables.
Keeping only the leading exponential dependence on $\Delta$,
we obtain
\begin{equation}
    g_{\Delta,0}
    \simeq
    4^\Delta\bigl[\rho(z)\rho(\bar z)\bigr]^{\Delta/2},
    \qquad
    g_{1,1-\Delta}
    \simeq
    \left[\frac{\rho(z)}{\rho(\bar z)}\right]^{\Delta/2}.
    \label{eq:app-large-Delta}
\end{equation}
For $0<z<\bar z<1$ we have $0<\rho(z)<\rho(\bar z)<1$.
The exponential factors in $4^{-\Delta}g_{\Delta,0}$ and
$g_{1,1-\Delta}$ therefore both decay as
$\mathrm{Re}\,\Delta\to+\infty$. Replacing $\Delta$ by
$d-\Delta$ gives the corresponding decay for the shadow
solutions as $\mathrm{Re}\,\Delta\to-\infty$.

\subsection{Split representation}
 The conformal partial wave admits a representation as a boundary
integral of two three-point structures. For scalar exchanges this reads
\begin{equation}
    \mathcal F_{\nu,0}^{(0,0)}(Q_i)
    =
    \int_{S^d}{\rm d}\Omega_d(\mathbf n)\,
    \big\langle\!\big\langle
        \mathcal O_1(Q_1)\mathcal O_2(Q_2)
        \mathcal O_{\Delta_+}(Q)
    \big\rangle\!\big\rangle
    \big\langle\!\big\langle
        \mathcal O_{\Delta_-}(Q)
        \mathcal O_3(Q_3)\mathcal O_4(Q_4)
    \big\rangle\!\big\rangle ,
    \label{eq:app-cpw-shadow-integral}
\end{equation}
where $Q=(1,\mathbf n)$ and the double brackets denote the scalar
three-point structure with unit coefficient,
\begin{equation}
    \big\langle\!\big\langle
        \mathcal O_1(Q_1)\mathcal O_2(Q_2)\mathcal O_3(Q_3)
    \big\rangle\!\big\rangle
    =
    \frac{1}{
        Q_{12}^{(\Delta_1+\Delta_2-\Delta_3)/2}
        Q_{23}^{(\Delta_2+\Delta_3-\Delta_1)/2}
        Q_{31}^{(\Delta_3+\Delta_1-\Delta_2)/2}
    } .
    \label{eq:app-scalar-three-point-structure}
\end{equation}
 
Conformal partial waves naturally arise from the exchange of harmonic functions \eqref{eq:ex-main-omega-normalization} in EAdS. These admit the split/plane wave representation \cite{Bros:1995js,Penedones:2010ue}:
\begin{equation}
    \Omega_{\nu,0}(Z\cdot W)
    =
    \frac{\Gamma(\Delta_+)\Gamma(\Delta_-)}
         {4\pi^{d+1}\Gamma(i\nu)\Gamma(-i\nu)}
    \int_{S^d}{\rm d}\Omega_d(\mathbf n)\,
    K_{\Delta_+}(Z,Q)\,K_{\Delta_-}(W,Q),
    \qquad Q=(1,\mathbf n),
    \label{eq:app-harmonic-split}
\end{equation}
in terms of the EAdS kernel \eqref{eq:eadskernel}. To relate \eqref{eq:app-harmonic-split} to the conformal partial
wave in the $12|34$ channel, attach legs $1,2$ at $Z$ and legs
$3,4$ at $W$. Each bulk integral is then a scalar three-point
contact integral of the form
\begin{equation}
    \int_{H_{d+1}}{\rm d}Z\,
    \prod_{i=1}^{3}K_{\Delta_i}(Z,Q_i)
    =
    b(\Delta_1,\Delta_2,\Delta_3)\,
    \big\langle\!\big\langle
        \mathcal O_1(Q_1)\mathcal O_2(Q_2)\mathcal O_3(Q_3)
    \big\rangle\!\big\rangle,
    \label{eq:app-three-point-contact}
\end{equation}
where, from \eqref{eq:three-point-contact-coefficient},
\begin{multline}
    b(\Delta_1,\Delta_2,\Delta_3)
    =
    \frac{
        \pi^{d/2}
        \Gamma\!\left(\tfrac{\Delta_1+\Delta_2+\Delta_3-d}{2}\right)
    }{
        2\,\Gamma(\Delta_1)\Gamma(\Delta_2)\Gamma(\Delta_3)
    }
    \\
    {}\times
    \Gamma\!\left(\tfrac{\Delta_1+\Delta_2-\Delta_3}{2}\right)
    \Gamma\!\left(\tfrac{\Delta_2+\Delta_3-\Delta_1}{2}\right)
    \Gamma\!\left(\tfrac{\Delta_3+\Delta_1-\Delta_2}{2}\right).
    \label{eq:app-three-point-contact-coefficient}
\end{multline}

Integrating the two three-point structures over their common
boundary point $Q$ gives the partial wave
\eqref{eq:app-cpw-shadow-integral}. We thus obtain
\begin{multline}
    \int_{H_{d+1}}{\rm d}Z\int_{H_{d+1}}{\rm d}W\,
    K_{\Delta_1}(Z,Q_1)K_{\Delta_2}(Z,Q_2)\,
    \Omega_{\nu,0}(Z\cdot W)
    \\
    {}\times K_{\Delta_3}(W,Q_3)K_{\Delta_4}(W,Q_4)
    =
    \mathcal N_\nu\,\mathcal F_{\nu,0}^{(0,0)}(Q_i),
    \label{eq:app-harmonic-partial-wave}
\end{multline}
with
\begin{equation}
    \mathcal N_\nu
    =
    \frac{\Gamma(\Delta_+)\Gamma(\Delta_-)}
         {4\pi^{d+1}\Gamma(i\nu)\Gamma(-i\nu)}
    \,b(\Delta_1,\Delta_2,\Delta_+)\,
      b(\Delta_-,\Delta_3,\Delta_4).
    \label{eq:app-harmonic-normalisation}
\end{equation}
Writing the harmonic function in
\eqref{eq:app-harmonic-partial-wave} as the difference \eqref{eq:ex-main-harmonic-split} of the
two AdS bulk-to-bulk propagators gives the corresponding
relation between Euclidean exchanges,
\begin{equation}
    \frac{i\nu}{2\pi}
    \left[
       \mathcal E_{\Delta_+}^{(0,0)}(Q_{ij})
       -
       \mathcal E_{\Delta_-}^{(0,0)}(Q_{ij})
    \right]
    =
    \mathcal N_\nu\,\mathcal F_{\nu,0}^{(0,0)}(Q_i).
    \label{eq:app-exchange-partial-wave}
\end{equation}

\vskip 4pt

\paragraph{Mellin representation.} In appendix \ref{app:ex-discontinuity-evaluation} it will be useful to employ the Mellin representation of the scalar conformal partial
wave, which follows directly from the shadow representation
\eqref{eq:app-cpw-shadow-integral}. The dependence on the
integration point $Q$ is through the four factors
$(-2Q_i\cdot Q)^{-\delta_i}$, with
\begin{equation}
\begin{aligned}
    \delta_1&=\frac{\Delta_++\Delta_{12}}{2},
    &\qquad
    \delta_2&=\frac{\Delta_+-\Delta_{12}}{2},
    \\[3pt]
    \delta_3&=\frac{\Delta_-+\Delta_{34}}{2},
    &
    \delta_4&=\frac{\Delta_--\Delta_{34}}{2}.
\end{aligned}
    \label{eq:app-cpw-exponents}
\end{equation}
Since $\sum_i\delta_i=d$, we can apply Symanzik's star
formula to the integral over $Q$. Absorbing the remaining
powers of $Q_{12}$ and $Q_{34}$ into the Mellin variables,
we obtain
\begin{multline}
    \mathcal F_{\nu,0}^{(0,0)}(Q_i)
    =
    \frac{\pi^{d/2}}{\prod_i\Gamma(\delta_i)}
    \int[{\rm d}\gamma]\,
    \prod_{i<j}
    \left[\Gamma(\gamma_{ij})Q_{ij}^{-\gamma_{ij}}\right]
    \\
    {}\times
    \frac{
        \Gamma\!\left(\gamma_{12}
        -\frac{\Delta_1+\Delta_2-\Delta_+}{2}\right)
        \Gamma\!\left(\gamma_{34}
        -\frac{\Delta_3+\Delta_4-\Delta_-}{2}\right)
    }{
        \Gamma(\gamma_{12})\Gamma(\gamma_{34})
    },
    \label{eq:app-cpw-mellin}
\end{multline}
where the Mellin variables satisfy
$\sum_{j\ne i}\gamma_{ij}=\Delta_i$ and we take
$[{\rm d}\gamma]={\rm d}\gamma_{12}\,{\rm d}\gamma_{14}/(2\pi i)^2$.

\subsection{An integral identity for EAdS exchanges.}
\label{app:exchproof}

In this appendix we derive the identity \eqref{eq:ex-intro-null-integral}
used in Section~\ref{sec:4pt-exchange} to obtain the conformal
partial wave expansion of the four-point exchange amplitude.
The argument follows \cite[App.~A]{Pacifico:2025emk}.

\vskip 4pt
Recall that the harmonic functions $\Omega_{\mu,0}$ \eqref{eq:app-harmonic-split} are
eigenfunctions of the Laplacian on $H_{d+1}$,
\begin{equation}
    -\nabla_Z^2\,\Omega_{\mu,0}(Z\cdot W)
    =
    \left(\frac{d^2}{4}+\mu^2\right)
    \Omega_{\mu,0}(Z\cdot W).
\end{equation}
The completeness relation
\eqref{eq:hyperboloid-kernel-completeness} therefore gives
the spectral representation of the EAdS bulk-to-bulk
propagator,
\begin{equation}
    G_\Delta^{\mathrm{AdS}}(Z\cdot W)
    =
    \int_{-\infty}^{\infty}{\rm d}\mu\,
    \frac{\Omega_{\mu,0}(Z\cdot W)}
         {\mu^2+(\Delta-\frac d2)^2},
    \qquad \operatorname{Re}\Delta>\frac d2 .
    \label{eq:app-eads-propagator-spectral}
\end{equation}
Indeed, acting with $-\nabla_Z^2+\Delta(\Delta-d)$ on
both sides reproduces the delta function on $H_{d+1}$.
Attaching the four external legs and using
\eqref{eq:app-harmonic-partial-wave} gives the corresponding
spectral representation of the Euclidean exchange,
\begin{equation}
    \mathcal E_\Delta(Q_{ij})
    =
    \int_{-\infty}^{\infty}{\rm d}\mu\,
    \frac{\mathcal N_\mu\,\mathcal F_{\mu,0}^{(0,0)}(Q_i)}
         {\mu^2+(\Delta-\frac d2)^2}.
    \label{eq:app-eads-exchange-spectral}
\end{equation}

\vskip 4pt
To prove \eqref{eq:ex-intro-null-integral}, we first change
variables $\nu\to-\nu$ in the second term. Since the internal
weight \eqref{eq:ex-main-internal-weight} is even in $\nu$,
the two terms give equal contributions. It therefore
suffices to show that
\begin{equation}
    \int_{-\infty}^{\infty}\frac{{\rm d}\nu}{2\pi}\,
    \frac{i\nu}{2\pi}\,
    w_{\nu,M}(s,\bar s)\,p_\nu\,
    \mathcal E_{\frac d2+i\nu}(Q_{ij})
    =0 .
    \label{eq:app-exchange-null-integral}
\end{equation}
We initially take
\begin{equation}
    \operatorname{Re}s>0,
    \qquad
    \operatorname{Re}\bar s>0,
    \qquad
    \operatorname{Re}(s+\bar s)<1 .
\end{equation}
Using the reflection formula, the two sine factors in
$p_\nu$ combine with the Gamma functions in the internal
weight to give
\begin{equation}
    w_{\nu,M}(s,\bar s)\,p_\nu
    =
    \frac{\pi^2}{2}
    \left(\frac M2\right)^{-2(s+\bar s)}
    \frac{\Gamma\left(s+\frac{i\nu}{2}\right)}
         {\Gamma\left(1-s+\frac{i\nu}{2}\right)}
    \frac{\Gamma\left(\bar s+\frac{i\nu}{2}\right)}
         {\Gamma\left(1-\bar s+\frac{i\nu}{2}\right)} .
    \label{eq:app-exchange-reflected-weight}
\end{equation}
The remaining poles,
\begin{equation}
    \nu=2i(s+n),
    \qquad
    \nu=2i(\bar s+n),
    \qquad n=0,1,\ldots ,
\end{equation}
all lie in the upper half of the complex $\nu$-plane.

\vskip 4pt
The Euclidean exchange $\mathcal E_{\frac d2+i\nu}$ is
likewise analytic in the lower half-plane, as follows from
\eqref{eq:app-eads-exchange-spectral}. Approaching the
principal series from $\operatorname{Re}\Delta>d/2$ gives
\begin{equation}
    \mathcal E_{\frac d2+i\nu}(Q_{ij})
    =
    \lim_{\epsilon\to0^+}
    \int_{-\infty}^{\infty}{\rm d}\mu\,
    \frac{\mathcal N_\mu\,
          \mathcal F_{\mu,0}^{(0,0)}(Q_i)}
         {\mu^2-(\nu-i\epsilon)^2}.
\end{equation}
Substituting into \eqref{eq:app-exchange-null-integral}
and performing the $\nu$ integral first, we obtain
\begin{equation}
    \int_{-\infty}^{\infty}\frac{{\rm d}\nu}{2\pi}\,
    \frac{i\nu\,w_{\nu,M}(s,\bar s)\,p_\nu}
         {\mu^2-(\nu-i\epsilon)^2}
    =0,
    \qquad \epsilon>0 .
    \label{eq:app-exchange-contour-closure}
\end{equation}
Indeed, both poles $\nu=\pm\mu+i\epsilon$ lie above the
integration contour, and Stirling's formula applied to
\eqref{eq:app-exchange-reflected-weight} gives the
large-$|\nu|$ behaviour
\begin{equation}
    \frac{i\nu\,w_{\nu,M}(s,\bar s)\,p_\nu}
         {\mu^2-(\nu-i\epsilon)^2}
    =
    O\!\left(
        |\nu|^{2\operatorname{Re}(s+\bar s)-3}
    \right)
\end{equation}
in the lower half-plane. The integral therefore vanishes
upon closing the contour below.\footnote{%
For separated Euclidean points and external dimensions on
the principal series, the interchange of the two spectral
integrals is justified at finite $\epsilon$. The partial
wave is bounded for real $\mu$ by its shadow representation
\eqref{eq:app-cpw-shadow-integral}, while
$\mathcal N_\mu$ decays exponentially at large $|\mu|$,
as follows from \eqref{eq:app-harmonic-normalisation}.}
Taking $\epsilon\to0^+$ proves
\eqref{eq:app-exchange-null-integral} and hence
\eqref{eq:ex-intro-null-integral}.

\vskip 4pt
The identity on the other sheets follows by analytic
continuation of \eqref{eq:ex-intro-null-integral} in the
external invariants $Q_{ij}$, along the paths specified
in \eqref{eq:app-continuation-paths}.

\subsection{Monodromy of partial waves}
\label{app:partial-wave-monodromy}

In the conformal partial wave expansions of the four-point
contact and exchange amplitudes, we encounter three types of
analytic continuation. These correspond to a winding of $U$
at fixed $V$, a winding of $V$ at fixed $U$, and a simultaneous
winding of both cross-ratios at fixed $U/V$. In this section
we derive the identities that allow us to combine opposite
windings of a scalar conformal partial wave. We then study the
monodromy of the individual conformal blocks and the appearance
of the light-transform block.

\vskip 4pt
Throughout, we hold the external prefactor
\eqref{eq:D-function-prefactor} fixed and analytically continue
the reduced partial wave $f_{\nu,0}^{12,34}$ along the paths
\begin{equation}
    U(t)=e^{-2\pi i n_U t}U,
    \qquad
    V(t)=e^{-2\pi i n_V t}V,
    \qquad 0\leq t\leq1 .
    \label{eq:app-continuation-paths}
\end{equation}
In the notation of Section~\ref{sec:4pt-contact}, we thus have
\begin{equation}
    \mathcal F_{\nu,0}^{(n_U,n_V)}(Q_i)
    =
    \mathcal P_{12|34}(Q_i)\,
    f_{\nu,0}^{12,34}\!
    \left(e^{-2\pi i n_U}U,e^{-2\pi i n_V}V\right),
    \label{eq:app-continued-partial-wave}
\end{equation}
and similarly for the individual conformal blocks.

\vskip 4pt
In terms of the variables $z$ and $\bar z$ introduced in
\eqref{eq:app-complex-cross-ratios}, the branch points at
$U=0$ and $V=0$ correspond to either variable approaching
$0$ and $1$, respectively. Since $z+\bar z=1+U-V$ and
$z\bar z=U$, these variables are the two roots of the
quadratic equation
\begin{equation}
    x^2-(1+U-V)\,x+U=0 .
    \label{eq:app-roots-equation}
\end{equation}
Its discriminant is $(1+U-V)^2-4U=(z-\bar z)^2$. Of particular
importance in the following is the locus at which the two roots
coincide,
\begin{equation}
    (z-\bar z)^2=(1+U-V)^2-4U=0.
    \label{eq:app-coincident-roots}
\end{equation}
The Euclidean scalar block is regular there, whereas the
light-transform block generated by a winding of $V$ is
generically multivalued around this locus.

\subsubsection*{Monodromy identities for conformal partial waves}

For each of the three continuations, a particular linear
combination of the two opposite windings is proportional to
the Euclidean partial wave. For a winding of $U$ at fixed $V$
we have
\begin{equation}
    e^{i\pi d/2}\mathcal F_{\nu,0}^{(1,0)}
    +e^{-i\pi d/2}\mathcal F_{\nu,0}^{(-1,0)}
    =
    2\cosh(\pi\nu)\,\mathcal F_{\nu,0}^{(0,0)},
    \label{eq:partial-wave-U-monodromy}
\end{equation}
For $V$ winding alone and for $U,V$ winding together at fixed $U/V$ we find, respectively,
\begin{subequations}\label{eq:partial-wave-V-monodromy}
\begin{align}
    \sum_{\pm}
    e^{\pm i\pi(\Delta_{12}-\Delta_{34})/2}
    \mathcal F_{\nu,0}^{(0,\pm 1)}
    &=
    2\cos\!\left[\tfrac{\pi}{2}(\Delta_{12}-\Delta_{34})\right]
    \mathcal F_{\nu,0}^{(0,0)},
    \label{eq:partial-wave-V-only-monodromy}\\[3pt]
    \sum_{\pm}
    e^{\pm i\pi(\Delta_{12}-\Delta_{34})/2}
    \mathcal F_{\nu,0}^{(\pm 1,\pm 1)}
    &=
    2\cos\!\left[\tfrac{\pi}{2}(\Delta_{12}+\Delta_{34})\right]
    \mathcal F_{\nu,0}^{(0,0)} .
    \label{eq:partial-wave-UV-monodromy}
\end{align}
\end{subequations}

\noindent\paragraph{Winding of $U$.}
At fixed $V$, the $12|34$ OPE of a scalar block of dimension
$\Delta$ involves powers $U^{\Delta/2+n}$ with $n=0,1,\ldots$.
A winding of $U$ therefore gives 
\begin{equation}
    g_{\Delta,0}(e^{\mp 2\pi i}U,V)
    =
    e^{\mp i\pi\Delta}\,g_{\Delta,0}(U,V).
    \label{eq:app-U-scalar-block}
\end{equation}
The two blocks in \eqref{eq:app-block-shadow} acquire different
phases under a single winding. Weighting the two orientations
by $e^{\pm \frac{i\pi d}{2}}$ gives the same factor for both,
\begin{equation}
    \sum_{\pm}
    e^{\pm i\pi d/2}e^{\mp i\pi\Delta}
    =
    2\cos\!\left[\pi\left(\Delta-\tfrac d2\right)\right]
    =2\cosh(\pi\nu),
    \qquad \Delta=\Delta_\pm .
    \label{eq:app-U-phase-sum}
\end{equation}
Substituting in \eqref{eq:app-block-shadow} gives
\eqref{eq:partial-wave-U-monodromy}.

\vskip 4pt
\paragraph{Winding of $V$.}
Since interchanging legs $1$ and $3$ exchanges the two
cross-ratios, a winding of $V$ at fixed $U$ corresponds to
a winding of the first cross-ratio in the $32|14$ channel.
We can therefore make use of the result
\eqref{eq:partial-wave-U-monodromy} by exploiting the
following identity relating scalar partial waves in the
two channels,
\begin{equation}
    f_{\nu,0}^{12,34}(U,V)
    =
    U^{\Delta_+/2}V^{-\beta/2}\,
    f_{i(\frac d2-\beta),0}^{32,14}(V,U),
    \label{eq:app-V-reordered-wave}
\end{equation}
where the partial wave on the right-hand side has external
dimensions $\delta_i$ given in \eqref{eq:app-cpw-exponents}
and exchanged dimension
\begin{equation}
    \beta=\delta_2+\delta_3
    =\frac{d-\Delta_{12}+\Delta_{34}}2 .
    \label{eq:app-V-shadow-dimensions}
\end{equation}
The identity \eqref{eq:app-V-reordered-wave} follows directly
from the shadow representation
\eqref{eq:app-cpw-shadow-integral}.\footnote{%
The reduced partial wave depends on the external dimensions
only through their differences, which are unchanged upon
replacing $\Delta_i$ by $\delta_i$. With this choice, the
shadow integrals in both channels reduce to
\begin{equation*}
    \int_{S^d}{\rm d}\Omega_d(\mathbf n)\,
    \prod_{i=1}^4\frac{1}{(-2Q_i\cdot Q)^{\delta_i}},
\end{equation*}
since $\delta_1+\delta_2=\Delta_+$,
$\delta_3+\delta_4=\Delta_-$,
$\delta_2+\delta_3=\beta$ and
$\delta_1+\delta_4=d-\beta$. The factor
$U^{\Delta_+/2}V^{-\beta/2}$ is the ratio of the external
prefactors \eqref{eq:D-function-prefactor} in the two
channels.}

\vskip 4pt
A winding of $V$ now acts on the first cross-ratio of the
$32|14$ partial wave. The prefactor $V^{-\beta/2}$ in
\eqref{eq:app-V-reordered-wave} contributes a phase which
combines with the weights in
\eqref{eq:partial-wave-V-only-monodromy} to give
\begin{equation}
    e^{\pm i\pi (\Delta_{12}-\Delta_{34})/2}
    e^{\pm i\pi \beta}
    =e^{\pm i\pi d/2}.
    \label{eq:app-V-prefactor-phase}
\end{equation}
These are precisely the weights in
\eqref{eq:partial-wave-U-monodromy}. In the $32|14$ channel the
first cross-ratio is $V$ and the spectral parameter is
$i(\tfrac d2-\beta)$, so that \eqref{eq:partial-wave-U-monodromy}
reads
\begin{equation}
    \sum_{\pm}
    e^{\pm i\pi d/2}
    f_{i(\frac d2-\beta),0}^{32,14}(e^{\mp 2\pi i}V,U)
    =
    2\cos\!\left[\pi\left(\beta-\tfrac d2\right)\right]
    f_{i(\frac d2-\beta),0}^{32,14}(V,U).
    \label{eq:app-V-crossed-channel-identity}
\end{equation}
Using \eqref{eq:app-V-reordered-wave},
\eqref{eq:app-V-prefactor-phase} and this identity, we obtain
\begin{align}
    \sum_{\pm}
    e^{\pm i\pi(\Delta_{12}-\Delta_{34})/2}
    f_{\nu,0}^{12,34}(U,e^{\mp 2\pi i}V)
    &=
    U^{\Delta_+/2}V^{-\beta/2}
    \sum_{\pm}
    e^{\pm i\pi d/2}
    f_{i(\frac d2-\beta),0}^{32,14}(e^{\mp 2\pi i}V,U)
    \notag\\
    &=
    2\cos\!\left[\pi\left(\beta-\tfrac d2\right)\right]
    U^{\Delta_+/2}V^{-\beta/2}
    f_{i(\frac d2-\beta),0}^{32,14}(V,U)
    \notag\\
    &=
    2\cos\!\left[\tfrac{\pi}{2}
        (\Delta_{12}-\Delta_{34})\right]
    f_{\nu,0}^{12,34}(U,V),
    \label{eq:app-V-weighted-sum}
\end{align}
where in the last equality we used
\eqref{eq:app-V-reordered-wave}.
Restoring the external prefactor $\mathcal P_{12|34}$
gives \eqref{eq:partial-wave-V-only-monodromy}.

\vskip 4pt
\paragraph{Simultaneous winding of $U$ and $V$.}
We reduce the simultaneous winding to a winding of the second
cross-ratio alone by interchanging legs $3$ and $4$ within the
same OPE pair. In the $12|43$ ordering we have
\begin{equation}
    U'=\frac{U}{V},\qquad V'=\frac1V,\qquad
    \mathcal P_{12|43}=V^{\Delta_{12}/2}\mathcal P_{12|34}.
    \label{eq:app-joint-cross-ratios}
\end{equation}
The scalar three-point structure at the $34$ vertex of
\eqref{eq:app-cpw-shadow-integral} is invariant under this
interchange of the points and their dimensions. The Euclidean
partial wave is thus unchanged. Along the path
$(\pm 1,\pm 1)$ only $V'$ winds, in the opposite direction
to $V$. Accounting for the phase of $V^{\Delta_{12}/2}$ gives
\begin{equation}
    \mathcal F_{\nu,0}^{12,34;(\pm 1,\pm 1)}(Q_1,Q_2,Q_3,Q_4)
    =
    e^{\mp i\pi\Delta_{12}}\,
    \mathcal F_{\nu,0}^{12,43;(0,\mp 1)}(Q_1,Q_2,Q_4,Q_3).
        \label{eq:app-joint-continuation}
\end{equation}
Here the first superscript labels the ordering of the points, and
in the ordering $12|43$ the dimensions $\Delta_3$ and $\Delta_4$ are
interchanged, so that $\Delta_{34}$ is replaced by $\Delta_{43}$.
The weight in \eqref{eq:partial-wave-UV-monodromy} therefore becomes
\begin{equation}
    e^{\pm i\pi(\Delta_{12}-\Delta_{34})/2}
    e^{\mp i\pi\Delta_{12}}
    =
    e^{\mp i\pi (\Delta_{12}-\Delta_{43})/2}.
    \label{eq:app-joint-phases}
\end{equation}
Applying \eqref{eq:partial-wave-V-only-monodromy} in this
ordering with $\pm\to\mp$ gives
\eqref{eq:partial-wave-UV-monodromy}, since
$\Delta_{12}-\Delta_{43}=\Delta_{12}+\Delta_{34}$.

\subsection{Monodromy of a scalar block.}
\label{app::monodromy}

We now consider the two scalar blocks in
\eqref{eq:app-block-shadow} separately. A winding of $U$ at
fixed $V$ multiplies each block by the phase in
\eqref{eq:app-U-scalar-block}. A winding of $V$ also generates
a second solution of the Casimir equations, the light-transform
block. The two orientations of the winding return to the same
Euclidean cross-ratios, but select different branches of this
second solution.

\vskip 4pt
For $(n_U,n_V)=(\pm 1,0),(0,\pm 1),(\pm 1,\pm 1)$, the monodromy formula reads
\begin{subequations}\label{eq:physical-block-monodromy}
\begin{multline}
    \mathcal G_{\Delta,0}^{12,34;(n_U,n_V)}
    =
    e^{-i\pi n_U\Delta}
    \Bigl\{\mathcal G_{\Delta,0}^{12,34}
    \\
    {}+2i n_V e^{-i\pi n_V(\Delta_{12}-\Delta_{34})/2}
    \Bigl[
        S_\Delta\,\mathcal G_{\Delta,0}^{12,34}
        +B_\Delta\,\mathcal G_{1,1-\Delta}^{12,34;(n_V)}
    \Bigr]\Bigr\},
    \label{eq:ex-alt-rotated-scalar-block}
\end{multline}
where
\begin{equation}
\begin{aligned}
    S_\Delta
    &=
    \frac{\sin[\tfrac{\pi}{2}(\Delta-\Delta_{12})]\,
          \sin[\tfrac{\pi}{2}(\Delta+\Delta_{34})]}
         {\sin(\pi\Delta)},\\[3pt]
    B_\Delta
    &=
    \frac{\pi\,\Gamma(\Delta)\Gamma(\Delta-1)}
         {\displaystyle
          \Gamma\!\left(\tfrac{\Delta\pm\Delta_{12}}2\right)
          \Gamma\!\left(\tfrac{\Delta\pm\Delta_{34}}2\right)} .
\end{aligned}
\label{eq:app-block-monodromy-coefficients}
\end{equation}
\end{subequations}
For $n_V=0$ only the first term in braces is present.
To derive the coefficients we first treat $z$ and $\bar z$
as independent variables and work in the Lorentzian region $0<z<\bar z<1$,
where we can follow the winding of $V$ in the lightcone limit. We then determine which boundary value of the light-transform
block each orientation selects on the Euclidean section
$\bar z=z^*$.

\vskip 4pt
\paragraph{Coefficients of the two blocks.}
In the lightcone limit $U\to0$ at fixed $0<V<1$, the
scalar block and its light transform behave as
$U^{\Delta/2}F(V)$ and $U^{\Delta/2}H(V)$, respectively,
where $F(V)$ and $H(V)$ are the two solutions of the
hypergeometric equation given in
\eqref{eq:app-collinear-scalar} and
\eqref{eq:app-collinear-light}.
To determine the monodromy of $F(V)$ around $V=0$, we
use the hypergeometric connection formula to expand it
about this point. The two exponents at $V=0$ are $0$ and
\begin{equation}
    p=\Delta-a-b=\frac{\Delta_{12}-\Delta_{34}}2 .
\end{equation}
For generic dimensions we have
\begin{multline}
    F(V)
    =
    \frac{\Gamma(\Delta)\Gamma(p)}
         {\Gamma(\Delta-a)\Gamma(\Delta-b)}
    {}_2F_1(a,b;1-p;V)
    \\
    {}+
    \frac{\Gamma(\Delta)\Gamma(-p)}
         {\Gamma(a)\Gamma(b)}
    V^p\,{}_2F_1(\Delta-a,\Delta-b;1+p;V).
    \label{eq:app-collinear-V-expansion}
\end{multline}
Both hypergeometric functions on the right-hand side are
analytic at $V=0$. A winding of $V$ therefore acts only on
the explicit power $V^p$ in the second term, giving
\begin{equation}
    F(e^{\mp 2\pi i}V)-F(V)
    =
    (e^{\mp 2\pi i p}-1)
    \frac{\Gamma(\Delta)\Gamma(-p)}{\Gamma(a)\Gamma(b)}
 V^p\,{}_2F_1(\Delta-a,\Delta-b;1+p;V).
    \label{eq:app-collinear-winding}
\end{equation}
Expressing this term in the basis of solutions at $V=1$ gives
\begin{multline}
    V^p\,{}_2F_1(\Delta-a,\Delta-b;1+p;V)
    =
    \Gamma(1+p)\Biggl[
    \frac{\Gamma(1-\Delta)}{\Gamma(1-a)\Gamma(1-b)}F(V)
    \\
    {}+\frac{\Gamma(\Delta-1)}
         {\Gamma(\Delta-a)\Gamma(\Delta-b)}H(V)
    \Biggr].
    \label{eq:app-collinear-connection}
\end{multline}
Substituting in \eqref{eq:app-collinear-winding} and using
the reflection formula, we obtain
\begin{equation}
    F(e^{\mp 2\pi i}V)-F(V)
    =\pm 
    2i e^{\mp i\pi p}
    \bigl[S_\Delta F(V)+B_\Delta H(V)\bigr].
    \label{eq:app-collinear-monodromy}
\end{equation}

\noindent
For generic dimensions, the Casimir equations determine the
full lightcone expansion from its leading term. The coefficients
in \eqref{eq:app-collinear-monodromy} therefore apply to the
full conformal blocks \cite[App.~A.2]{Caron-Huot:2017vep}.
Since both blocks have twist $\Delta$, a further winding of
$U$ gives the common factor $e^{-i\pi n_U\Delta}$ in
\eqref{eq:ex-alt-rotated-scalar-block}.

\vskip 4pt
It is interesting to compare the large-$\Delta$ behaviour
of the two contributions in
\eqref{eq:ex-alt-rotated-scalar-block}.
By Stirling's formula, $B_\Delta\simeq 4^\Delta/8$,
so that from \eqref{eq:app-large-Delta} we have
\begin{equation}
    B_\Delta\,g_{1,1-\Delta}
    \simeq
    4^\Delta
    \left[\frac{\rho(z)}{\rho(\bar z)}\right]^{\Delta/2},
\end{equation}
up to factors independent of $\Delta$. At the level of
the leading exponential behaviour, the winding of $V$
thus replaces $\rho(\bar z)$ by its inverse.

\paragraph{Boundary values on the celestial sphere.}
The monodromy coefficients in \eqref{eq:app-collinear-monodromy}
were obtained in the region $0<z<\bar z<1$. It remains to
determine which boundary value of the light-transform block
each winding selects on the celestial sphere, where $\bar z=z^*$.

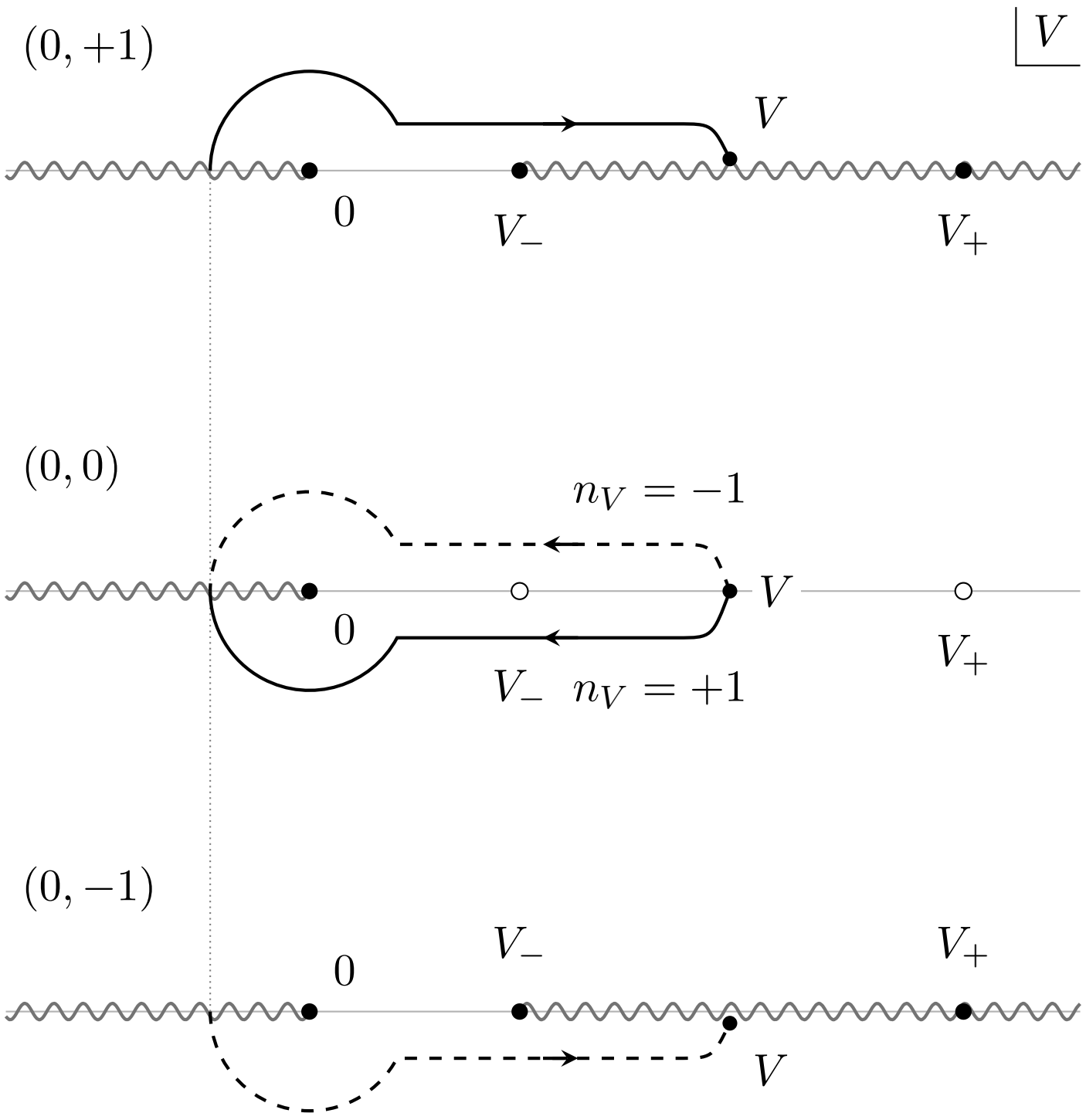
\begin{figure}[!t]
\centering
\begin{tikzpicture}[scale=1.0,>=stealth]
    \foreach \yy in {3.6,0,-3.6}{
    \begin{scope}[shift={(0,\yy)}]
        \draw[gray!60] (-2.6,0)--(6.6,0);
        \draw[black!55,thick,domain=-2.6:0,samples=100,smooth]
            plot (\x,{0.07*sin(1440*\x)});
        \fill (0,0) circle (2pt);
    \end{scope}}
    \draw[densely dotted,gray] (-0.85,-3.6)--(-0.85,3.6);
    \begin{scope}[shift={(0,3.6)}]
        \draw[black!55,thick,domain=1.8:6.6,samples=160,smooth]
            plot (\x,{0.07*sin(1440*(\x-1.8))});
        \fill (1.8,0) circle (2pt);
        \fill (5.6,0) circle (2pt);
        \node at (0.3,-0.35) {$0$};
        \node at (1.8,-0.55) {$V_-$};
        \node at (5.6,-0.55) {$V_+$};
        \draw[thick] (-0.85,0) arc (180:28.07:0.85)
            -- (3.15,0.4) .. controls (3.45,0.4) .. (3.6,0.1);
        \draw[thick,->] (2.0,0.4)--(2.3,0.4);
        \fill (3.6,0.1) circle (1.8pt);
        \node at (3.95,0.5) {$V$};
        \node[anchor=west] at (-2.6,1.05) {$(0,+1)$};
        \draw (6.05,1.4)--(6.05,0.9)--(6.6,0.9);
        \node at (6.35,1.2) {$V$};
    \end{scope}
    \begin{scope}
        \draw[fill=white] (1.8,0) circle (2pt);
        \draw[fill=white] (5.6,0) circle (2pt);
        \node at (0.3,-0.33) {$0$};
        \node at (1.8,-0.85) {$V_-$};
        \node at (5.6,-0.55) {$V_+$};
        \draw[thick] (3.6,0) .. controls (3.45,-0.4) .. (3.15,-0.4)
            -- (0.75,-0.4) arc (-28.07:-180:0.85);
        \draw[thick,dashed] (3.6,0) .. controls (3.45,0.4) .. (3.15,0.4)
            -- (0.75,0.4) arc (28.07:180:0.85);
        \draw[thick,->] (2.3,-0.4)--(2.0,-0.4);
        \draw[thick,->] (2.3,0.4)--(2.0,0.4);
        \fill (3.6,0) circle (1.8pt);
        \node[fill=white,inner sep=1.5pt] at (4.0,0) {$V$};
        \node at (3.0,-0.85) {$n_V=+1$};
        \node at (3.0,0.85) {$n_V=-1$};
        \node[anchor=west] at (-2.6,1.05) {$(0,0)$};
    \end{scope}
    \begin{scope}[shift={(0,-3.6)}]
        \draw[black!55,thick,domain=1.8:6.6,samples=160,smooth]
            plot (\x,{0.07*sin(1440*(\x-1.8))});
        \fill (1.8,0) circle (2pt);
        \fill (5.6,0) circle (2pt);
        \node at (0.3,0.35) {$0$};
        \node at (1.8,0.55) {$V_-$};
        \node at (5.6,0.55) {$V_+$};
        \draw[thick,dashed] (-0.85,0) arc (-180:-28.07:0.85)
            -- (3.15,-0.4) .. controls (3.45,-0.4) .. (3.6,-0.1);
        \draw[thick,->] (2.0,-0.4)--(2.3,-0.4);
        \fill (3.6,-0.1) circle (1.8pt);
        \node at (3.95,-0.5) {$V$};
        \node[anchor=west] at (-2.6,1.05) {$(0,-1)$};
    \end{scope}
\end{tikzpicture}
\caption{Winding of $V$ at fixed $0<U<1$. Both contours
start at $V$ on the Euclidean sheet (middle panel), where
$V_\pm$ are regular (open circles). Crossing the cut
$(-\infty,0]$ generates the light-transform block and hence
the additional cut $[V_-,+\infty)$. The clockwise contour
($n_V=+1$, solid) returns to its upper edge (top panel)
and the anticlockwise contour ($n_V=-1$, dashed) to
its lower edge (bottom panel).}
\label{fig:V-winding-contour}
\end{figure}

\vskip 4pt
Consider first a winding of $V$ at fixed $U$. We initially
take $0<U<1$ so that the region $0<z<\bar z<1$, in which
\eqref{eq:app-collinear-monodromy} was derived, can be
reached by varying $V$ alone. The discriminant
\eqref{eq:app-coincident-roots} factorises as
\begin{equation}
    (z-\bar z)^2=(V-V_-)(V-V_+),
    \qquad V_\pm=(1\pm\sqrt U)^2 .
    \label{eq:app-discriminant-V}
\end{equation}
For real $V$ the roots of \eqref{eq:app-roots-equation} are
real when the right-hand side is positive and complex conjugates
when it is negative. For $0<V<V_-$ they are real. Their sum
$1+U-V$ and their product $U$ are positive, and the same holds for
the sum $1-U+V$ and the product $V$ of $1-z$ and $1-\bar z$, so
that they can be ordered as $0<z<\bar z<1$. Since $1-\sqrt U>0$,
this is the region $\sqrt U+\sqrt V<1$. The open Euclidean section
is instead $V_-<V<V_+$, where $\sqrt U+\sqrt V>1$.

\vskip 4pt
The continuation is summarised in
Figure~\ref{fig:V-winding-contour}, which shows the three sheets of
the scalar block in the $V$ plane that are involved. Both contours
start on the Euclidean sheet $(0,0)$, in the middle panel, where the
block is regular at $V_\pm$ and its only cut is $(-\infty,0]$. A circular winding starting on the Euclidean section therefore
encloses both $V=0$ and $V_-$. As shown in the middle panel, we deform the contour to a small circle about the origin based at a
point in $0<V<V_-$. The paths to and from this point pass on
opposite sides of $V_-$. The clockwise contour, drawn as a
solid line, reaches the circle from below $V_-$, and the
anticlockwise one, drawn as a dashed line, from above.

\vskip 4pt
A circuit about $V_-$ interchanges $z$ and $\bar z$.
The Euclidean scalar block is regular at $z=\bar z$ and
symmetric under this interchange, so either path to
$0<V<V_-$ gives the same block. On the small circle the
contour crosses the cut $(-\infty,0]$ and continues on the sheet
$(0,n_V)$, shown in the top panel for $n_V=+1$ and in the
bottom panel for $n_V=-1$. The winding about $V=0$
then generates the light-transform block, which is generically
multivalued around $V_-$. On these two sheets the block thus
has a second cut, which we take along $[V_-,+\infty)$, and the open
Euclidean section lies on it. It is therefore the return path that
fixes its boundary value.

\vskip 4pt
For $n_V=+1$ the winding is clockwise and the
contour returns above the cut $[V_-,+\infty)$, ending on its
upper edge in the top panel. For
$n_V=-1$ it returns below, ending on its lower edge in the
bottom panel. With the external prefactor
held fixed, the corresponding boundary values are
\begin{equation}
    \mathcal G_{1,1-\Delta}^{12,34;(n_V)}(U,V)
    =
    \lim_{\eta\to0^+}
    \mathcal G_{1,1-\Delta}^{12,34}(U,V+i n_V\eta),
    \qquad V_-<V<V_+ ,
    \label{eq:app-light-block-boundary-values}
\end{equation}
where the block is continued from $0<V<V_-$ at fixed $U$.
For $0<V<V_-$ we have $\bar z-z>0$. Under the prescription
$V+in_V 0^+$, the factor $V_--V$ acquires the phase
$-\pi n_V$ while $V_+-V$ remains positive. Taking the
square root in \eqref{eq:app-discriminant-V} then gives
\begin{equation}
    \bar z-z
    =-i n_V\sqrt{(V-V_-)(V_+-V)}
    =-i n_V\sqrt{4U-(1+U-V)^2}.
    \label{eq:app-root-assignment}
\end{equation}
Thus $z$ lies in the upper half-plane for $n_V=+1$
and in the lower half-plane for $n_V=-1$.

\vskip 4pt
For a winding of $U$ alone, regularity of the scalar block
at $z=\bar z$ allows us to extend \eqref{eq:app-U-scalar-block}
to the Euclidean section. When $U$ and $V$ wind together, we
write the path \eqref{eq:app-continuation-paths} as
$(\lambda U,\lambda V)$ with $\lambda=e^{-2\pi i n_V t}$.
Along this path
\begin{equation}
    (z-\bar z)^2
    =
    \bigl[1-\lambda(\sqrt U+\sqrt V)^2\bigr]
    \bigl[1-\lambda(\sqrt U-\sqrt V)^2\bigr].
    \label{eq:app-discriminant-lambda}
\end{equation}
Since $|\sqrt U-\sqrt V|<1<\sqrt U+\sqrt V$ on the open
Euclidean section, only the first factor vanishes inside
the unit circle. We can therefore deform the contour as in
Figure~\ref{fig:V-winding-contour}, in the $\lambda$
plane, with $V_-$ replaced by
$(\sqrt U+\sqrt V)^{-2}$. On the return path the first
factor acquires the phase $-\pi n_V$, giving the same
root assignment \eqref{eq:app-root-assignment}. Since both
blocks have twist $\Delta$, the additional winding of $U$
contributes only the common phase $e^{-i\pi n_V \Delta}$.

\vskip 4pt
The boundary value of the light-transform block in
\eqref{eq:ex-alt-rotated-scalar-block} thus depends only
on the orientation $n_V$ of the winding of $V$.
The result extends to the whole open Euclidean section by
analytic continuation of the starting point.

\vskip 4pt
\paragraph{Relation between the two boundary values.}
The partial wave identities \eqref{eq:partial-wave-V-monodromy}
allow us to express both boundary values in terms of blocks
with the same prescription. Set $\Delta=\Delta_+$ and
suppress the external labels $12,34$. For $n_V=\pm1$, the two
cases $n_U=0$ and $n_U=n_V$ of
\eqref{eq:ex-alt-rotated-scalar-block} read
\begin{equation}
\begin{aligned}
    \mathcal G_{\Delta,0}^{(0,n_V)}
    &=
    \mathcal G_{\Delta,0}
    +2i n_V e^{-i\pi n_V(\Delta_{12}-\Delta_{34})/2}
    \Bigl[
        S_\Delta\,\mathcal G_{\Delta,0}
        +B_\Delta\,\mathcal G_{1,1-\Delta}^{(n_V)}
    \Bigr],
    \\[3pt]
    \mathcal G_{\Delta,0}^{(n_V,n_V)}
    &=
    e^{-i\pi n_V\Delta}\,
    \mathcal G_{\Delta,0}^{(0,n_V)} .
\end{aligned}
\label{eq:app-block-two-windings}
\end{equation}
The weights $e^{i\pi n_V(\Delta_{12}-\Delta_{34})/2}$ in
\eqref{eq:partial-wave-V-monodromy} cancel the phase in the first
line, and the weighted sums over the two orientations are
\begin{equation}
\begin{aligned}
    \sum_{n_V=\pm1}
    e^{i\pi n_V(\Delta_{12}-\Delta_{34})/2}\,
    \mathcal G_{\Delta,0}^{(0,n_V)}
    &=
    2\cos\!\left[\tfrac{\pi}{2}(\Delta_{12}-\Delta_{34})\right]
    \mathcal G_{\Delta,0}
    +2iB_\Delta
    \Bigl[
        \mathcal G_{1,1-\Delta}^{(+)}
        -\mathcal G_{1,1-\Delta}^{(-)}
    \Bigr],
    \\[3pt]
    \sum_{n_V=\pm1}
    e^{i\pi n_V(\Delta_{12}-\Delta_{34})/2}\,
    \mathcal G_{\Delta,0}^{(n_V,n_V)}
    &=
    2\cos\!\left[\tfrac{\pi}{2}(\Delta_{12}+\Delta_{34})\right]
    \mathcal G_{\Delta,0}
    +2iB_\Delta
    \Bigl[
        e^{-i\pi\Delta}\mathcal G_{1,1-\Delta}^{(+)}
        -e^{i\pi\Delta}\mathcal G_{1,1-\Delta}^{(-)}
    \Bigr].
\end{aligned}
\label{eq:app-block-weighted-sums}
\end{equation}
For a winding of $V$ alone
the terms proportional to $S_\Delta$ cancel between the two
orientations. For the simultaneous winding of $U$ and $V$,
$n_U=n_V$, we use\footnote{Which follows from the identity
$4\sin(\pi a)\sin(\pi b)=2\cos[\pi(a-b)]-2\cos[\pi(a+b)]$.}
\begin{equation*}
    2\cos\!\left[\pi\Delta-\tfrac{\pi}{2}(\Delta_{12}-\Delta_{34})\right]
    +4\sin(\pi\Delta)S_\Delta
    =2\cos\!\left[\tfrac{\pi}{2}(\Delta_{12}+\Delta_{34})\right].
\end{equation*}
The coefficients of $\mathcal G_{\Delta,0}$ in
\eqref{eq:app-block-weighted-sums} do not depend on $\Delta$, so that
they are the same for the block and for its shadow.
Substituting \eqref{eq:app-block-weighted-sums} into
\eqref{eq:app-block-shadow}, we find that the scalar terms
alone reproduce the right-hand sides of
\eqref{eq:partial-wave-V-monodromy}.
The light-transform terms must therefore cancel between the
block and its shadow in each identity. Writing $r=0$ for the
first and $r=1$ for the second gives
\begin{multline}
    \kappa_{d-\Delta}^{34}B_\Delta
    \Bigl[
        e^{-i\pi n_V r\Delta}
        \mathcal G_{1,1-\Delta}^{(n_V)}
        -e^{i\pi n_V r\Delta}
        \mathcal G_{1,1-\Delta}^{(-n_V)}
    \Bigr]
    \\
    {}+\kappa_\Delta^{12}B_{d-\Delta}
    \Bigl[
        e^{-i\pi n_V r(d-\Delta)}
        \mathcal G_{1,1-d+\Delta}^{(n_V)}
        -e^{i\pi n_V r(d-\Delta)}
        \mathcal G_{1,1-d+\Delta}^{(-n_V)}
    \Bigr]=0 .
    \label{eq:app-light-block-pair}
\end{multline}
The two signs of $n_V$ give the same pair of equations.
Subtracting $e^{i\pi n_V(d-\Delta)}$ times the $r=0$
equation from the $r=1$ equation eliminates
$\mathcal G_{1,1-d+\Delta}^{(-n_V)}$ and gives
\begin{multline}
    \kappa_{d-\Delta}^{34}B_\Delta
    \Bigl[
        \bigl(e^{-i\pi n_V\Delta}-e^{i\pi n_V(d-\Delta)}\bigr)
        \mathcal G_{1,1-\Delta}^{(n_V)}
        -\bigl(e^{i\pi n_V\Delta}-e^{i\pi n_V(d-\Delta)}\bigr)
        \mathcal G_{1,1-\Delta}^{(-n_V)}
    \Bigr]
    \\
    =
    2i n_V\sin[\pi(d-\Delta)]\,
    \kappa_\Delta^{12}B_{d-\Delta}\,
    \mathcal G_{1,1-d+\Delta}^{(n_V)} .
    \label{eq:app-light-block-eliminated}
\end{multline}
The two combinations of phases are
\begin{equation}
\begin{aligned}
    e^{-i\pi n_V\Delta}-e^{i\pi n_V(d-\Delta)}
    &=
    -2i n_V\,e^{i\pi n_V(d/2-\Delta)}
    \sin\!\left(\tfrac{\pi d}{2}\right),
    \\[3pt]
    e^{i\pi n_V\Delta}-e^{i\pi n_V(d-\Delta)}
    &=
    2i n_V\,e^{i\pi n_V d/2}
    \sin\!\left[\pi\left(\Delta-\tfrac d2\right)\right],
\end{aligned}
\label{eq:app-light-block-phases}
\end{equation}
and from \eqref{eq:app-scalar-shadow-coefficient} and
\eqref{eq:app-block-monodromy-coefficients} the ratio of the
coefficients is
\begin{equation}
    \frac{\kappa_\Delta^{12}B_{d-\Delta}}
         {\kappa_{d-\Delta}^{34}B_\Delta}
    =
    \frac{\Gamma(d-\Delta-1)\Gamma(\Delta-\tfrac d2)}
         {\Gamma(\Delta-1)\Gamma(\tfrac d2-\Delta)} ,
    \label{eq:app-kappa-B-ratio}
\end{equation}
since the Gamma functions that depend on $\Delta_{12}$ and
$\Delta_{34}$ cancel. Solving
\eqref{eq:app-light-block-eliminated} for
$\mathcal G_{1,1-\Delta}^{(-n_V)}$ we obtain
\begin{multline}
    \mathcal G_{1,1-\Delta}^{(-n_V)}
    =
    -\frac{1}{\sin[\pi(\Delta-\tfrac d2)]}
    \Biggl[
    e^{-i\pi n_V\Delta}\sin\!\left(\tfrac{\pi d}{2}\right)
    \mathcal G_{1,1-\Delta}^{(n_V)}
    \\
    {}+
    e^{-i\pi n_V d/2}\sin[\pi(d-\Delta)]
    \frac{\Gamma(d-\Delta-1)\Gamma(\Delta-\tfrac d2)}
         {\Gamma(\Delta-1)\Gamma(\tfrac d2-\Delta)}
    \mathcal G_{1,1-d+\Delta}^{(n_V)}
    \Biggr].
    \label{eq:light-block-connection}
\end{multline}
This is the root interchange formula
\cite[Eq.~(A.23)]{Caron-Huot:2017vep} in our conventions, since
by \eqref{eq:app-root-assignment} the two boundary values differ by
the interchange of $z$ and $\bar z$.
For even $d$ and generic $\Delta$ only the second term survives.
At exceptional dimensions the formulae are understood by
continuation of the full combinations wherever they are regular.

\section{Analytic continuation of the four-point exchange}
\label{app:exchange-continuation}

In Section~\ref{subsec::repeadsexch}, the angular part \eqref{eq:ex-intro-angular-sum} of the four-point
exchange was given as a sum of EAdS exchanges on different
sheets. The contribution with two timelike vertices was obtained in
\eqref{eq:ex-main-timelike-exchange}. Here we evaluate the
contributions with one or both vertices on a de Sitter slice
and combine them with the timelike result to obtain
Table~\ref{tab:ex-intro-exchange-continuations}.

\vskip 4pt
We first identify the terms arising from integration over the
de Sitter vertices. To determine their continuation, we derive
a representation of the Euclidean exchange as a one-dimensional
integral of the four-point contact function $\mathcal D_4$.
Applying the same derivation to the de Sitter terms gives the
corresponding integrals with their prescribed contours. We then
deform these contours, evaluate the additional contribution when
a contour is pinched, and combine the results to obtain
Table~\ref{tab:ex-intro-exchange-continuations}.

\subsection{Vertices in the spacelike region}

We consider the contributions with one or both vertices on the
de Sitter slice $\mathcal D$. For a given pair of regions
$\mathcal R_X,\mathcal R_Y$, the angular integral
\eqref{eq:ex-main-angular-harmonic} reads
\begin{equation*}
\begin{aligned}
    \mathcal H_{\nu;\mathcal R_X\mathcal R_Y}
    ^{\boldsymbol\sigma}(Q_i)
    &=
    \int_{\mathcal R_X}{\rm d}\widehat X
    \int_{\mathcal R_Y}{\rm d}\widehat Y\,
    \Omega_{\nu,0}(\chi_F)
    \prod_{i=1}^{2}
    K_{\Delta_i,\sigma_i}^{\mathcal R_X}(\widehat X;Q_i)
    \prod_{j=3}^{4}
    K_{\Delta_j,\sigma_j}^{\mathcal R_Y}(\widehat Y;Q_j),
    \\
    \chi_F
    &=
    \frac{\widehat X\cdot\widehat Y-i0^+}
         {\sqrt{\widehat X^2+i0^+}\sqrt{\widehat Y^2+i0^+}} .
\end{aligned}
\end{equation*}

Introducing a Schwinger parameter for each external leg, we write
the angular kernels on the timelike and spacelike slices as
\begin{equation}
\begin{aligned}
    K_{\Delta,\sigma}^{\mathcal A_a}(\widehat X;Q)
    &=
    \frac{1}{\Gamma(\Delta)}
    \int_0^\infty\frac{{\rm d}t}{t}\,
    t^\Delta e^{2atQ\cdot\widehat X},
    \\[3pt]
    K_{\Delta,\sigma}^{\mathcal D}(\widehat X;Q)
    &=
    \lim_{\epsilon\to0^+}
    \frac{1}{\Gamma(\Delta)}
    \int_0^\infty\frac{{\rm d}t}{t}\,
    t^\Delta e^{-2i\sigma tQ\cdot\widehat X-\epsilon t}.
\end{aligned}
\label{eq:ex-angular-kernels-schwinger}
\end{equation}
On $\mathcal A_a$, the exponential decays since $a\widehat X$ is
future-directed. On $\mathcal D$, the regulator fixes the boundary
value of the oscillatory integral.

\vskip 4pt
For the internal line, we use the representation of the harmonic
function \eqref{eq:ex-main-omega-normalization} as a difference of EAdS propagators,
\begin{equation*}
    \Omega_{\nu,0}(\chi_F)
    =
    \frac{i\nu}{2\pi}
    \left[
        G_{\Delta_+}^{\mathrm{AdS}}(\chi_F)
        -
        G_{\Delta_-}^{\mathrm{AdS}}(\chi_F)
    \right],
    \qquad \Delta_\pm=\frac d2\pm i\nu .
\end{equation*}
It therefore suffices to treat a propagator of dimension $\Delta$.
To combine the propagator with the external Schwinger factors,
we write its dependence on $\chi$ as an exponential. Expanding
the hypergeometric function and using the duplication formula,
we can write each power of $-\chi$ as a Laplace integral,
\begin{equation*}
    \Gamma(\Delta+2n)(-\chi)^{-\Delta-2n}
    =
    \int_0^\infty\frac{{\rm d}\lambda}{\lambda}\,
    \lambda^{\Delta+2n}e^{\lambda\chi},
    \qquad \operatorname{Re}\Delta>0 .
\end{equation*}
The series under the integral then sums to a modified Bessel
function, giving
\begin{equation}
    G_\Delta^{\mathrm{AdS}}(\chi)
    =
    \frac{1}{2^{d/2+1}\pi^{d/2}}
    \int_0^\infty\frac{{\rm d}\lambda}{\lambda}\,
    \lambda^{d/2}I_{\Delta-d/2}(\lambda)e^{\lambda\chi},
    \qquad \chi<-1 .
    \label{eq:ex-main-propagator-schwinger}
\end{equation}
We continue this representation to the prescribed argument $\chi_F$
for each pair of regions.

\paragraph{Two spacelike vertices $\mathcal D\mathcal D$.}
When both vertices lie on the de Sitter slice, the Feynman
prescription gives $\chi_F=\widehat X\cdot\widehat Y-i0^+$.
To obtain this boundary value, we rotate the contour in
\eqref{eq:ex-main-propagator-schwinger} to $\lambda=-i\ell$,
with $\ell>0$. This gives\footnote{The oscillatory integral includes a damping
factor $e^{-\epsilon\ell}$, with $\epsilon\to0^+$.
The phase follows from
$
 (-i\ell)^{d/2}I_{{\Delta}-d/2}(-i\ell)
 =
 e^{-i\pi{\Delta}/2}\ell^{d/2}J_{{\Delta}-d/2}(\ell).$}
\begin{equation}
 G_{\Delta}^{\mathrm{AdS}}(\chi-i0^+)
 =
 \frac{e^{-i\pi{\Delta}/2}}{2^{d/2+1}\pi^{d/2}}
 \int_0^\infty\frac{{\rm d}\ell}{\ell}\,
 \ell^{d/2}J_{{\Delta}-d/2}(\ell)e^{-i\ell\chi},
 \qquad \chi\in\mathbb R.
 \label{eq:ex-main-propagator-fourier}
\end{equation}

\vskip 4pt
We refer to the vertices at $\widehat X$ and $\widehat Y$,
attached to legs $1,2$ and $3,4$, as the left and right
vertices, respectively. Writing
\begin{equation}
 P_L=\sigma_1t_1Q_1+\sigma_2t_2Q_2,
 \qquad
 P_R=\sigma_3t_3Q_3+\sigma_4t_4Q_4,
 \label{eq:ex-main-dS-sources}
\end{equation}
the external kernels and internal propagator contribute
the combined exponential
\begin{equation}
 e^{-2iP_L\cdot\widehat X
    -2iP_R\cdot\widehat Y
    -i\ell\widehat X\cdot\widehat Y}.
 \label{eq:ex-main-dS-vertex-exponent}
\end{equation}
Holding $\widehat Y$ fixed, the integral over $\widehat X$ gives
\begin{equation}
 \int_{\mathcal D}{\rm d}\widehat X\,
 e^{-2i(P_L+\ell\widehat Y/2)\cdot\widehat X}
 =
 \mathcal J_D\!\left(P_L+\frac{\ell}{2}\widehat Y\right).
 \label{eq:ex-main-dS-vertex-integral}
\end{equation}
We now use the two-term expression for $\mathcal J_D$
in \eqref{eq:general-contact-dS-Fourier}, denoting its
terms by $C_+$ and $C_-$:
\begin{equation}
 \begin{aligned}
 \mathcal J_D(P)
 &=
 \mathcal J_{C_+}(P)+\mathcal J_{C_-}(P),
 \\
 \mathcal J_{C_\eta}(P)
 &:=
 \pi^{d/2}e^{i\eta\pi d/4}
 \int_0^\infty\frac{{\rm d}z}{z}\,
 z^{-d/2}e^{-i\eta(z+P^2/z)},
 \qquad \eta=\pm1.
 \end{aligned}
 \label{eq:ex-main-C-splitting}
\end{equation}
The labels $C_\pm$ distinguish two contributions to the
integral over the whole de Sitter hyperboloid; they do
not denote geometric subregions. For a fixed choice $C_\eta$ at the left vertex,
the integral over $\widehat Y$ gives
\begin{equation}
 \mathcal J_D\!\left(
 P_R+\eta\frac{\ell}{2z}P_L
 \right),
 \label{eq:ex-main-second-dS-source}
\end{equation}
up to factors independent of $\widehat Y$.
This again has two terms. Thus the two choices at the
left vertex and the two at the right vertex give four
contributions, labelled $C_\eta C_{\eta'}$, with $\eta,\eta'=\pm1$.

\paragraph{Mixed pairs $\mathcal A_a\mathcal D$
and $\mathcal D\mathcal A_b$.} We first integrate the Euclidean vertex
and then continue the resulting Schwinger expression.
Consider $\mathcal A_a\mathcal D$ and reflect
$\widehat X=aZ$ to the future hyperboloid.
Here the external source at the Euclidean vertex is
$P_L=t_1Q_1+t_2Q_2$, while $P_R$ retains its definition
in \eqref{eq:ex-main-dS-sources}.
Including the internal propagator shifts the Euclidean
source to $P_L-ia\lambda\widehat Y/2$.
The resulting vertex integral contains
\begin{equation}
 \exp\!\left[
 -z+\frac{P_L^2}{z}-\frac{\lambda^2}{4z}
 \right]
 \exp\!\left[
 -\frac{ia\lambda}{z}P_L\cdot\widehat Y
 \right],
 \qquad z>0.
 \label{eq:ex-main-mixed-vertex-exponent}
\end{equation}
The first factor provides Gaussian damping in $\lambda$.
The second combines with the external kernels at
$\widehat Y$ to give
\begin{equation}
    \mathcal J_D(P_R+a\lambda P_L/(2z)).
\end{equation}
Its two terms give the contributions
$\mathcal A_aC_+$ and $\mathcal A_aC_-$.
For $\mathcal D\mathcal A_b$, we integrate the Euclidean
$\widehat Y$ vertex first and obtain the two contributions
$C_+\mathcal A_b$ and $C_-\mathcal A_b$ in the same way.

\subsection{Integral representation of the exchange}
\label{app:exchange-contact-representation}

We first express the Euclidean exchange \eqref{eq:ex-main-euclidean} as an
integral of the four-point contact function $\mathcal D_4$. The same
representation applies to the contributions with de Sitter vertices
identified above, with different arguments of $\mathcal D_4$ and a
different contour for the remaining integration variable.

\paragraph{Euclidean exchange.}
Introducing Schwinger parameters \eqref{eq:ex-angular-kernels-schwinger} for the four external legs and
using the Bessel representation \eqref{eq:ex-main-propagator-schwinger} of the bulk-to-bulk propagator given
above, the dependence on the two vertices $Z,W\in H_{d+1}$ enters
through
\begin{equation}
    \exp\!\left(2P_L\cdot Z+\lambda Z\cdot W+2P_R\cdot W\right),
    \qquad
    P_L=t_1Q_1+t_2Q_2,\qquad P_R=t_3Q_3+t_4Q_4.
\end{equation}
We integrate first over $Z$ and then over $W$, using
\eqref{eq:general-contact-E-kernel} at each vertex. Denoting the
corresponding integration variables by $z$ and $w$, the resulting
exponent is
\begin{equation}
    -z-w-\frac{\lambda^2}{4z}
    +\frac{P_L^2}{z}
    +\frac{1}{w}
      \left(P_R+\frac{\lambda}{2z}P_L\right)^2 .
\end{equation}
Setting $\lambda=2\kappa\sqrt{zw}$ and rescaling $t_1,t_2$ by
$\sqrt z$ and $t_3,t_4$ by $\sqrt w$, this becomes
\begin{equation}
    -z-(1+\kappa^2)w
    +(1+\kappa^2)P_L^2+2\kappa P_L\cdot P_R+P_R^2,
    \label{eq:ex-euclidean-contact-quadratic}
\end{equation}
where $P_L,P_R$ are now formed with the rescaled parameters.
The last three terms are precisely the Schwinger quadratic form
of $\mathcal D_4$ in \eqref{eq:general-contact-Schwinger}, with
$Q_{12}$ multiplied by $1+\kappa^2$ and each invariant joining the
two vertices multiplied by $\kappa$. The four Schwinger integrations
therefore give
\begin{equation}
    \mathcal E_\Delta(Q_{ij})
    =
    \int_0^\infty\frac{{\rm d}\kappa}{\kappa}\,
    K_\Delta(\kappa)\,
    \mathcal D_4\!\left(
        (1+\kappa^2)Q_{12},\kappa Q_{13},\kappa Q_{14},
        \kappa Q_{23},\kappa Q_{24},Q_{34}
    \right).
    \label{eq:ex-euclidean-contact-representation}
\end{equation}
The kernel $K_\Delta(\kappa)$ is determined by the two remaining
integrals,
\begin{multline}
    K_\Delta(\kappa)
    =
    \frac{\kappa^{d/2}}
         {2\Gamma\!\left(\frac{\Sigma_\Delta-d}{2}\right)}
    \int_0^\infty\frac{{\rm d}z}{z}
    \int_0^\infty\frac{{\rm d}w}{w}\,
    z^{\frac{\Delta_1+\Delta_2}{2}-\frac d4}
    w^{\frac{\Delta_3+\Delta_4}{2}-\frac d4}
    \\
    {}\times
    e^{-z-(1+\kappa^2)w}
    I_{\Delta-d/2}(2\kappa\sqrt{zw}).
\end{multline}
To perform the $z$ and $w$ integrals, we expand the Bessel function
in powers of its argument,
\begin{equation}
    I_{\Delta-d/2}(2\kappa\sqrt{zw})
    =
    \sum_{n=0}^{\infty}
    \frac{
        \kappa^{\Delta-d/2+2n}
        (zw)^{\frac12(\Delta-d/2)+n}
    }{
        n!\,\Gamma(\Delta-d/2+1+n)
    }.
\end{equation}
At order $n$, the powers of $z$ and $w$ in the integrand, with
measure ${\rm d}z/z\,{\rm d}w/w$, are $h_{12}+n$ and $h_{34}+n$,
respectively, where
\begin{equation}
    h_{12}=\frac{\Delta_1+\Delta_2+\Delta-d}{2},
    \qquad
    h_{34}=\frac{\Delta_3+\Delta_4+\Delta-d}{2}.
\end{equation}
Integrating term by term against $e^{-z-(1+\kappa^2)w}$ gives
\begin{equation}
    K_\Delta(\kappa)
    =
    \frac{\kappa^\Delta(1+\kappa^2)^{-h_{34}}}
         {2\Gamma\!\left(\frac{\Sigma_\Delta-d}{2}\right)}
    \sum_{n=0}^{\infty}
    \frac{\Gamma(h_{12}+n)\Gamma(h_{34}+n)}
         {n!\,\Gamma(\Delta-d/2+1+n)}
    \left(\frac{\kappa^2}{1+\kappa^2}\right)^n .
\end{equation}
Recognising the Gauss hypergeometric series, we obtain
\begin{multline}
    K_\Delta(\kappa)
    =
    \frac{\Gamma(h_{12})\Gamma(h_{34})}
         {2\Gamma(\Delta-d/2+1)
           \Gamma\!\left(\frac{\Sigma_\Delta-d}{2}\right)}
    \frac{\kappa^\Delta}{(1+\kappa^2)^{h_{34}}}
    \\
    {}\times
    {}_2F_1\!\left(
        h_{12},h_{34};\Delta-\frac d2+1;
        \frac{\kappa^2}{1+\kappa^2}
    \right).
    \label{eq:ex-contact-kernel}
\end{multline}

\paragraph{Contributions with de Sitter vertices.}
For each contribution with one or both vertices on a de Sitter
slice, the external Schwinger integrals again give the four-point
contact function. The exchange takes the form
\begin{equation}
    \mathcal E_{\Delta;R_XR_Y}^{\boldsymbol\sigma}(Q_i)
    =
    e^{-i\varphi\Delta/2}\,
    e^{i\pi\vartheta_\Delta^{R_XR_Y}}
    \int_0^\infty\frac{{\rm d}k}{k}\,
    K_\Delta^{R_XR_Y}(\kappa)\,
    \mathcal D_4(c_{ij}Q_{ij}),
    \qquad
    \kappa=e^{i\varphi/2}k .
    \label{eq:ex-regional-contact-representation}
\end{equation}
The factor $e^{-i\varphi\Delta/2}$ follows from
$k^\Delta=e^{-i\varphi\Delta/2}\kappa^\Delta$.
The angular integrations give $e^{i\pi\vartheta_\Delta^{R_XR_Y}}$. The angle $\varphi$ specifies the
integration ray, and $c_{ij}$ multiplies the corresponding
invariant $Q_{ij}$ in the contact function. The Schwinger exponent
determines both $\varphi$ and the $c_{ij}$. The kernels are given in terms of the Euclidean kernel
$K_\Delta(\kappa)$ in \eqref{eq:ex-contact-kernel} by
\begin{equation}\label{eq:ex-main-regional-kernels}
\begin{aligned}
    K_\Delta^{\mathcal A_a C_{\eta'}}(\kappa)
    =K_\Delta^{C_\eta C_{\eta'}}(\kappa)
    &=K_\Delta(\kappa),\\
    K_\Delta^{C_\eta\mathcal A_b}(\kappa)
    &=\left.K_\Delta(\kappa)\right|_{h_{12}\leftrightarrow h_{34}} .
\end{aligned}
\end{equation}
The interchange in the second line arises because the Euclidean
vertex is integrated first and carries legs $3,4$ in this case.

\vskip 4pt
\emph{One de Sitter vertex.}
Consider $\mathcal A_a C_{\eta'}$, with the timelike vertex on the
left. The external signs then enter only the right source $P_R$.
Setting $\lambda=2k\sqrt{zw}$ and rescaling the external Schwinger
parameters as in the Euclidean calculation gives the exponent
\begin{equation}
    -z-(k^2+i\eta')w
    +P_L^2-i\eta'\bigl(P_R+akP_L\bigr)^2 .
    \label{eq:ex-mixed-contact-quadratic}
\end{equation}
The terms quadratic in $P_L,P_R$ determine the arguments of
$\mathcal D_4$. To identify the exchange kernel, we write
\begin{equation*}
    k^2+i\eta'=i\eta'(1+\kappa^2),
    \qquad
    \kappa=e^{-i\eta'\pi/4}k .
\end{equation*}
The $z,w$ integrals then give the Euclidean kernel
$K_\Delta(\kappa)$ of \eqref{eq:ex-contact-kernel} on this ray, with the two factors displayed in
\eqref{eq:ex-regional-contact-representation}. For $C_\eta\mathcal A_b$,
the timelike vertex is on the right. Integrating it first
interchanges $h_{12}$ and $h_{34}$ in $K_\Delta(\kappa)$.

\vskip 4pt
\emph{Two de Sitter vertices.}
For $C_\eta C_{\eta'}$, both sources carry the external signs.
Setting $\ell=2k\sqrt{zw}$ in the oscillatory representation of
the propagator gives
\begin{equation}
    -i\eta z-i(\eta'+\eta k^2)w
    -i\eta P_L^2-i\eta'\bigl(P_R+\eta kP_L\bigr)^2 .
    \label{eq:ex-DD-contact-quadratic}
\end{equation}
The coefficient of $w$ is now $-i\eta'(1+\kappa^2)$, with
$\kappa^2=\eta\eta'k^2$. For equal signs the kernel is evaluated
on the positive real axis. For opposite signs, the damping
prescription in the $w$ integral gives
\begin{equation*}
    1+\kappa^2=1-k^2+i\eta0^+ .
\end{equation*}
This prescription fixes the boundary value of $K_\Delta(\kappa)$
as $k$ passes through one.

\vskip 4pt
Expanding the squares in \eqref{eq:ex-mixed-contact-quadratic}
and \eqref{eq:ex-DD-contact-quadratic} gives the contact arguments
in the following table. The last column applies to $i=1,2$ and
$j=3,4$. Each purely imaginary contact coefficient carries an
additive $0^+$.
\begin{equation}
    \begingroup
    \setlength{\arraycolsep}{5pt}
    \begin{array}{c|c|c|c|c}
        R_XR_Y & \varphi & c_{12} & c_{34} & c_{ij} \\ \hline
        \mathcal A_a C_{\eta'}
        & -\eta'\pi/2
        & 1-i\eta'k^2
        & -i\eta'\sigma_3\sigma_4
        & -ia\eta'k\sigma_j \\[2pt]
        C_\eta\mathcal A_b
        & -\eta\pi/2
        & -i\eta\sigma_1\sigma_2
        & 1-i\eta k^2
        & -ib\eta k\sigma_i \\[2pt]
        C_\eta C_\eta
        & 0
        & -i\eta\sigma_1\sigma_2(1+k^2)
        & -i\eta\sigma_3\sigma_4
        & -ik\sigma_i\sigma_j \\[2pt]
        C_\eta C_{-\eta}
        & \eta\pi
        & -i\eta\sigma_1\sigma_2(1-k^2)
        & i\eta\sigma_3\sigma_4
        & ik\sigma_i\sigma_j
    \end{array}
    \endgroup
    \label{eq:ex-regional-contact-arguments}
\end{equation}

Each de Sitter integration contributes a power of $-i\eta$ or
$-i\eta'$. Using $-i\eta=e^{-i\pi\eta/2}$, we obtain
\begin{equation}
\begin{aligned}
    \vartheta_\Delta^{\mathcal A_a C_{\eta'}}
    &= -\frac{\eta'}{2}\left(h_{34}-\frac d2\right),
    \\[3pt]
    \vartheta_\Delta^{C_\eta\mathcal A_b}
    &= -\frac{\eta}{2}\left(h_{12}-\frac d2\right),
    \\[3pt]
    \vartheta_\Delta^{C_\eta C_{\eta'}}
    &= -\frac{\eta}{2}\left(h_{12}-\frac d2\right)
       -\frac{\eta'}{2}\left(h_{34}-\frac d2\right)
       -\frac{\Delta}{2}.
\end{aligned}
\label{eq:ex-regional-contact-phases}
\end{equation}
The last term comes from the oscillatory propagator
\eqref{eq:ex-main-propagator-fourier}. For a single de Sitter
vertex, the dependence on the exchanged dimension cancels
between the angular factor and $e^{-i\varphi\Delta/2}$.

\vskip 4pt
We now compare each of the contours
$\kappa=e^{i\varphi/2}k$ with the positive real contour of the
Euclidean exchange.
\subsection{Analytic continuation to EAdS}
\label{subsec::aconteads}

To compare
\eqref{eq:ex-regional-contact-representation}
with the Euclidean AdS exchange
\eqref{eq:ex-euclidean-contact-representation},
we absorb the constant phases in the contact coefficients $c_{ij}$
into analytically continued variables $\widetilde Q_{ij}$.
For $i=1,2$ and $j=3,4$, these are
\begin{equation}
 \begin{aligned}
 \mathcal A_aC_{\eta'}:\qquad
 &\widetilde Q_{12}=Q_{12},
 \qquad
 \widetilde Q_{34}
 =e^{-i\pi\eta'\sigma_3\sigma_4/2}Q_{34},
 \\
 &\widetilde Q_{ij}
 =e^{i\pi\eta'(1-2a\sigma_j)/4}Q_{ij},
 \\[6pt]
 C_\eta\mathcal A_b:\qquad
 &\widetilde Q_{12}
 =e^{-i\pi\eta\sigma_1\sigma_2/2}Q_{12},
 \qquad
 \widetilde Q_{34}=Q_{34},
 \\
 &\widetilde Q_{ij}
 =e^{i\pi\eta(1-2b\sigma_i)/4}Q_{ij},
 \\[6pt]
 C_\eta C_\eta:\qquad
 &\widetilde Q_{12}
 =e^{-i\pi\eta\sigma_1\sigma_2/2}Q_{12},
 \qquad
 \widetilde Q_{34}
 =e^{-i\pi\eta\sigma_3\sigma_4/2}Q_{34},
 \\
 &\widetilde Q_{ij}
 =e^{-i\pi\sigma_i\sigma_j/2}Q_{ij},
 \\[6pt]
 C_\eta C_{-\eta}:\qquad
 &\widetilde Q_{12}
 =e^{-i\pi\eta\sigma_1\sigma_2/2}Q_{12},
 \qquad
 \widetilde Q_{34}
 =e^{i\pi\eta\sigma_3\sigma_4/2}Q_{34},
 \\
 &\widetilde Q_{ij}
 =e^{i\pi(\sigma_i\sigma_j-\eta)/2}Q_{ij}.
 \end{aligned}
 \label{eq:ex-main-continued-invariants}
\end{equation}
For $\mathcal A_aC_{\eta'}$ and $C_\eta C_{\eta'}$, the arguments of the contact function ${\cal D}_4$ in \eqref{eq:ex-regional-contact-representation} then read
\begin{equation}
 \begin{aligned}
 c_{12}(k)Q_{12}
 &=
 \begin{cases}
 (1+e^{i\phi}k^2)\widetilde Q_{12},
 &\mathcal A_aC_{\eta'},\\[2pt]
 (1+e^{i\phi}k^2)\widetilde Q_{12}+0^+,
 &C_\eta C_{\eta'},
 \end{cases}
 \\
 c_{34}(k)Q_{34}
 &=\widetilde Q_{34}+0^+,
 \\
 c_{ij}(k)Q_{ij}
 &=e^{i\phi/2}k\,\widetilde Q_{ij}+0^+,
 \qquad i=1,2,\quad j=3,4.
 \end{aligned}
 \label{eq:ex-main-contact-arguments-X-first}
\end{equation}
For $C_\eta\mathcal A_b$, where the Euclidean
$Y$ vertex was integrated first, they instead read
\begin{equation}
 \begin{aligned}
 c_{12}(k)Q_{12}
 &=\widetilde Q_{12}+0^+,
 \\
 c_{34}(k)Q_{34}
 &=(1+e^{i\phi}k^2)\widetilde Q_{34},
 \\
 c_{ij}(k)Q_{ij}
 &=e^{i\phi/2}k\,\widetilde Q_{ij}+0^+,
 \qquad i=1,2,\quad j=3,4.
 \end{aligned}
 \label{eq:ex-main-contact-arguments-Y-first}
\end{equation}
The latter expression accompanies the interchange
$h_{12}\leftrightarrow h_{34}$ in
\eqref{eq:ex-main-regional-kernels}.
In both cases, the dependence on $e^{i\phi/2}k$
has the same form as for the Euclidean AdS exchange \eqref{eq:ex-euclidean-contact-representation}.

\vskip 4pt
\paragraph{Contour deformation.} The kernel and contact arguments now have the
Euclidean AdS form \eqref{eq:ex-euclidean-contact-representation} with argument $e^{i\phi/2}k$.
To recover the integration over $\kappa\in\mathbb R_+$ in that representation, we deform the $k$ contour
from the positive real axis to the ray
\begin{equation}
 k\in e^{-i\phi/2}\mathbb R_+.
 \label{eq:ex-main-k-contour-rotation}
\end{equation}
If the contour deformation is unobstructed,
the resulting integral is precisely
\begin{equation}
    \mathcal E_{\Delta;R_XR_Y}^{\boldsymbol\sigma}(Q_i)
    =
    e^{-i\varphi\Delta/2}\,
    e^{i\pi\vartheta_\Delta^{R_XR_Y}}\,
        \mathcal E_\Delta(\widetilde Q_{ij}).
    \label{eq:app-ex-continued-exchange}
\end{equation}

\vskip 4pt
For the opposite de Sitter contributions $C_\eta C_{-\eta}$,
we have $\phi=\eta\pi$, so the $k$ contour must be rotated
towards $-i\eta\mathbb R_+$. Along the original contour,
the factor $1+\kappa^2=1-k^2$ changes sign at $k=1$.
This factor appears both in the exchange kernel
\eqref{eq:ex-contact-kernel} and in the first argument
$c_{12}(k)Q_{12}$ of the contact function. For generic
dimensions, both have a branch point there. We must therefore compare their boundary prescriptions.
In the kernel we have
\begin{equation}
 1+\kappa^2=1-k^2+i\eta 0^+,
 \label{eq:ex-main-opposite-C-prescription}
\end{equation}
while the first contact coefficient is
\begin{equation}
 c_{12}(k)
 =
 -i\eta\sigma_1\sigma_2
 \bigl(1-k^2+i\eta 0^+\sigma_1\sigma_2\bigr).
 \label{eq:ex-main-opposite-C-contact-prescription}
\end{equation}
Keeping the two positive regulators finite,
the branch points near $k=1$ obey
\begin{equation}
 k_K^2=1+i\eta\epsilon_K,
 \qquad
 k_C^2=1+i\eta\sigma_1\sigma_2\epsilon_C,
 \qquad
 \epsilon_K,\epsilon_C>0.
 \label{eq:ex-main-regulated-branch-points}
\end{equation}
For $\sigma_1\sigma_2=+1$, both branch points
approach the real axis from the same side,
opposite to the direction of the contour rotation.
The contour can therefore be deformed away from both
branch points, with no pinch at $k=1$.

\begin{figure}[t]
 \centering
 \includegraphics[width=\textwidth]{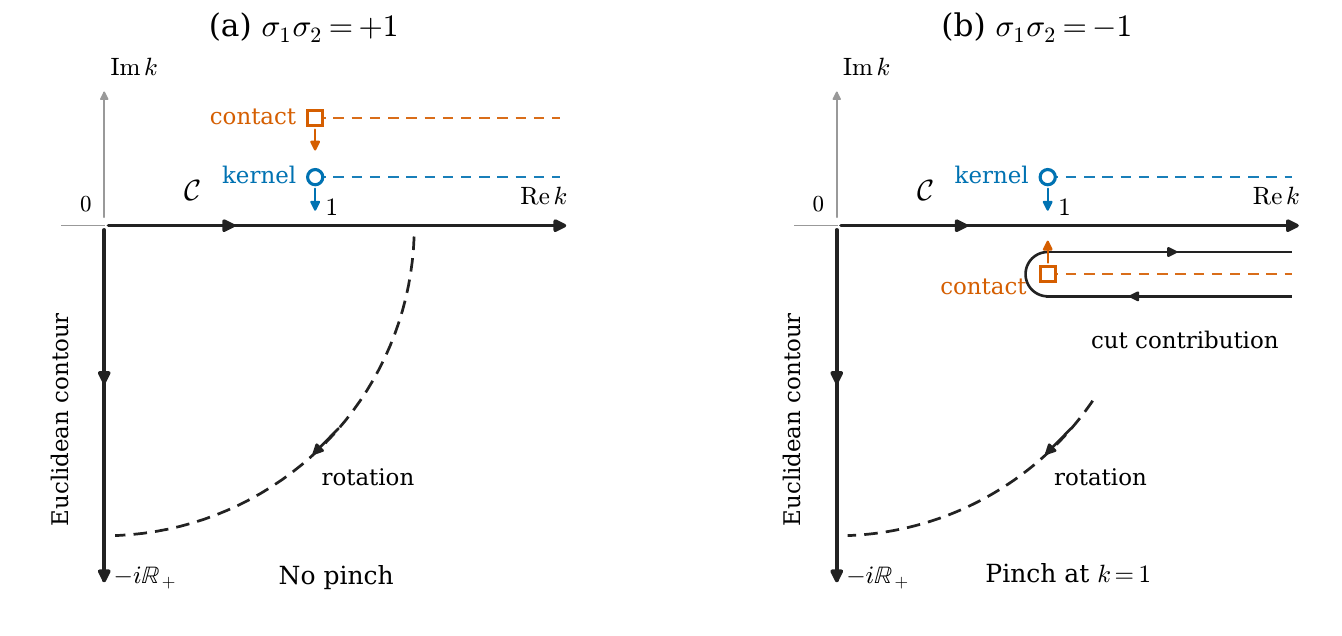}
 \caption{Rotation of the $k$ contour for opposite
 de Sitter contributions, shown for $\eta=+1$.
 The positive real contour is rotated clockwise
 by $\pi/2$ towards $-i\mathbb R_+$, where
 $\kappa=ik$ is positive real.
 The coloured markers indicate the regulated
 kernel and contact branch points near $k=1$;
 their displacements are exaggerated.
 For $\sigma_1\sigma_2=+1$, both approach from
 above and do not obstruct the rotation locally.
 For $\sigma_1\sigma_2=-1$, they approach from
 opposite sides and pinch the original contour.
 The deformation then leaves the indicated contour
 around the contact cut, giving
 \eqref{eq:ex-main-discontinuity-integral}.
 The dashed coloured lines indicate schematic
 branch cuts. The case $\eta=-1$ is obtained by
 reflection across the real axis.}
 \label{fig:ex-main-contour-pinch}
\end{figure}

\vskip 4pt
For $\sigma_1\sigma_2=-1$, they approach from
opposite sides and pinch the contour.
For $k>1$, the factor $1-k^2$ has argument
$-\eta\pi$ in the contact coefficient \eqref{eq:ex-main-opposite-C-contact-prescription} and $+\eta\pi$
in the kernel \eqref{eq:ex-main-opposite-C-prescription}:
\begin{equation}
 \log(1-k^2-i\eta 0^+)
 -
 \log(1-k^2+i\eta 0^+)
 =
 -2\pi i\eta.
\end{equation}
The first contact argument $c_{12} Q_{12}$ therefore differs from the
reference continuation by a winding through
$-2\pi\eta$. Consequently, \eqref{eq:app-ex-continued-exchange}
acquires an additional contribution from the
discontinuity of the contact function across the
branch cut:
\begin{equation}
 \mathcal E_{{\Delta};C_\eta C_{-\eta}}^{\boldsymbol\sigma}
 =
 e^{-i\eta\pi\Delta/2}\,
e^{i\pi\vartheta_\Delta^{C_\eta C_{-\eta}}}
 \mathcal E_{\Delta}(\widetilde Q_{ij})
 +R_{{\Delta},\eta}^{\boldsymbol\sigma},
 \qquad \sigma_1\sigma_2=-1.
 \label{eq:ex-main-pinched-exchange}
\end{equation}
The additional contour runs along the two sides of the
branch cut for $k>1$ (see figure \ref{fig:ex-main-contour-pinch}). Its contribution is therefore the
integral of the discontinuity of the contact function. To specify the two boundary values, write
\begin{equation}
 c_{12}^{\mathrm K}(k)
 :=
 -i\eta\sigma_1\sigma_2
 \bigl(1-k^2+i\eta 0^+\bigr)
 \label{eq:ex-main-reference-contact-coefficient}
\end{equation}
for the coefficient on the branch selected by the kernel
prescription, retaining the phases of its two factors. For $\sigma_1\sigma_2=-1$ and $k>1$, the boundary value
specified by \eqref{eq:ex-main-opposite-C-contact-prescription}
is obtained from the kernel prescription \eqref{eq:ex-main-reference-contact-coefficient} by winding through $-2\pi\eta$.
We therefore define the oriented discontinuity by
\begin{equation}
\operatorname{Disc}_{12}^{(\eta)}
 \mathcal D_4\!\left(c_{12}^{\mathrm K}(k)Q_{12},\ldots\right)
:=
 \mathcal D_4\!\left(
 e^{-2\pi i\eta}c_{12}^{\mathrm K}(k)Q_{12},\ldots
 \right)
 -
 \mathcal D_4\!\left(
 c_{12}^{\mathrm K}(k)Q_{12},\ldots
 \right).
 \label{eq:ex-main-contact-discontinuity}
\end{equation}
Here $e^{-2\pi i\eta}$ denotes this winding. The other arguments of $\mathcal D_4$ retain
the same prescriptions in both terms. The contribution from the cut is then
\begin{equation}
 R_{{\Delta},\eta}^{\boldsymbol\sigma}
 =
e^{-i\eta\pi\Delta/2}\,
e^{i\pi\vartheta_\Delta^{C_\eta C_{-\eta}}}
 \int_1^\infty\frac{{\rm d}k}{k}\,
 K_{\Delta}\!\left(e^{i\eta\pi/2}k\right)
 \operatorname{Disc}_{12}^{(\eta)}
 \mathcal D_4\!\left(
 c_{12}^{\mathrm K}(k)Q_{12},\ldots
 \right),
 \qquad \sigma_1\sigma_2=-1.
 \label{eq:ex-main-discontinuity-integral}
\end{equation}
which we evaluate explicitly in appendix \ref{app:ex-discontinuity-evaluation}. Figure~\ref{fig:ex-main-contour-pinch} shows the contour
whose two sides give this discontinuity. 

\vskip 4pt
To obtain the full contribution with both vertices
in the de Sitter region $\mathcal D$, we combine the four terms
$C_\eta C_{\eta'}$. For $\sigma_1\sigma_2=-1$,
this gives
\begin{equation}
 \begin{aligned}
 \mathcal E_{{\Delta};\mathcal D\mathcal D}^{\boldsymbol\sigma}
 ={}&
 \mathcal E_{{\Delta};C_+C_+}^{\boldsymbol\sigma}
 +
 \mathcal E_{{\Delta};C_-C_-}^{\boldsymbol\sigma}
+
 \sum_{\eta=\pm1}\left[
 e^{-i\eta\pi\Delta/2}\,
e^{i\pi\vartheta_\Delta^{C_\eta C_{-\eta}}}
 \mathcal E_{\Delta}(\widetilde Q_{ij}^{C_\eta C_{-\eta}})
 +
 R_{{\Delta},\eta}^{\boldsymbol\sigma}\right].
 \end{aligned}
 \label{eq:ex-main-DD-with-remainders}
\end{equation}
The sum of the two remainders gives the full discontinuity
correction to the $\mathcal D\mathcal D$ integral.
In Appendix~\ref{app:ex-discontinuity-evaluation}, we express
this sum in terms of the EAdS exchange
\eqref{eq:ex-main-euclidean} and its analytic continuations.
The result depends on the relative signs of legs $3$ and $4$:

\begin{itemize}
    \item For $\sigma_3\sigma_4=+1$, we find
\begin{multline}
 R_{{\Delta},+}^{\boldsymbol\sigma}
 +R_{{\Delta},-}^{\boldsymbol\sigma}
 =
 2e^{-i\pi{\Delta}/2}
 \cos\!\left[\frac{\pi}{2}(\Delta_1+\Delta_2-{\Delta})\right]
 e^{-i\pi\sigma_3(\sigma_1\Delta_1+\sigma_2\Delta_2)/2}
 \mathcal E_{\Delta}(Q_{ij})\\
-
 \sum_{\eta=\pm1}
 e^{-i\eta\pi\Delta/2}\,
e^{i\pi\vartheta_\Delta^{C_\eta C_{-\eta}}}
 \mathcal E_{\Delta}(\widetilde Q^{C_\eta C_{-\eta}}_{ij}).
 \label{eq:ex-main-remainder-sum-same-signs}
\end{multline}
The second line cancels the direct $C_+C_-$ and $C_-C_+$ exchange terms in \eqref{eq:ex-main-DD-with-remainders}, leaving a single Euclidean exchange for these two branches.

\item For $\sigma_3\sigma_4=-1$, we have
\begin{multline}
 R_{{\Delta},+}^{\boldsymbol\sigma}
 +R_{{\Delta},-}^{\boldsymbol\sigma}
 =
 2i\,
 \frac{\sin\!\left[\frac{\pi}{2}(\Delta_3+\Delta_4-{\Delta})\right]}
      {\sin\!\left[\pi(\frac d2-{\Delta})\right]}
 \sum_{\eta=\pm1}
 \eta\,e^{i\eta\pi(h_{12}-h_{34})}
 e^{-i\eta\pi\Delta/2}\,
e^{i\pi\vartheta_\Delta^{C_\eta C_{-\eta}}}
 \\
 \times
 \Biggl[
 \sin(\pi h_{12})\,\mathcal E_{\Delta}(\widetilde Q^{C_\eta C_{-\eta}}_{ij}) \\
 -
 e^{-i\eta\pi(\frac d2-{\Delta})}
 \sin\!\left[\frac{\pi}{2}(\Delta_1+\Delta_2-{\Delta})\right]
 \mathcal E_{d-{\Delta}}(\widetilde Q^{C_\eta C_{-\eta}}_{ij})
 \Biggr].
 \label{eq:ex-main-remainder-sum-opposite-signs}
\end{multline}
\end{itemize}
Substituting these sums into \eqref{eq:ex-main-DD-with-remainders}
expresses the full $\mathcal D\mathcal D$ integral in terms of
continued EAdS exchanges. Collecting the contributions from
all pairs of regions, we obtain 
\begin{subequations}\allowdisplaybreaks[1]
\label{eq:ex-main-angular-summary}
\begin{align}
 \mathcal E_{{\Delta};\mathcal A_a\mathcal A_b}^{\boldsymbol\sigma}
 &=
 e^{i\pi{\Delta}(1+ab)/2}\,\mathcal E_{\Delta}(Q_{ij}),
 \\[4pt]
 \mathcal E_{\Delta;\mathcal A_a\mathcal D}^{\boldsymbol\sigma}
&=
\sum_{\eta'=\pm1}
e^{+i\eta'\pi\Delta/4}\,
e^{i\pi\vartheta_\Delta^{\mathcal A_a C_{\eta'}}}\,
\mathcal E_\Delta\!\left(
    \widetilde Q_{ij}^{\mathcal A_a C_{\eta'}}\right),
 \\[4pt]
 \mathcal E_{{\Delta};\mathcal D\mathcal A_b}^{\boldsymbol\sigma}
 &=
 \sum_{\eta=\pm1}e^{+i\eta\pi\Delta/4}\,
 e^{i\pi\vartheta_\Delta^{C_\eta\mathcal A_b}}
 \mathcal E_{\Delta}\!\left(
 \widetilde Q_{ij}^{C_\eta\mathcal A_b}\right),
 \\[8pt]
 \left.
 \mathcal E_{{\Delta};\mathcal D\mathcal D}^{\boldsymbol\sigma}
 \right|_{\sigma_1\sigma_2=+1}
 &=
 \sum_{\eta,\eta'=\pm1}e^{-i\pi(\eta-\eta')\Delta/4}\,
 e^{i\pi\vartheta_\Delta^{C_\eta C_{\eta'}}}
 \mathcal E_{\Delta}\!\left(
 \widetilde Q_{ij}^{C_\eta C_{\eta'}}\right),
 \label{eq:ex-main-DD-no-pinch}
 \\[8pt]
 \left.
 \mathcal E_{{\Delta};\mathcal D\mathcal D}^{\boldsymbol\sigma}
 \right|_{\substack{\sigma_1\sigma_2=-1\\ \sigma_3\sigma_4=+1}}
 &=
 \begin{aligned}[t]
 &\sum_{\eta=\pm1}
  e^{i\pi\vartheta_\Delta^{C_\eta C_\eta}}
  \mathcal E_{\Delta}\!\left(
  \widetilde Q_{ij}^{C_\eta C_\eta}\right)
 \\
 &{}+2e^{-i\pi{\Delta}/2}
  \cos\!\left[\frac{\pi}{2}(\Delta_1+\Delta_2-{\Delta})\right]
  e^{-i\pi\sigma_3(\sigma_1\Delta_1+\sigma_2\Delta_2)/2}
  \mathcal E_{\Delta}(Q_{ij}),
 \end{aligned}
 \label{eq:ex-main-DD-opposite-equal}
 \\[8pt]
\left.
 \mathcal E_{{\Delta};\mathcal D\mathcal D}^{\boldsymbol\sigma}
 \right|_{\substack{\sigma_1\sigma_2=-1\\ \sigma_3\sigma_4=-1}}
 &=
 \sum_{\eta=\pm1}
 e^{i\pi\vartheta_\Delta^{C_\eta C_\eta}}
 \mathcal E_{\Delta}\!\left(
 \widetilde Q_{ij}^{C_\eta C_\eta}\right)
 \notag\\
 &\quad+
 e^{-i\pi{\Delta}/2}
 \sum_{\eta=\pm1}e^{-i\eta\pi\Sigma_\Delta/4}
 \Biggl\{
 e^{-i\eta\pi(\Delta_3+\Delta_4-{\Delta})/2}
 \mathcal E_{\Delta}\!\left(
 \widetilde Q_{ij}^{C_\eta C_{-\eta}}\right)
 \notag\\
 &\qquad+
 2i\eta\,e^{i\eta\pi h_{12}}
 \frac{
 \sin\!\left[\frac{\pi}{2}(\Delta_1+\Delta_2-{\Delta})\right]
 \sin\!\left[\frac{\pi}{2}(\Delta_3+\Delta_4-{\Delta})\right]
 }{
 \sin\!\left[\pi\left(\frac d2-{\Delta}\right)\right]
 }
 \notag\\*
 &\qquad\quad\times
 \left[
 \mathcal E_{\Delta}\!\left(
 \widetilde Q_{ij}^{C_\eta C_{-\eta}}\right)
 -
 \mathcal E_{d-{\Delta}}\!\left(
 \widetilde Q_{ij}^{C_\eta C_{-\eta}}\right)
 \right]
 \Biggr\}.
 \label{eq:ex-main-DD-opposite-opposite}
\end{align}
\end{subequations}
The superscripts on $\widetilde Q_{ij}$ identify the
corresponding continuations in
\eqref{eq:ex-main-continued-invariants}, with the
prescriptions specified above.

\vskip 4pt
To obtain Table~\ref{tab:ex-intro-exchange-continuations} from
\eqref{eq:ex-main-angular-summary}, let $\theta_{ij}$ be the phase
accumulated by $Q_{ij}$ along the continuation specified in
\eqref{eq:ex-main-continued-invariants}. The definitions of $U$
and $V$ \eqref{eq:4pt-contact-cross-ratios} then give
\begin{equation}
 \begin{aligned}
 -2\pi n_U &= \theta_{12}+\theta_{34}-\theta_{13}-\theta_{24},\\
 -2\pi n_V &= \theta_{14}+\theta_{23}-\theta_{13}-\theta_{24}.
 \end{aligned}
\end{equation}
Since the external prefactor $\mathcal P_{12|34}$ is held fixed
in $\mathcal E_{\Delta}^{(n_U,n_V)}$, its continuation supplies
a further phase multiplying the two factors in
\eqref{eq:ex-regional-contact-representation}.
For example, consider the $C_-C_-$ term for
$\boldsymbol\sigma=(-,+,-,+)$. Here $\varphi=0$, so combining
the phase of $\mathscr P_{12|34}$ with the angular factor
$e^{i\pi\vartheta_\Delta^{C_-C_-}}$ gives
\begin{equation}
 e^{i\pi\vartheta_\Delta^{C_-C_-}}
 \mathcal E_{\Delta}\!\left(\widetilde Q_{ij}^{C_-C_-}\right)
 =
 e^{i\pi(\Delta_2+\Delta_3-d)}
 \mathcal E_{\Delta}^{(0,-1)}(Q_{ij}),
\end{equation}
which gives the $(0,-1)$ entry in the table.

\subsection{Evaluation of the discontinuity contributions}
\label{app:ex-discontinuity-evaluation}

We evaluate the remainder
\eqref{eq:ex-main-discontinuity-integral}, keeping
the incoming/outgoing labels arbitrary.
With the $X$ vertex integrated first, this contribution
is present for $\sigma_1\sigma_2=-1$.
We therefore impose this condition below, while leaving
$\sigma_3$ and $\sigma_4$ unrestricted.

\vskip 4pt
Recall that, for $\sigma_1\sigma_2=-1$ and $\eta=\pm1$, the remainder is given by the integral of the discontinuity of the contact function:
\begin{multline}
    R_{\Delta,\eta}^{\boldsymbol\sigma}
    =
    e^{-i\eta\pi\Delta/2}\,
    e^{i\pi\vartheta_\Delta^{C_\eta C_{-\eta}}}
    \int_1^\infty\frac{{\rm d}k}{k}\,
    K_\Delta\!\left(e^{i\eta\pi/2}k\right)
    \\
    {}\times
    \operatorname{Disc}_{12}^{(\eta)}
    \mathcal D_4\!\left(
        c_{12}^{\mathrm K}(k)Q_{12},
        c_{13}Q_{13},c_{14}Q_{14},
        c_{23}Q_{23},c_{24}Q_{24},c_{34}Q_{34}
    \right).
    \label{eq:ex-disc-definition}
\end{multline}
where the contact coefficients are
\begin{equation}
 \begin{aligned}
 c_{12}^{\mathrm K}(k)
 &=i\eta(1-k^2+i\eta 0^+),
 &
 c_{34}
 &=i\eta\sigma_3\sigma_4+0^+,
 \\
 c_{ij}
 &=ik\sigma_i\sigma_j+0^+,
 &&i=1,2,\quad j=3,4.
 \end{aligned}
 \label{eq:ex-disc-contact-coefficients}
\end{equation}
The discontinuity acts on the first contact argument:
\begin{equation}
 \begin{aligned}
 \operatorname{Disc}_{12}^{(\eta)}
 \mathcal D_4(c_{12}^{\mathrm K}Q_{12},\ldots):=
 \mathcal D_4(e^{-2\pi i\eta}c_{12}^{\mathrm K}Q_{12},\ldots)
 -
 \mathcal D_4(c_{12}^{\mathrm K}Q_{12},\ldots).
 \end{aligned}
 \label{eq:ex-disc-discontinuity-definition}
\end{equation}

\vskip 4pt
To evaluate the discontinuity it is useful to employ the Mellin representation of the contact ${\cal D}$ function \cite{Symanzik:1972wj,Penedones:2010ue}
\begin{equation}
 \mathcal D_4(Q_{ij})
 =
 \frac{
 \pi^{d/2}\Gamma\!\left(\frac{\Sigma_\Delta-d}{2}\right)
 }{
 2\prod_i\Gamma(\Delta_i)
 }
 \int[{\rm d}\gamma]\,
 \prod_{i<j}\Gamma(\gamma_{ij})Q_{ij}^{-\gamma_{ij}},
 \qquad
 \sum_{j\ne i}\gamma_{ij}=\Delta_i.
 \label{eq:ex-disc-contact-Mellin}
\end{equation}
This gives
\begin{multline}
 \operatorname{Disc}_{12}^{(\eta)}
 \mathcal D_4(c_{12}^{\mathrm K}Q_{12},\ldots)=
 \frac{
 \pi^{d/2}\Gamma\!\left(\frac{\Sigma_\Delta-d}{2}\right)
 }{
 2\prod_i\Gamma(\Delta_i)
 }
 \int[{\rm d}\gamma]\,
 \prod_{i<j}\Gamma(\gamma_{ij})
 \\
 \times
 \bigl(e^{2\pi i\eta\gamma_{12}}-1\bigr)
 (c_{12}^{\mathrm K}Q_{12})^{-\gamma_{12}}
 \prod_{\substack{i<j\\(i,j)\ne(1,2)}}
 (c_{ij}Q_{ij})^{-\gamma_{ij}}.
 \label{eq:ex-disc-contact-Mellin-discontinuity}
\end{multline}

\vskip 4pt
To evaluate the cut integral \eqref{eq:ex-disc-definition}, it is useful to rewrite
the kernel with hypergeometric argument $-\kappa^2$,\footnote{This is achieved via the Pfaff transform
    \begin{equation}
{}_2F_1\!\left(
 h_{12},h_{34};
 {\Delta}-\frac d2+1;
 \frac{\kappa^2}{1+\kappa^2}
 \right)=
 (1+\kappa^2)^{h_{34}}
 {}_2F_1\!\left(
 {\Delta}-\frac d2+1-h_{12},h_{34};
 {\Delta}-\frac d2+1;-\kappa^2
 \right).
\end{equation}
}
\begin{multline}
 K_{\Delta}(\kappa)
 =
 \frac{\Gamma(h_{12})\Gamma(h_{34})}
 {2\Gamma\!\left({\Delta}-\frac d2+1\right)
 \Gamma\!\left(\frac{\Sigma_\Delta-d}{2}\right)}\\ \times 
 \kappa^{\Delta}
 {}_2F_1\!\left(
 {\Delta}-\frac d2+1-h_{12},h_{34};
 {\Delta}-\frac d2+1;-\kappa^2
 \right).
 \label{eq:ex-disc-kernel-Pfaff}
\end{multline}
Combining these expressions and setting $x=k^2$
therefore gives the original remainder in the form
\begin{multline}
 R_{{\Delta},\eta}^{\boldsymbol\sigma}
 = e^{-i\pi{\Delta}/2}
 \frac{
 i\eta\pi^{d/2}
 \Gamma(h_{12})\Gamma(h_{34})
 }{
 4\Gamma\!\left({\Delta}-\frac d2+1\right)
 \prod_i\Gamma(\Delta_i)
 }
 \\
 \times
 \int[{\rm d}\gamma]\,
 \prod_{i<j}
 \left[\Gamma(\gamma_{ij})Q_{ij}^{-\gamma_{ij}}\right]
 \sin(\pi\gamma_{12})\,\exp\left[
 -\frac{i\pi}{2}
 \left(
 \sum\limits_{\substack{i=1,2\\j=3,4}}
 \sigma_i\sigma_j\gamma_{ij}
 +2\eta\gamma_{12}
 -\eta(1-\sigma_3\sigma_4)\gamma_{34}
 \right)\right]
 \\
\times
 \int_1^\infty\frac{{\rm d}x}{x}\,
 x^{{\Delta}-d/2-h_{12}}
 \left(\frac{x}{x-1}\right)^{\gamma_{12}}\\ \times 
 {}_2F_1\!\left(
 {\Delta}-\frac d2+1-h_{12},h_{34};
 {\Delta}-\frac d2+1;x-i\eta 0^+
 \right).
 \label{eq:ex-disc-remainder-Mellin}
\end{multline}
The factor $1/2$ from
${\rm d}k/k={\rm d}x/(2x)$ is included here.

\vskip 4pt
To evaluate the remaining $x$-integral, we compare it
with the Euclidean exchange
\eqref{eq:ex-euclidean-contact-representation}.
Using the Mellin representation
\eqref{eq:ex-disc-contact-Mellin} of the ${\cal D}_4$ function, the kernel
\eqref{eq:ex-disc-kernel-Pfaff}, and $x=\kappa^2$,
we obtain
\begin{multline}
 \mathcal E_{\Delta}(Q_{ij})
 =
 \frac{
 \pi^{d/2}\Gamma(h_{12})\Gamma(h_{34})
 }{
 8\Gamma\!\left({\Delta}-\frac d2+1\right)
 \prod_i\Gamma(\Delta_i)
 }
 \int[{\rm d}\gamma]\,
 \prod_{i<j}
 \left[\Gamma(\gamma_{ij})Q_{ij}^{-\gamma_{ij}}\right]
 \\
 \times
 \int_0^\infty\frac{{\rm d}x}{x}\,
 x^{{\Delta}-d/2-h_{12}}
 \left(\frac{x}{1+x}\right)^{\gamma_{12}}
 {}_2F_1\!\left(
 {\Delta}-\frac d2+1-h_{12},h_{34};
 {\Delta}-\frac d2+1;-x
 \right).
 \label{eq:ex-disc-Euclidean-exchange}
\end{multline}
The Euclidean integral runs from zero to infinity
with hypergeometric argument $-x$, whereas the
integral in \eqref{eq:ex-disc-remainder-Mellin}
runs from one to infinity with argument $x-i\eta 0^+$.
To relate them, we add the segment $0<x<1$ and
rotate the completed contour to the negative real
axis. The added segment must then be subtracted.
This expresses the cut integral as a Euclidean
exchange integral minus a finite-interval integral,
which we evaluate below.

\vskip 4pt
We complete the contour along $z=x-i\eta 0^+$, with
$0<x<\infty$, using the power $(1-z)^{-\gamma_{12}}$.
On the segment $x>1$, this gives
\begin{equation}
 (1-x+i\eta 0^+)^{-\gamma_{12}}
 =
 e^{-i\eta\pi\gamma_{12}}(x-1)^{-\gamma_{12}}.
 \label{eq:ex-disc-cut-phase}
\end{equation}
We then rotate the completed contour to
$z=e^{-i\eta\pi}x$, with $x>0$: through the lower
half-plane for $\eta=+1$ and the upper half-plane
for $\eta=-1$.%
\footnote{We initially work in the domain
$\operatorname{Re}(\gamma_{12}+{\Delta}-d/2-h_{12})>0$,
$\operatorname{Re}\gamma_{12}<1$,
$\operatorname{Re}\gamma_{34}<1$, and
$\operatorname{Re}\Sigma_\Delta>d$.
These conditions ensure that the contributions
from small contours around zero and one, and from
the large arc, vanish.
The resulting identities extend by meromorphic
continuation, with the boundary prescriptions retained.} This gives
\begin{multline}
 \int_1^\infty\frac{{\rm d}x}{x}\,
 x^{{\Delta}-d/2-h_{12}}
 \left(\frac{x}{x-1}\right)^{\gamma_{12}}
 {}_2F_1\!\left(
 {\Delta}-\frac d2+1-h_{12},h_{34};
 {\Delta}-\frac d2+1;x-i\eta 0^+
 \right)
 \\
 =
 e^{i\eta\pi(\Delta_1+\Delta_2-{\Delta})/2}
 \int_0^\infty\frac{{\rm d}x}{x}\,
 x^{{\Delta}-d/2-h_{12}}
 \left(\frac{x}{1+x}\right)^{\gamma_{12}} \\ \times 
 {}_2F_1\!\left(
 {\Delta}-\frac d2+1-h_{12},h_{34};
 {\Delta}-\frac d2+1;-x
 \right)
 \\
 -
 e^{i\eta\pi\gamma_{12}}
 \int_0^1\frac{{\rm d}x}{x}\,
 x^{{\Delta}-d/2-h_{12}}
 \left(\frac{x}{1-x}\right)^{\gamma_{12}} \\ \times 
 {}_2F_1\!\left(
 {\Delta}-\frac d2+1-h_{12},h_{34};
 {\Delta}-\frac d2+1;x
 \right).
 \label{eq:ex-disc-contour-identity}
\end{multline}
Here we used
$h_{12}=(\Delta_1+\Delta_2+{\Delta}-d)/2$
to simplify the phase multiplying the first integral.
That integral is precisely the one in the Euclidean
exchange \eqref{eq:ex-disc-Euclidean-exchange}.
The second integral subtracts the segment added
when completing the contour. The latter can also be
evaluated explicitly by integrating the hypergeometric series term by term using the beta function
\begin{equation}
 \begin{aligned}
 \int_0^1{\rm d}x\,&
 x^{\gamma_{12}+{\Delta}-d/2-h_{12}-1}
 (1-x)^{-\gamma_{12}}
 {}_2F_1\!\left(
 {\Delta}-\frac d2+1-h_{12},h_{34};
 {\Delta}-\frac d2+1;x
 \right)\\
 &=
 \frac{
 \Gamma\!\left(\gamma_{12}+{\Delta}-\frac d2-h_{12}\right)
 \Gamma(1-\gamma_{12})
 }{
 \Gamma\!\left({\Delta}-\frac d2+1-h_{12}\right)
 }
 {}_2F_1\!\left(
 h_{34},\gamma_{12}+{\Delta}-\frac d2-h_{12};
 {\Delta}-\frac d2+1;1
 \right)
 \\
 &=
 \frac{
 \Gamma\!\left({\Delta}-\frac d2+1\right)
 \Gamma\!\left(\gamma_{12}+{\Delta}-\frac d2-h_{12}\right)
 \Gamma(1-\gamma_{12})\Gamma(1-\gamma_{34})
 }{
 \Gamma\!\left({\Delta}-\frac d2+1-h_{12}\right)
 \Gamma\!\left({\Delta}-\frac d2+1-h_{34}\right)
 \Gamma(1+h_{12}-\gamma_{12})
 }.
 \end{aligned}
 \label{eq:ex-disc-finite-integral}
\end{equation}

\vskip 4pt
For $\sigma_1\sigma_2=-1$, this gives the remainder to be
\begin{multline}
 R_{\Delta,\eta}^{\boldsymbol\sigma}
 =
 e^{-i\eta\pi\Delta/2}\,
e^{i\pi\vartheta_\Delta^{C_\eta C_{-\eta}}}\,
 \operatorname{Disc}_{12}^{(\eta)}
 \mathcal E_{\Delta}\!\left(\widetilde Q_{ij}^{C_\eta C_{-\eta}}\right)
 \\
 -
 \frac{
 i\eta\pi^{d/2+1}e^{-i\pi\Delta/2}
 \Gamma(h_{12})\Gamma(h_{34})
 }{
 4\prod_i\Gamma(\Delta_i)\,
 \Gamma\!\left(\Delta-\frac d2+1-h_{12}\right)
 \Gamma\!\left(\Delta-\frac d2+1-h_{34}\right)
 }
 \\
 \times
 \int[{\rm d}\gamma]\,
 \prod_{i<j}\left[\Gamma(\gamma_{ij})Q_{ij}^{-\gamma_{ij}}\right]
 \exp\!\left[
 -\frac{i\pi}{2}
 \sum_{\substack{i=1,2\\j=3,4}}
 \sigma_i\sigma_j\gamma_{ij}
 +\frac{i\eta\pi}{2}(1-\sigma_3\sigma_4)\gamma_{34}
 \right]
 \\
 \times
 \frac{
 \Gamma\!\left(\gamma_{12}+\Delta-\frac d2-h_{12}\right)
 \Gamma(1-\gamma_{34})
 }{
 \Gamma(\gamma_{12})\Gamma(1+h_{12}-\gamma_{12})
 },
 \qquad \sigma_1\sigma_2=-1.
 \label{eq:ex-disc-remainder-evaluated}
\end{multline}
The last term subtracts the contribution from the
interval $0<x<1$ added before rotating the contour.

\vskip 4pt
The dependence on $\eta$ in the last term of
\eqref{eq:ex-disc-remainder-evaluated} is entirely
contained in
\begin{equation}
 \sum_{\eta=\pm1}
 (-i\eta)
 e^{i\eta\pi(1-\sigma_3\sigma_4)\gamma_{34}/2}
 =
 \begin{cases}
 0,
 &\sigma_3\sigma_4=+1,\\[2pt]
 2\sin(\pi\gamma_{34}),
 &\sigma_3\sigma_4=-1.
 \end{cases}
 \label{eq:ex-disc-finite-interval-phase-sum}
\end{equation}
For $\sigma_3\sigma_4=+1$, the finite-interval
contributions therefore cancel in
$R_{{\Delta},+}^{\boldsymbol\sigma}
 +R_{{\Delta},-}^{\boldsymbol\sigma}$,
leaving only the exchange terms. For $\sigma_3\sigma_4=-1$, the contribution of the last term in \eqref{eq:ex-disc-remainder-evaluated} to the sum
$R_{{\Delta},+}^{\boldsymbol\sigma}
 +R_{{\Delta},-}^{\boldsymbol\sigma}$ becomes
\begin{multline}
 \frac{
 \pi^{d/2+1}e^{-i\pi{\Delta}/2}
 \Gamma(h_{12})\Gamma(h_{34})
 }{
 2\prod_i\Gamma(\Delta_i)
 \Gamma\!\left({\Delta}-\frac d2+1-h_{12}\right)
 \Gamma\!\left({\Delta}-\frac d2+1-h_{34}\right)
 }
 \\
 \times
 \int[{\rm d}\gamma]\,
 \prod_{i<j}
 \left[\Gamma(\gamma_{ij})Q_{ij}^{-\gamma_{ij}}\right]
 \exp\!\left[
 -\frac{i\pi}{2}
 \sum_{\substack{i=1,2\\j=3,4}}
 \sigma_i\sigma_j\gamma_{ij}
 \right]
 \\
 \times
\sin[\pi(\gamma_{12}-h_{12})] \frac{
 \Gamma\!\left(\gamma_{12}+{\Delta}-\frac d2-h_{12}\right)
 \Gamma(\gamma_{12}-h_{12})
 }{
 \Gamma(\gamma_{12})\Gamma(\gamma_{34})
 }.
 \label{eq:ex-disc-finite-interval-sum}
\end{multline}
The ratio of Gamma-functions on the last line is the one appearing in the Mellin representation \eqref{eq:app-cpw-mellin} of a scalar conformal partial wave. The latter is proportional to the difference
of shadow Euclidean AdS exchanges. In particular,
\begin{multline}
 \mathcal E_{\Delta}(Q_{ij})
 -
 \mathcal E_{d-{\Delta}}(Q_{ij})
 =
 \frac{
 \pi^{d/2-1}\Gamma(h_{12})\Gamma(h_{34})
 }{
 8\prod_i\Gamma(\Delta_i)
 }
 \\
 \times
 \Gamma\!\left(\frac{\Delta_1+\Delta_2-{\Delta}}{2}\right)
 \Gamma\!\left(\frac{\Delta_3+\Delta_4-{\Delta}}{2}\right)
 \sin\!\left[\pi\left(\frac d2-{\Delta}\right)\right]
 \\
 \times
 \int[{\rm d}\gamma]\,
 \prod_{i<j}
 \left[\Gamma(\gamma_{ij})Q_{ij}^{-\gamma_{ij}}\right]
 \frac{
 \Gamma\!\left(\gamma_{12}+{\Delta}-\frac d2-h_{12}\right)
 \Gamma(\gamma_{12}-h_{12})
 }{
 \Gamma(\gamma_{12})\Gamma(\gamma_{34})
 }.
 \label{eq:ex-disc-exchange-shadow-Mellin}
\end{multline}
The remaining sine factor in \eqref{eq:ex-disc-finite-interval-sum} gives two continuations
of the first invariant:
\begin{equation}
 \sin[\pi(\gamma_{12}-h_{12})]
 =
 \frac{
 e^{-i\pi h_{12}}e^{i\pi\gamma_{12}}
 -
 e^{i\pi h_{12}}e^{-i\pi\gamma_{12}}
 }{2i}.
 \label{eq:ex-disc-shadow-windings}
\end{equation}
Since the Mellin integrand contains
$Q_{12}^{-\gamma_{12}}$, the factors
$e^{\pm i\pi\gamma_{12}}$ implement
$Q_{12}\to e^{\mp i\pi}Q_{12}$. The exponential already present in
\eqref{eq:ex-disc-finite-interval-sum}
similarly implements
$Q_{ij}\to e^{i\pi\sigma_i\sigma_j/2}Q_{ij}$
for $i=1,2$ and $j=3,4$. Combining this with the exchange terms in
\eqref{eq:ex-disc-remainder-evaluated}, we obtain,
for $\sigma_1\sigma_2=\sigma_3\sigma_4=-1$,
\begin{align}
 R_{\Delta,+}^{\boldsymbol\sigma}
 +R_{\Delta,-}^{\boldsymbol\sigma}
 ={}&
 \sum_{\eta=\pm1}
 e^{-i\eta\pi\Delta/2}\,
e^{i\pi\vartheta_\Delta^{C_\eta C_{-\eta}}}\,
 \operatorname{Disc}_{12}^{(\eta)}
 \mathcal E_{\Delta}\!\left(
 \widetilde Q_{ij}^{C_\eta C_{-\eta}}\right)
 \notag\\[3pt]
 &+
 2i e^{-i\pi\Delta/2}
 \frac{
 \sin\!\left[\frac{\pi}{2}(\Delta_1+\Delta_2-\Delta)\right]
 \sin\!\left[\frac{\pi}{2}(\Delta_3+\Delta_4-\Delta)\right]
 }{
 \sin\!\left[\pi\left(\frac d2-\Delta\right)\right]
 }
 \notag\\
 &\quad\times
 \sum_{\eta=\pm1}
 \eta\,e^{i\eta\pi(h_{12}-\Sigma_\Delta/4)}
 \left[
 \mathcal E_{\Delta}\!\left(
 \widetilde Q_{ij}^{C_\eta C_{-\eta}}\right)
 -
 \mathcal E_{d-\Delta}\!\left(
 \widetilde Q_{ij}^{C_\eta C_{-\eta}}\right)
 \right].
 \label{eq:ex-disc-remainder-sum-exchanges}
\end{align}

\paragraph{Discontinuity of the exchange.}
Throughout we take $\sigma_1\sigma_2=-1$. The oriented
discontinuity winds $\widetilde Q_{12}$ through $-2\pi\eta$,
with the other five arguments held fixed. Using homogeneity
to identify the exchange after this winding gives
\begin{align}
 &\operatorname{Disc}_{12}^{(\eta)}
 \mathcal E_{\Delta}\!\left(\widetilde Q_{ij}^{C_\eta C_{-\eta}}\right)
 =
 -\mathcal E_{\Delta}\!\left(\widetilde Q_{ij}^{C_\eta C_{-\eta}}\right)
 \notag\\
 &\quad+
 \begin{cases}
 e^{i\eta\pi(3\Delta_1+3\Delta_2-\Delta_3-\Delta_4)/4}
 e^{-i\pi\sigma_3(\sigma_1\Delta_1+\sigma_2\Delta_2)/2}
 \mathcal E_{\Delta}(Q_{ij}),
 & \sigma_3\sigma_4=+1,\\[5pt]
 e^{i\eta\pi\Sigma_\Delta/2}
 \mathcal E_{\Delta}\!\left(\widetilde Q_{ij}^{C_{-\eta}C_\eta}\right),
 & \sigma_3\sigma_4=-1.
 \end{cases}
 \label{eq:ex-disc-exchange-evaluated}
\end{align}

For $\sigma_3\sigma_4=+1$, the finite-interval terms in
\eqref{eq:ex-disc-remainder-evaluated} cancel upon summing over
$\eta$. Multiplying \eqref{eq:ex-disc-exchange-evaluated} by the two
phase factors in \eqref{eq:ex-disc-definition} and summing over
$\eta$ gives
\begin{multline}
 R_{\Delta,+}^{\boldsymbol\sigma}+R_{\Delta,-}^{\boldsymbol\sigma}
 =
 2e^{-i\pi\Delta/2}
 \cos\!\left[\frac{\pi}{2}(\Delta_1+\Delta_2-\Delta)\right]
 e^{-i\pi\sigma_3(\sigma_1\Delta_1+\sigma_2\Delta_2)/2}
 \mathcal E_{\Delta}(Q_{ij})
\\
 -
 \sum_{\eta=\pm1}
 e^{-i\eta\pi\Delta/2}\,
e^{i\pi\vartheta_\Delta^{C_\eta C_{-\eta}}}
 \mathcal E_{\Delta}\!\left(\widetilde Q_{ij}^{C_\eta C_{-\eta}}\right).
 \label{eq:ex-disc-sum-same-signs}
\end{multline}

For $\sigma_3\sigma_4=-1$, we relabel $\eta\to-\eta$ in the
term containing $\widetilde Q_{ij}^{C_{-\eta}C_\eta}$.
Adding the finite-interval contribution in
\eqref{eq:ex-disc-remainder-sum-exchanges} and collecting the
coefficients of the two exchanged dimensions gives
\begin{multline}
 R_{\Delta,+}^{\boldsymbol\sigma}+R_{\Delta,-}^{\boldsymbol\sigma}
 =
 2i\,
 \frac{\sin\!\left[\frac{\pi}{2}(\Delta_3+\Delta_4-\Delta)\right]}
      {\sin\!\left[\pi(\frac d2-\Delta)\right]}
 \sum_{\eta=\pm1}
 \eta\,e^{i\eta\pi(h_{12}-h_{34})}
 e^{-i\eta\pi\Delta/2}\,
e^{i\pi\vartheta_\Delta^{C_\eta C_{-\eta}}}
\\
 \times\Biggl[
 \sin(\pi h_{12})\,
 \mathcal E_{\Delta}\!\left(\widetilde Q_{ij}^{C_\eta C_{-\eta}}\right)  \\
 -
 e^{-i\eta\pi(\frac d2-\Delta)}
 \sin\!\left[\frac{\pi}{2}(\Delta_1+\Delta_2-\Delta)\right]
 \mathcal E_{d-\Delta}\!\left(\widetilde Q_{ij}^{C_\eta C_{-\eta}}\right)
 \Biggr].
 \label{eq:ex-disc-sum-opposite-signs}
\end{multline}

\bibliographystyle{JHEP}
\bibliography{refs}

\end{document}